\documentclass[a4paper,11pt]{article}
\usepackage{jheppub} % for details on the use of the package, please see the JINST-author-manual
\usepackage{bm}
\usepackage{showlabels}
\title{Applying Noether's Theorem to the Free Scalar Field in Global AdS$_{d+1}$ Spacetime with Slow-Falloff Asymptotic Boundary Conditions for Killing Symmetries}
\author[a,b]{Zhe Feng,}
\author[a,b]{Zi-en Gao,}
\author[a,b]{Jin-dong Pan,}
\author[a,b]{Jie-qiang Wu,}
\author[c,d]{and Hongbao Zhang}
\affiliation[a]{Institute of Theoretical Physics, Chinese Academy of Sciences, Beijing 100190, China}
\affiliation[b]{School of Physical Sciences, University of Chinese Academy of Sciences, Beijing 100049, China}
\affiliation[c]{School of Physics and Astronomy, Beijing Normal University, Beijing 100875, China}
\affiliation[d]{Key Laboratory of Multiscale Spin Physics, Ministry of Education, Beijing Normal University, Beijing 100875, China}

\emailAdd{fengzhe@itp.ac.cn, gaozien@itp.ac.cn, panjindong@itp.ac.cn, jieqiangwu@itp.ac.cn, hongbaozhang@bnu.edu.cn}

\abstract{Recently, a formalism for applying Noether's theorem to systems with asymptotic boundaries was developed.
In this paper, we apply Noether's theorem to the free scalar field in global AdS$_{d+1}$ spacetime with slow-falloff asymptotic boundary conditions for Killing symmetries.
Following the systematic prescription of Noether's theorem, we compute the Noether charges without imposing finiteness or conservation as additional requirements.
}

\begin{document}
\maketitle

\section{Introduction}\label{sec:introduction}

Computing the energy and other conserved charges of a physical system is an important problem in physics.
And Noether's theorem provides the standard framework for addressing this problem \cite{classicalmechanics,Peskin:1995ev}.
However, for gravitational systems with asymptotic boundaries, a direct application of Noether's theorem has not been fully developed.
And a central difficulty is from boundary effects, whose existence is expected from the slow-falloff asymptotic behaviors of the gravitational field \cite{DeHaro:2021gdv}.

Although approaches inspired by Noether's theorem are widely used to compute conserved charges in gravitational systems
(see \cite{Hollands:2005wt,Compere:2007az,Marolf:2012vvz,Compere:2018aar} as starting points to find references), these approaches either are not in the form of direct applications of Noether's theorem, or do not treat boundary effects fully systematically.

In Ref. \cite{Harlow:2019yfa}, a formalism for applying Noether's theorem to systems with spatial boundaries was developed.
This formalism treats boundary effects systematically and can be used to compute Noether charges in gravitational systems.
Subsequently, in Refs. \cite{Noether1,FJW}, the formalism was generalized to systems with asymptotic boundaries.
There, Noether's theorem was applied to pure AdS$_3$ gravity in Ref. \cite{Noether1} and to AdS$_3$ topologically massive gravity in Ref. \cite{FJW}.
And the resulting Noether charges and anomalies associated with asymptotic symmetries agree with those obtained from other approaches.
Given this progress, it is interesting to apply Noether's theorem to other systems with asymptotic boundaries, even including non-gravitational systems with sufficiently slow asymptotic falloff behaviors.

A related issue arises when computing the energy of a system in asymptotic AdS spacetime containing a scalar field with slow-falloff asymptotic boundary conditions.
For a scalar field in asymptotic AdS spacetime, there are two asymptotic behaviors, fast-falloff behavior and slow-falloff behavior, compatible with the equations of motion and Killing symmetries.
And the slow-falloff asymptotic boundary conditions are allowed, when the squared mass lies in the appropriate window above the Breitenlohner-Freedman bound \cite{Breitenlohner:1982jf,Breitenlohner:1982bm,Mezincescu:1984ev,Balasubramanian:1998sn,Klebanov:1999tb,Witten:2001ua,Berkooz:2002ug,Sever:2002fk,Minces:1999eg,Minces:2001zy,Minces:2002wp,Minces:2004zr}.

The issue can be seen in computing the energy of the free scalar field in global AdS spacetime with slow-falloff asymptotic boundary conditions.
The widely used approach to this problem
\cite{Breitenlohner:1982jf,Breitenlohner:1982bm,Mezincescu:1984ev,Balasubramanian:1998sn}, which we call the metric variation approach, proceeds as follows:
first, the Hilbert stress energy tensor is derived by taking a variation of the action with respect to the background metric;
second, an improved stress energy tensor is introduced through a Callan-Coleman-Jackiw-type improvement~\cite{Callan:1970ze}, where there is a coefficient to be determined;
third, the energy is computed by integrating the appropriate contraction of the improved stress energy tensor over an arbitrary Cauchy surface, where the aforementioned coefficient is fixed by requiring the energy to be finite and conserved.
Although this approach provides a self-consistent expression for the energy, it imposes finiteness and conservation as additional requirements, rather than proceeding systematically and automatically.
This issue therefore motivates a more systematic approach to computing the energy.

To address these issues, we apply Noether's theorem to the free scalar field in global AdS$_{d+1}$ spacetime with slow-falloff asymptotic boundary conditions for Killing symmetries. \footnote{See \cite{Minces:2001zy,Minces:2004zr} for a relevant discussion.}
Specifically, we start from the Lagrangian formalism.
Here, by adopting appropriate asymptotic boundary conditions and including appropriate boundary terms, we ensure that the action is finite off-shell.
Then, following the systematic prescription of Noether's theorem, we compute the Noether charges associated with Killing symmetries.
Here, in the derivation, we do not impose finiteness or conservation as additional requirements. Instead, we get a finite and conserved result automatically.
Then, by setting the Killing symmetry to be the time translation, we reproduce the energy derived from the metric variation approach.

As a complement, we also introduce a modified metric variation approach to computing the Noether charges associated with Killing symmetries.
Here, in the modified metric variation approach, we again do not impose finiteness or conservation as additional requirements.

For completeness, we also perform the same study for the model with fast-falloff asymptotic boundary conditions.

The remainder of the paper is as follows.
In Section \ref{convention}, we introduce the geometry and asymptotic notations.
In Section \ref{naive}, we review the metric variation approach to computing the energy of our model, the free scalar field in global AdS$_{d+1}$ spacetime.
In Section \ref{sec:noether-covariant-phase-space}, we review Noether's theorem in the aforementioned formalism.
In Section \ref{sec:minimal-coupling-scalar}, we apply Noether's theorem to our model for Killing symmetries.
In Section \ref{sec:curvature-coupling-scalar}, we introduce a modified metric variation approach to computing the Noether charges.
In Section \ref{sec:discussion}, we finish with conclusions and discussion.

We admit that our goal, to compute the Noether charges associated with Killing symmetries of the free scalar field in global AdS spacetime with slow-falloff asymptotic boundary conditions, can be achieved with the covariant phase space formalism \cite{Lee:1990nz,Wald:1993nt,Iyer:1994ys,Wald:1999wa}, or with the Barnich-Brandt-Compere approach \cite{Barnich:2001jy,Barnich:2007bf}, or with the Regge-Teitelboim approach \cite{Regge:1974zd,Henneaux:1985tv,Henneaux:1985ey,Brown:1986nw}.
For example, see the end of section 8 of Ref. \cite{Henneaux:2006hk} for an expression similar to our result (\ref{eq:minimal-alternative-charge}).
While, we believe that our approach is more systematic in the following sense:
First, our approach starts from a system in the Lagrangian formalism in which the action is finite off-shell.
Second, for a system in the Lagrangian formalism, the approach proceeds systematically and automatically, and yields a finite result without futher assumptions; while, the other approaches require some integrability assumptions.

\section{The geometry and asymptotic notations}\label{convention}

In this section, we introduce the geometry and asymptotic notations.

We first introduce the metric.
Specifically, we work in global AdS$_{d+1}$ spacetime, with $d=2,3,...$.
We introduce the coordinate system $(t,r,\Omega^a)$, where $t\in(-\infty,\infty)$, $r\in[0,\infty)$, and $\Omega^a$, for $a=1,2,...,d-1$, collectively form a coordinate system on the unit sphere $S^{d-1}$.
With the coordinate system $(t,r,\Omega^a)$, we represent the metric as
\begin{equation}
ds^2 = - (r^2+1) \mathrm{d} t^2 + \frac{\mathrm{d}r^2}{r^2+1} + r^2 \bar{h}_{ab} (\Omega) \mathrm{d}\Omega^a \mathrm{d}\Omega^b .
    \label{eq:global-ads-metric}
\end{equation}
Here, $\bar{h}_{ab} (\Omega) \mathrm{d}\Omega^a \mathrm{d}\Omega^b$ denotes the metric of the unit sphere $S^{d-1}$.
We denote its connection by $\bar{\Gamma}_{ab}^c$.
And we compute its Riemann tensor as
\begin{equation} \bar{R}_{abcd}=
\bar{h}_{ac} \bar{h}_{bd}-\bar{h}_{bc}\bar{h}_{ad}.
\end{equation}

For the application below, for the metric (\ref{eq:global-ads-metric}), we compute the connection as
\begin{align}\label{connection}
&
\left\{
\begin{array}{l}
\Gamma_{tt}^t=0 \\
\Gamma_{tt}^{r}=r(r^2+1) \\
\Gamma_{tt}^{a}=0
\end{array} \right.
&&
\left\{
\begin{array}{l}
\Gamma_{tr}^t=\frac{r}{r^2+1}\\
\Gamma_{tr}^{r}=0 \\
\Gamma_{tr}^{a}=0
\end{array} \right.
&&
\left\{
\begin{array}{l}
\Gamma_{ta}^{t}=0 \\
\Gamma_{ta}^{r}=0 \\
\Gamma_{ta}^{b}=0
\end{array} \right.
\notag \\
&\left\{
\begin{array}{l}
\Gamma_{rr}^{t}=0 \\
\Gamma_{rr}^{r}=-\frac{r}{r^2+1} \\
\Gamma_{rr}^{a}=0
\end{array} \right.
&& \left\{
\begin{array}{l}
\Gamma_{ra}^t=0 \\
\Gamma_{ra}^r=0 \\
\Gamma_{ra}^b=\frac{1}{r} \delta_a^{\phantom{a}b}
\end{array} \right.
&& \left\{
\begin{array}{l}
\Gamma_{ab}^t=0 \\
\Gamma_{ab}^r=-r(r^2+1) \bar{h}_{ab} \\
\Gamma_{ab}^c=\bar{\Gamma}_{ab}^c
\end{array} \right. ,
\end{align}
the Riemann tensor as
\begin{equation} R_{\mu\nu\rho\sigma} = - (g_{\mu\rho} g_{\nu\sigma} - g_{\mu\sigma} g_{\nu\rho}),
\end{equation}
the Ricci tensor as
\begin{equation}\label{Riccit} R_{\mu\nu} = - d g_{\mu\nu},
\end{equation}
and the Ricci scalar as
\begin{equation}\label{Riccis} R = -d(d+1).
\end{equation}

We now introduce some relevant submanifolds.
Specifically, we view the spacetime (\ref{eq:global-ads-metric}) as being foliated by constant-$t$ Cauchy surfaces $\Sigma$ and constant-$r$ surfaces.
We define $M$ as the region sandwiched between the initial Cauchy surface $\Sigma_i$ at $t=t_i$ and the final Cauchy surface $\Sigma_f$ at $t=t_f$.
We introduce a cutoff surface at $r=r_\infty$.
In terms of the cutoff surface $r=r_{\infty}$, we define the following submanifolds
\begin{align}
&M_{r_\infty}=M\cap\{r\leq r_\infty\} \notag \\
&\Gamma_{r_\infty}=M\cap\{r=r_\infty\} \notag \\
&\Sigma_{i/f,r_\infty}=\Sigma_{i/f}\cap\{r\leq r_\infty\},
    \label{eq:finite-truncation-regions}
\end{align}
where $\Sigma_{i,r_\infty}$, $\Sigma_{f,r_\infty}$, $\Gamma_{r_\infty}$ together form the boundary of $M_{r_\infty}$.

We now introduce some structures on these submanifolds.
Specifically, on a constant-$t$ Cauchy surface $\Sigma$, we denote the induced metric by $\sigma_{\mu\nu}$ as
\begin{equation}\label{sigma}
\sigma_{\mu\nu} dx^{\mu} dx^{\nu}=\frac{dr^2}{r^2+1}+r^2 \bar{h}_{ab} (\Omega) d\Omega^a d\Omega^b.
\end{equation}
And we denote the future pointing unit normal vector by $\tau^{\mu}$ as
\begin{equation}\label{tau} \tau^{\mu}=\Big(\frac{1}{\sqrt{r^2+1}},0,\mathbf{0}\Big).
\end{equation}
On a constant-$r$ surface, we denote the induced metric by $\gamma_{\mu\nu}$ as
\begin{equation}\label{gamma}
\gamma_{\mu\nu} dx^{\mu} dx^{\nu}=-(r^2+1)dt^2+r^2 \bar{h}_{ab}(\Omega) d\Omega^a d\Omega^b.
\end{equation}
We denote the outward pointing unit normal vector by $n^{\mu}$ as
\begin{equation}\label{n}
n^{\mu}=(0,\sqrt{r^2+1},\mathbf{0}).
\end{equation}
And we compute the extrinsic curvature as
\begin{align}
&K_{tr}=K_{rr}=K_{ra}=0 \notag \\
&K_{tt}=-r\sqrt{r^2+1} \notag \\
&K_{ta}=0 \notag \\
&K_{ab}=r\sqrt{r^2+1} \bar{h}_{ab},
\end{align}
and
\begin{equation} K=\frac{dr^2+(d-1)}{r\sqrt{r^2+1}}. \end{equation}
On the intersection of a constant-$t$ Cauchy surface and a constant-$r$ surface, we denote the induced metric by $h_{\mu\nu}$ as
\begin{equation}\label{eq:h}
h_{\mu\nu} dx^{\mu} dx^{\nu}=r^2 \bar{h}_{ab}(\Omega) d\Omega^a d\Omega^b.
\end{equation}
We denote the future pointing unit normal vector tangent to the constant-$r$ surface and orthogonal to the intersection by $\tilde{\tau}^{\mu}$ as
\begin{equation}\label{eq:tautilde} \tilde{\tau}^{\mu}=\tau^{\mu}
=\Big(\frac{1}{\sqrt{r^2+1}},0,\mathbf{0}\Big).
\end{equation}
And we denote the outward pointing unit normal vector tangent to the constant-$t$ surface and orthogonal to the intersection by $\tilde{n}^{\mu}$ as
\begin{equation}\label{eq:ntilde}
\tilde{n}^{\mu}=n^{\mu}=(0,\sqrt{r^2+1},\mathbf{0}).
\end{equation}

We now introduce the asymptotic notations $o(r^{\lambda})$ and ${\cal{O}}(r^{\lambda})$.
Specifically, for $f=o(r^{\lambda})$, we require that, for any choice of $m$, $n$, $p$, there exists a positive $\epsilon$, such that
\begin{equation}
\lim_{r \rightarrow \infty} r^{-\lambda+m+\epsilon}\partial_t^n \partial_a^p \partial_r^m f=0.
\end{equation}
And, for $f=O(r^{\lambda})$, we view $f$ as
\begin{equation} f=r^{\lambda} h(t,\Omega)+o(r^{\lambda}). \end{equation}

\section{Reviewing the metric variation approach of the previous literature}\label{naive}

In this section, we review the metric variation approach of the previous literature to computing the energy of the free scalar field in global AdS$_{d+1}$ spacetime \cite{Breitenlohner:1982jf,Breitenlohner:1982bm,Mezincescu:1984ev,Balasubramanian:1998sn,Minces:2001zy}.

\subsection{The model}

We now introduce the model.

Specifically, we represent the action as
\begin{equation}\label{action}
    S=\int_M \mathrm{d}^{d+1}x \sqrt{-g}
    \Big(-\frac{1}{2} g^{\mu\nu} \nabla_\mu \phi \nabla_\nu \phi -\frac{1}{2} m^2\phi^2 \Big) ,
\end{equation}
where the squared mass $m^2$ satisfies the Breitenlohner-Freedman bound as
\begin{equation}
m^2 \geqslant -\frac{d^2}{4}.
\end{equation}
By applying the variational principle to the model (\ref{action}), we get the equations of motion as
\begin{equation}\label{var}
\frac{1}{\sqrt{-g}} \frac{\delta S}{\delta \phi}=\nabla^2 \phi-m^2\phi=0,
\end{equation}
or equivalently as
\begin{equation}\label{equn}
-\frac{1}{r^2+1}\partial_t^2 \phi + \frac{1}{r^{d-1}}\partial_r \big( r^{d-1}(r^2+1) \partial_r \phi \big)
+\frac{1}{r^2} \bar{D}^2 \phi-m^2\phi=0.
\end{equation}
Here, $\bar{D}^2$ denotes $\bar{D}^2=\bar{h}^{ab} \bar{D}_a\bar{D}_b$. And $\bar{D}_a$ denotes the covariant derivative along the unit sphere $S^{d-1}$ associated with the metric $\bar{h}_{ab}$.
By solving the equations of motion (\ref{equn}) at the near boundary region, we get the asymptotic behaviors of the solutions as
\begin{equation}
\phi=\Big(\psi_{+}(x) r^{-\Delta_+}+... \Big)+\Big(\psi_{-}(x) r^{-\Delta_{-}}+...\Big)
\end{equation}
with
\begin{equation}
\Delta_{\pm}= \frac{d}{2}\pm \sqrt{\frac{d^2}{4}+m^2}
\end{equation}
for $m^2>-\frac{d^2}{4}$, and as
\begin{equation}
\phi=\Big(\psi_{+}(x) r^{-\frac{d}{2}}+...\Big)+
\Big(\psi_{-}(x) r^{-\frac{d}{2}} \log r +... \Big)
\end{equation}
for $m^2=-\frac{d^2}{4}$.

We now introduce the asymptotic boundary conditions.
In adopting the asymptotic boundary conditions, we require the model to have a well-posed initial value formulation, preserve the Killing symmetries, remain free after including the boundary effects, have energy bounded below, and be unitary.
To meet these requirements, we can adopt the following asymptotic boundary conditions:
For $m^2\geqslant -\frac{d^2}{4}+1$ and for $m^2=-\frac{d^2}{4}$, we can adopt the asymptotic boundary conditions
\begin{equation}
\phi=\psi_{+}(x) r^{-\Delta_{+}}+{\cal{O}}(r^{-\Delta_{+}-2}).
\end{equation}
For $-\frac{d^2}{4}<m^2<-\frac{d^2}{4}+1$, we can adopt the asymptotic boundary conditions
\begin{equation}
\phi=\psi_{+}(x) r^{-\Delta_{+}}+{\cal{O}}(r^{-\Delta_{+}-2}),
\end{equation}
or the asymptotic boundary conditions
\begin{equation}
\phi=\psi_{-}(x) r^{-\Delta_{-}}+{\cal{O}}(r^{-\Delta_{-}-2}).
\end{equation}

For the discussion below, we uniformly represent the model as follows.
We take $\Delta$ to satisfy
\begin{equation}
\Delta> \frac{d}{2}-1.
\end{equation}
We represent the action as
\begin{equation}\label{Sbulk}
    S=\int_M \mathrm{d}^{d+1}x \sqrt{-g}
    \Big(-\frac{1}{2} g^{\mu\nu} \nabla_\mu \phi \nabla_\nu \phi -\frac{1}{2} \Delta (\Delta-d) \phi^2 \Big) .
\end{equation}
We represent the equations of motion as
\begin{equation}\label{varnew}
\frac{1}{\sqrt{-g}} \frac{\delta S}{\delta\phi}=\nabla^2\phi-\Delta(\Delta-d)\phi=0,
\end{equation}
or equivalently as
\begin{equation}\label{equnew}
-\frac{1}{r^2+1} \partial_t^2 \phi + \frac{1}{r^{d-1}} \partial_r \big(r^{d-1} (r^2+1) \partial_r \phi \big)+\frac{1}{r^2} \bar{D}^2 \phi
-\Delta (\Delta-d) \phi=0.
\end{equation}
And we adopt the asymptotic boundary conditions
\begin{equation}\label{asynew} \phi=r^{-\Delta} \psi(t,\Omega)+{\cal{O}}(r^{-\Delta-2}).
\end{equation}

\subsection{Computing the energy}\label{sec:energy}

We now compute the energy of the model.

We first introduce a candidate expression of the energy.
Specifically, we rewrite the action $S$ (\ref{Sbulk}) as
\begin{equation}\label{Slambda}
S_{\lambda}= \int_{M} \mathrm{d}^{d+1} x \sqrt{-g}
\Big(-\frac{1}{2} g^{\mu\nu}\nabla_{\mu}\phi \nabla_{\nu}\phi-\frac{1}{2} \Delta(\Delta-d)\phi^2
+\lambda \big(R+d(d+1) \big) \phi^2
\Big).
\end{equation}
Here, $\lambda$ is a free parameter. And the equivalence between $S$ (\ref{Sbulk}) and $S_{\lambda}$ (\ref{Slambda}) can be verified with (\ref{Riccis}).
By taking a variation of the action $S_{\lambda}$ (\ref{Slambda}) with respect to the metric $g_{\mu\nu}$, we get the improved stress energy tensor as
\begin{align}
T_{\lambda;}^{\phantom{\lambda;}\mu\nu}=&
\frac{2}{\sqrt{-g}} \frac{\delta S_{\lambda}}{\delta g_{\mu\nu}} \notag \\
=&\nabla^\mu\phi\nabla^\nu\phi - \frac{1}{2} g^{\mu\nu} \nabla_\rho \phi \nabla^{\rho} \phi
-\frac{1}{2} \Delta (\Delta-d) g^{\mu\nu} \phi^2
\notag \\
&+2 \lambda \big(\nabla^\mu \nabla^\nu \phi^2 - g^{\mu\nu} \nabla^2 \phi^2 - R^{\mu\nu} \phi^2 \big)
+\lambda \big(R+d(d+1)\big) g^{\mu\nu}\phi^2 \notag \\
=&\nabla^\mu\phi\nabla^\nu\phi - \frac{1}{2} g^{\mu\nu} \nabla_\rho \phi \nabla^{\rho} \phi
-\frac{1}{2} \Delta (\Delta-d) g^{\mu\nu} \phi^2
\notag \\
&+2 \lambda \big(\nabla^\mu \nabla^\nu \phi^2 - g^{\mu\nu} \nabla^2 \phi^2 + d g^{\mu\nu} \phi^2 \big),
\label{eq:curvature-coupling-T-ads}
\end{align}
where we have used (\ref{Riccit}), (\ref{Riccis}).
We then introduce the candidate expression of the energy as
\begin{equation}\label{Hlambdacan}
H_{\lambda} = \int_\Sigma \mathrm{d}^d x \sqrt{\sigma} \tau^{\mu} \xi^{\nu} T_{\lambda;\mu\nu},
\end{equation}
where $\xi^\mu=(1,0,\mathbf{0})$ is the time translation.

To impose finiteness and conservation on the candidate expression $H_{\lambda}$ (\ref{Hlambdacan}), we compute $H_{\lambda}$ and $\frac{\mathrm{d} H_{\lambda}}{\mathrm{d} t}$ explicitly.
Specifically, we compute $H_{\lambda}$ as
\begin{align}\label{Hlambda}
H_{\lambda}=&\int_0^{\infty}\mathrm{d} r \int_{S^{d-1}} \mathrm{d}^{d-1} \Omega \sqrt{\bar{h}} \notag \\
&\cdot \Bigg[
r^{d-1} \bigg(\frac{1}{2(r^2+1)}(\partial_t\phi)^2 + \frac{1}{2}(r^2+1) (\partial_r \phi)^2 +
\frac{1}{2r^2} \bar{h}^{ab} \partial_a\phi \partial_b\phi+ \frac{1}{2} \Delta (\Delta-d) \phi^2 \bigg) \notag \\
&+\lambda \bigg(\partial_r \Big(2r^{d-1}(r^2+1)\partial_r(\phi^2)-2r^d\phi^2 \Big)+2r^{d-3} \bar{D}^2(\phi^2) \bigg) \Bigg] \notag \\
=& \lim_{r_{\infty} \rightarrow \infty}
\int_0^{r_{\infty}}\mathrm{d} r \int_{S^{d-1}} \mathrm{d}^{d-1} \Omega \sqrt{\bar{h}} \notag \\
&\cdot \Bigg[
r^{d-1} \bigg(\frac{1}{2(r^2+1)}(\partial_t\phi)^2 + \frac{1}{2}(r^2+1) (\partial_r \phi)^2 +
\frac{1}{2r^2} \bar{h}^{ab} \partial_a\phi \partial_b\phi+ \frac{1}{2} \Delta (\Delta-d) \phi^2 \bigg) \notag \\
&+\lambda \bigg(\partial_r \Big(2r^{d-1}(r^2+1)\partial_r(\phi^2)-2r^d\phi^2 \Big)+2r^{d-3} \bar{D}^2(\phi^2) \bigg) \Bigg] \notag \\
=&\lim_{r_{\infty} \rightarrow \infty} \Bigg[
\int_0^{r_{\infty}}\mathrm{d} r \int_{S^{d-1}} \mathrm{d}^{d-1} \Omega \sqrt{\bar{h}} \notag \\
&\cdot
r^{d-1} \Big(\frac{1}{2(r^2+1)}(\partial_t\phi)^2 + \frac{1}{2}(r^2+1) (\partial_r \phi)^2 +
\frac{1}{2r^2} \bar{h}^{ab} \partial_a\phi \partial_b\phi+ \frac{1}{2} \Delta (\Delta-d) \phi^2 \Big) \notag \\
&+\int_{S^{d-1}} \mathrm{d}^{d-1} \Omega \sqrt{\bar{h}} \lambda
\Big( 2r^{d-1}(r^2+1)\partial_r(\phi^2)-2r^d \phi^2 \Big) \Big|_{r=r_{\infty}} \bigg] .
\end{align}
Here, in the first equation, we have used (\ref{connection}). And, in the remaining equations, we have assumed that the integral in the first expression is convergent.
We then compute $\frac{\mathrm{d} H_{\lambda}}{\mathrm{d}t}$ as
\begin{align}\label{dHlambda}
\frac{\mathrm{d} H_{\lambda}}{\mathrm{d}t}=&
\lim_{r_{\infty} \rightarrow \infty}
\Bigg[
\int_0^{r_{\infty}} \mathrm{d}r \int_{S^{d-1}} \mathrm{d}^{d-1} \Omega \sqrt{\bar{h}} \notag \\
&\cdot \bigg[-r^{d-1} \partial_t\phi
\Big(-\frac{1}{r^2+1} \partial_t^2\phi+\frac{1}{r^{d-1}} \partial_r \big( r^{d-1}(r^2+1)\partial_r\phi \big)
+\frac{1}{r^2} \bar{D}^2\phi-\Delta(\Delta-d)\phi \Big) \notag \\
&+\partial_r \Big(r^{d-1}(r^2+1) \partial_r\phi \partial_t\phi \Big)
+r^{d-3} \bar{D}_a (\bar{h}^{ab} \partial_b\phi \partial_t\phi ) \bigg] \notag \\
&+\int_{S^{d-1}} \mathrm{d}^{d-1} \Omega \sqrt{\bar{h}} \lambda
\Big(2r^{d-1}(r^2+1)\partial_r \partial_t (\phi^2)-2r^{d} \partial_t(\phi^2) \Big) \Big|_{r=r_{\infty}} \Bigg] \notag \\
=&\lim_{r_{\infty} \rightarrow \infty}
\int_{S^{d-1}} \mathrm{d}^{d-1}\Omega \sqrt{\bar{h}}
\bigg[ r^{d-1}(r^2+1)\partial_r\phi \partial_t\phi
+\lambda \Big(2r^{d-1}(r^2+1)\partial_r\partial_t(\phi^2)-2r^d\partial_t(\phi^2) \Big) \bigg] \bigg|_{r=r_{\infty}} ,
\end{align}
where we have used (\ref{equnew}).

We now determine the energy by imposing finiteness and conservation on the candidate expression $H_{\lambda}$ (\ref{Hlambdacan}).
In more detail, we substitute the field $\phi$ with the asymptotic boundary conditions (\ref{asynew}) into $H_{\lambda}$ (\ref{Hlambda}) and $\frac{\mathrm{d} H_{\lambda}}{\mathrm{d}t}$ (\ref{dHlambda}).
And we determine the values of $\lambda$, such that $H_{\lambda}$ (\ref{Hlambda}) is finite and $\frac{\mathrm{d} H_{\lambda}}{\mathrm{d}t}$ (\ref{dHlambda}) vanishes.
According to the value of $\Delta$, which characterizes the asymptotic boundary conditions (\ref{asynew}), we distinguish the following three cases:
\begin{itemize}
\item For $\Delta>\frac{d}{2}$, $H_{\lambda}$ is finite, conserved, and independent of $\lambda$.
Thus, the energy is $H_{\lambda}$ for any value of $\lambda$, with $H_{\lambda}$ introduced in (\ref{Hlambdacan}).
\item For $\frac{d}{2}-1<\Delta<\frac{d}{2}$, $H_{\lambda}$ is finite and conserved only for
\begin{equation} \lambda=\lambda_{*}\equiv-\frac{\Delta}{4(2\Delta+1)}. \end{equation}
Thus, the energy is $H_{\lambda_{*}}$, with $H_{\lambda}$ introduced in (\ref{Hlambdacan}).
\item For $\Delta=\frac{d}{2}$, $H_{\lambda}$ is finite for all values of $\lambda$, and is conserved only for
\begin{equation} \lambda=\lambda_{*} \Big|_{\Delta=\frac{d}{2}}=-\frac{d}{8(d+1)}. \end{equation}
Thus, the energy is $H_{\lambda_{*}}$, with $H_{\lambda}$ introduced in (\ref{Hlambdacan}).
\end{itemize}

\subsection{The issues}

So far, we have reviewed the metric variation approach to computing the energy of the model.
And we now point out the issues with this approach.

Specifically, we list the issues as follows:
\begin{itemize}
\item The action $S$ (\ref{Sbulk}) with the asymptotic boundary conditions (\ref{asynew}) is divergent when $\frac{d}{2}-1<\Delta<\frac{d}{2}$.
\item The boundary terms are ignored in the variation of the action in (\ref{varnew}) and (\ref{eq:curvature-coupling-T-ads}).
\item It is not clearly specified whether the asymptotic boundary conditions (\ref{asynew}) are adopted off-shell or on-shell.
\item The derivation imposes finiteness and conservation as additional requirements instead of proceeding systematically and automatically.
\end{itemize}

We will address these issues in the remainder of this paper.
Specifically, we will compute the Noether charges associated with general Killing symmetries of the model with approaches that avoid these issues.

\section{Noether's theorem}\label{sec:noether-covariant-phase-space}

In this section, we review Noether's theorem in the formalism developed in \cite{Harlow:2019yfa,Noether1,FJW}.
Here, in the presentation, we also review the covariant phase space formalism \cite{Lee:1990nz,Wald:1993nt,Iyer:1994ys,Wald:1999wa}, which provides the framework for discussing Noether's theorem.

\subsection{A general $0+1$-dimensional system}\label{subsec:noether-finite-dimensional}

We now illustrate the formalism for a general $0+1$-dimensional system.

We first introduce the model.
Specifically, we consider a system with dynamical variables $q^a(t)$.
And we represent the action as
\begin{align}
S[q] & = \int_{t_i}^{t_f} \mathrm{d}t\,L[t;q], \label{eq:noether-mechanical-action}
\end{align}
where the Lagrangian $L[t;q]$ is
\begin{equation}\label{L0+1} L[t;q]=
L\Big(t;q^{a}(t),\frac{\mathrm{d}}{\mathrm{d}t} q^a(t),...,\frac{\mathrm{d}^m}{\mathrm{d}t^m} q^{a}(t) \Big).
\end{equation}

To apply the covariant phase space formalism to the model and to introduce Noether's theorem in the model, we first view the model in a functional analysis viewpoint.
Specifically, we introduce the notion of the set of configurations.
Here, by the set of configurations, we mean the set whose elements are configurations of the dynamical variables.
And, by a configuration of the dynamical variables, we mean a choice of functions $q^{a}(t)$ defined for $t\in(-\infty,\infty)$.
With the notion of the set of configurations, we then view the Lagrangian $L[t;q]$ and the action $S[q]$ as functions on the set of configurations.

We now apply the covariant phase space formalism to the model.
And, by following the prescription, we reformulate the model to a Hamiltonian system.
In more detail, we first take a variation of the Lagrangian $L$ as
\begin{align}
    \delta L & = E_a \delta q^a + \frac{\mathrm{d}}{\mathrm{d}t}\theta. \label{eq:noether-mechanical-variation}
\end{align}
Here, $\delta$ denotes the exterior derivative on the set of configurations. And $\theta$ is a one-form on the set of configurations.
From the variation of the Lagrangian (\ref{eq:noether-mechanical-variation}), we read out the equations of motion
\begin{equation}\label{equ0+1} E_a|_{\widetilde{P}}=0, \end{equation}
where $|_{\widetilde{\cal{P}}}$ will be explained below.
And we read out the symplectic potential $\theta$.
Then, we define the pre-phase space $\widetilde{P}$ as the set of solutions
\begin{equation}\label{defphase}
\widetilde{P}=\{q|E_a=0\} .
\end{equation}
And, with the definition of the pre-phase space $\widetilde{\cal{P}}$, we interpret $|_{\widetilde{\cal{P}}}$ in (\ref{equ0+1}) as a pullback from the set of configurations to the pre-phase space $\widetilde{\cal{P}}$.
Then, by taking an exterior derivative of the symplectic potential $\theta$ on the set of configurations, we define the symplectic form as
\begin{equation}\label{dtheta}
\omega=\delta\theta.
\end{equation}
By taking a pullback of the symplectic form $\omega$ from the set of configurations to the pre-phase space $\widetilde{\cal{P}}$, we define the symplectic form on the pre-phase space as $\omega|_{\widetilde{\cal{P}}}$.
And we can show that the symplectic form $\omega|_{\widetilde{\cal{P}}}$ is time independent as
\begin{equation}\label{consym}
\frac{\mathrm{d}\omega}{\mathrm{d}t} \bigg|_{\widetilde{P}}=\delta \frac{\mathrm{d}}{\mathrm{d}t} \theta \bigg|_{\widetilde{\cal{P}}}
=\delta \big( \delta L-E_a \delta q^a \big) \big|_{\widetilde{\cal{P}}}=0,
\end{equation}
where we have used $\delta \delta f=0$, and we have used (\ref{eq:noether-mechanical-variation}), (\ref{equ0+1}), (\ref{dtheta}).
So far, we have reformulated the model to a Hamiltonian system, which is specified by the pre-phase space $\widetilde{\cal{P}}$ and the symplectic form $\omega|_{\widetilde{\cal{P}}}$.

We now introduce Noether's theorem in the model.
Specifically, we consider a symmetry of the model.
Here, we represent the symmetry as a vector field $X$ on the set of configurations.
We require that acting the symmetry $X$ to the Lagrangian $L$ produces only a total derivative term, up to a configuration independent anomaly term, as
\begin{equation}
    X\cdot\delta L = \frac{\mathrm{d}}{\mathrm{d}t} \alpha_X+\beta_X.
    \label{eq:noether-mechanical-symmetry}
\end{equation}
And, in the expression (\ref{eq:noether-mechanical-symmetry}), $\beta_X$ is configuration independent and is referred to as the anomaly term.
\footnote{See Appendix \ref{sec:anomaly} for a system with a non-zero anomaly term.
While, the anomaly term vanishes in the model considered in the main text.}
Given the symmetry $X$, we then define the Noether charge as
\begin{equation}
    Q_X=X\cdot\theta-\alpha_X .
    \label{eq:noether-mechanical-charge}
\end{equation}
And we represent Noether's theorem as the following three statements:
\begin{itemize}
\item[(1)] The Noether charge $Q_{X}$ is conserved on-shell up to the configuration independent anomaly term $\beta_X$ as
\begin{equation}\label{eq:statement1}
\frac{\mathrm{d} } {\mathrm{d} t}Q_{X} \bigg|_{\widetilde{\cal{P}}}=\beta_X.
\end{equation}
\item[(2)] The symmetry $X$ maps solutions to solutions
\begin{equation}\label{eq:statement2}
 X\cdot\delta E_a \big|_{\widetilde{P}}=0.
\end{equation}
\item[(3)] The Noether charge $Q_{X}$ is the Hamiltonian generator of the symmetry $X$ as
\begin{equation}\label{eq:statement3}
X \cdot \omega \big|_{\widetilde{\cal{P}}}=-\delta Q_{X}\big|_{\widetilde{\cal{P}}}.
\end{equation}
\end{itemize}
We now prove these statements.
First, by combining \eqref{eq:noether-mechanical-variation} and \eqref{eq:noether-mechanical-symmetry}, we get
\begin{equation}
    E_a\left(X\cdot\delta q^a\right)+\frac{\mathrm{d}}{\mathrm{d}t}Q_X-\beta_X=0,
    \label{eq:noether-mechanical-conservation-identity}
\end{equation}
which is an equation on the set of configurations.
And, by taking a pullback of (\ref{eq:noether-mechanical-conservation-identity}) from the set of configurations to the pre-phase space $\widetilde{\cal{P}}$, we prove (\ref{eq:statement1}).
Second, by taking a Lie derivative of the two sides of (\ref{eq:noether-mechanical-variation}) with respect to $X$, we get
\begin{align}\label{Lied}
{\cal{L}}_X \delta L \equiv& X\cdot \delta \delta L+\delta (X\cdot \delta L) \notag \\
=&X \cdot \delta \Big(E_a \delta q^a+\frac{\mathrm{d}}{\mathrm{d}t} \theta \Big)
+\delta \Big(E_a (X\cdot \delta q^a)+\frac{\mathrm{d}}{\mathrm{d}t} (X\cdot \theta ) \Big).
\end{align}
By applying $\delta\delta f=0$ and (\ref{eq:noether-mechanical-symmetry}) to (\ref{Lied}), we get
\begin{equation}
    E_a \delta\left(X\cdot\delta q^a\right)+\left(X\cdot\delta E_a\right)\delta q^a+\frac{\mathrm{d}}{\mathrm{d}t}\left(X\cdot\omega+\delta Q_X\right)=0,
    \label{eq:noether-mechanical-one-form-identity}
\end{equation}
which is a one-form equation on the set of configurations.
And, by evaluating the equation (\ref{eq:noether-mechanical-one-form-identity}) on the pre-phase space $\widetilde{P}$ and contracting its one-form index with the tangent space of the set of configurations, we prove (\ref{eq:statement2}), (\ref{eq:statement3}).

\subsection{Field theories with asymptotic boundaries}\label{subsec:noether-field-theory}

We now extend the formalism to field theories with asymptotic boundaries.

We first introduce the model.
Specifically, we consider a field theory in $(d+1)$-dimensional spacetime with asymptotic boundaries.
We collectively denote the dynamical fields as $\Phi^a$. We adopt appropriate asymptotic boundary conditions for the dynamical fields $\Phi^a$.
And we represent the action $S$ as a functional of the dynamical fields $\Phi^a$ supported on the region $M$ sandwiched between the initial Cauchy surface $\Sigma_i$ and the final Cauchy surface $\Sigma_f$.
Here, we require the action $S$ to be finite for the field configurations that satisfy the asymptotic boundary conditions.
To deal with the boundary effects, we introduce a set of cutoff surfaces at radii $r=r_{\infty}$, where $r$ is a radial coordinate.
Given the cutoff surfaces $r=r_{\infty}$, we similarly define the submanifolds $M_{r_{\infty}}$, $\Gamma_{r_{\infty}}$, $\Sigma_{i/f,r_{\infty}}$ as in (\ref{eq:finite-truncation-regions}).
And we represent the action $S$ as
\begin{equation}\label{Sfield} S=\lim_{r_{\infty} \rightarrow \infty} S_{r_{\infty}} |_{M_{r_{\infty}}},
\end{equation}
where $S_{r_{\infty}}$ is a functional of the dynamical fields $\Phi^a$ supported on $M_{r_{\infty}}$.

To extend the formalism for $0+1$-dimensional systems introduced in subsection \ref{subsec:noether-finite-dimensional} to the field theory, we first view the field theory as a $0+1$-dimensional system with infinitely many degrees of freedom.
To be more precise, we foliate the spacetime with a set of Cauchy surfaces $\Sigma$ labelled by the time.
And, for the degrees of freedom on a Cauchy surface, we deemphasize their spatial locality, and treat them on an equal footing as variables at the corresponding time.
With this viewpoint, we can directly extend the formalism for $0+1$-dimensional systems introduced in subsection \ref{subsec:noether-finite-dimensional} to the field theory.

Following the same logic as in subsection \ref{subsec:noether-finite-dimensional}, we now introduce the notion of the set of configurations.
Specifically, we introduce the set of configurations as the set whose elements are the configurations that satisfy the asymptotic boundary conditions.
With the notion of the set of configurations, we then view the action $S$ as a function on the set of configurations.

We now apply the covariant phase space formalism to the model.
Following the standard prescription, we first take a variation of the action $S$ as
\begin{equation}
\delta S=\lim_{r_{\infty} \rightarrow \infty} \bigg[\int_{M_{r_\infty}} \mathrm{d}^{d+1}x \sqrt{-g} E_a \delta\Phi^a
+\mathcal{B}_{r_\infty} |_{\Gamma_{r_{\infty}}} \bigg]
+\theta |_{\Sigma_f}-\theta |_{\Sigma_i}.
    \label{eq:noether-field-variation}
\end{equation}
Here, $\mathcal{B}_{r_\infty}$ and $\theta$ are one-forms on the set of configurations.
$\mathcal{B}_{r_\infty}$ denotes the terms supported on $\Gamma_{r_{\infty}}$, which may be non-zero under the $r_{\infty} \rightarrow \infty$ limit.
And $\theta$ is interpreted as
\begin{equation}
\theta|_{\Sigma}=\lim_{r_{\infty}\rightarrow \infty} \theta_{r_{\infty}} |_{\Sigma_{r_{\infty}}},
\end{equation}
with $\theta_{r_{\infty}}$ supported only on $\Sigma_{r_\infty}$ and possibly containing terms on $\partial \Sigma_{r_{\infty}}$.
From the variation of the action (\ref{eq:noether-field-variation}), we read out the equations of motion
\begin{equation}\label{eq:fieldequ} E_a|_{\widetilde{\cal{P}}}=0. \end{equation}
We read out the stronger asymptotic boundary conditions, if they exist, such that
\begin{equation}\label{eq:fieldstasb}
\lim_{r_{\infty} \rightarrow \infty} {\cal{B}}_{r_{\infty}} |_{\Gamma_{r,\infty},\widetilde{\cal{P}}}=0 .
\end{equation}
And we read out the symplectic potential as $\theta$.
Then, we define the pre-phase space $\widetilde{\cal{P}}$ as the set of solutions, which also satisfy the asymptotic boundary conditions or the stronger asymptotic boundary conditions.
And, with the definition of the pre-phase space $\widetilde{\cal{P}}$, we interpret $|_{\widetilde{\cal{P}}}$ in (\ref{eq:fieldequ}), (\ref{eq:fieldstasb}) as taking a pullback from the set of configurations to the pre-phase space $\widetilde{\cal{P}}$.
Then, by taking an exterior derivative of the symplectic potential $\theta$ on the set of configurations, we define the symplectic form as
\begin{equation}
 \omega=\delta \theta.
\end{equation}
By taking a pullback of the symplectic form $\omega$ from the set of configurations to the pre-phase space $\widetilde{\cal{P}}$, we define the symplectic form on the pre-phase space $\omega|_{\widetilde{\cal{P}}}$.
And we can show that the symplectic form $\omega|_{\widetilde{\cal{P}}}$ is conserved an argument similar to that in (\ref{consym}).
So far, we have reformulated the model to a Hamiltonian system, which is specified by the pre-phase space $\widetilde{\cal{P}}$ and the symplectic form $\omega|_{\widetilde{\cal{P}}}$.

We now introduce Noether's theorem in the model.
Specifically, we consider a symmetry of the model.
Here, we represent the symmetry as a vector field $X_\xi$ on the set of configurations.
We require that the symmetry $X_{\xi}$ preserves the asymptotic boundary conditions.
We require that acting the symmetry $X_{\xi}$ to the action $S$ produces only terms supported on the initial Cauchy surface $\Sigma_i$ and the final Cauchy surface $\Sigma_f$, up to a configuration independent anomaly term, as
\begin{equation}
    X_\xi\cdot\delta S=\alpha_\xi |_{\Sigma_f}-\alpha_\xi|_{\Sigma_i}+\beta_\xi|_{M}.
    \label{eq:noether-field-symmetry}
\end{equation}
In the expression (\ref{eq:noether-field-symmetry}), $\alpha_{\xi}$ is interpreted as
\begin{equation}
\alpha_{\xi}|_{\Sigma}=\lim_{r_{\infty} \rightarrow \infty} \alpha_{\xi,r_{\infty}} |_{\Sigma_{r_{\infty}}},
\end{equation}
with $\alpha_{\xi,r_{\infty}}$ supported on $\Sigma_{r_{\infty}}$ and possibly containing terms on $\partial \Sigma_{r_{\infty}}$.
And $\beta_{\xi}$ is configuration independent and is referred to as the anomaly term.
Given the symmetry $X_{\xi}$, we then define the Noether charge as
\begin{equation}
    Q_\xi=X_\xi\cdot\theta-\alpha_\xi\,.
    \label{eq:noether-field-charge}
\end{equation}
And we represent Noether's theorem as the following three statements:
\begin{itemize}
\item[(1)] The Noether charge $Q_{\xi}$ is conserved on-shell up to the configuration independent anomaly term $\beta_{\xi}$ as
\begin{equation}
Q_{\xi}|_{\Sigma_f,\widetilde{P}}-Q_{\xi}|_{\Sigma_i,\widetilde{P}} =\beta_\xi|_{M}. \label{eq:noether-field-conservation}
\end{equation}
\item[(2)] The symmetry $X_{\xi}$ maps solutions to solutions
\begin{equation}
X_\xi : \widetilde{P}\to\widetilde{P}. \label{eq:noether-field-solution-map}
\end{equation}
\item[(3)] The Noether charge $Q_{\xi}$ is the Hamiltonian generator of the symmetry $X_{\xi}$ as
\begin{equation}
X_\xi\cdot\omega|_{\widetilde{P}} =-\delta Q_\xi|_{\widetilde{P}}. \label{eq:noether-field-hamiltonian}
\end{equation}
\end{itemize}
We can prove these statements by following a line of reasoning similar to that in subsection \ref{subsec:noether-finite-dimensional}.

\section{Applying Noether's theorem to our model}\label{sec:minimal-coupling-scalar}

In this section, we apply Noether's theorem to our model, the free scalar field in global AdS$_{d+1}$ spacetime, for Killing symmetries.

According to the value of $\Delta$, which characterizes the asymptotic behaviors of the solutions, we organize the discussion into the following three cases.

\subsection{The case $\Delta>\frac{d}{2}$}\label{subsec:minimal-standard-quantization}

We now consider the case $\Delta>\frac{d}{2}$.

We first introduce the model. Specifically, we adopt the asymptotic boundary conditions
\begin{equation}
    \phi=o(r^{-\frac{d}{2}}).
    \label{eq:minimal-standard-off-shell}
\end{equation}
And we represent the action as
\begin{align}\label{eq:minimal-standard-action}
S=&\int_{M} \mathrm{d}^{d+1}x \sqrt{-g} \Big(-\frac{1}{2}g^{\mu\nu}\nabla_\mu \phi \nabla_\nu \phi-\frac{1}{2}\Delta(\Delta-d) \phi^2 \Big)
\notag \\
=&\lim_{r_\infty\to\infty}
\int_{M_{r_{\infty}}} \mathrm{d}^{d+1}x \sqrt{-g}
\Big(-\frac{1}{2}g^{\mu\nu}\nabla_\mu \phi \nabla_\nu \phi-\frac{1}{2}\Delta(\Delta-d) \phi^2 \Big) .
\end{align}
Here, the action $S$ (\ref{eq:minimal-standard-action}) under the asymptotic boundary conditions (\ref{eq:minimal-standard-off-shell}) is finite, which can be shown with
\begin{equation}
 \sqrt{-g} \Big(-\frac{1}{2} g^{\mu\nu} \nabla_\mu \phi \nabla_\nu \phi
 -\frac{1}{2} \Delta (\Delta-d) \phi^2 \Big)= o(r^{-1}),
\end{equation}
which in turn can be verified with (\ref{eq:global-ads-metric}), (\ref{eq:minimal-standard-off-shell}).

We now apply the covariant phase space formalism to the model.

Following the prescription, we first take a variation of the action $S$ (\ref{eq:minimal-standard-action}) as
\begin{align}
\delta S=&\lim_{r_{\infty} \rightarrow \infty}
\int_{M_{r_{\infty}}} \mathrm{d}^{d+1} x \sqrt{-g}
\Big( \big(\nabla^2\phi-\Delta(\Delta-d)\phi \big) \delta\phi
-\nabla_{\mu} \big(\nabla^{\mu}\phi \delta\phi \big) \Big)
\notag \\
=&\lim_{r_{\infty}\rightarrow \infty}
\bigg[ \int_{M_{r_\infty}} \mathrm{d}^{d+1}x \sqrt{-g}
\big(\nabla^2\phi-\Delta(\Delta-d) \phi \big) \delta \phi
- \int_{\Gamma_{r_\infty}} \mathrm{d}^d x \sqrt{-\gamma} n^\mu \nabla_\mu \phi \delta \phi \notag \\
& + \int_{\Sigma_{f,r_\infty}} \mathrm{d}^d x \sqrt{\sigma} \tau^\mu \nabla_\mu \phi \delta \phi
- \int_{\Sigma_{i,r_\infty}} \mathrm{d}^d x \sqrt{\sigma} \tau^\mu \nabla_\mu \phi \delta \phi \bigg] \notag \\
=&\int_{M} \mathrm{d}^{d+1}x \sqrt{-g} \big(\nabla^2\phi-\Delta(\Delta-d) \phi \big) \delta \phi  \notag \\
&+ \int_{\Sigma_f} \mathrm{d}^d x \sqrt{\sigma} \tau^\mu \nabla_\mu \phi \delta \phi - \int_{\Sigma_i} \mathrm{d}^d x \sqrt{\sigma} \tau^\mu \nabla_\mu \phi \delta \phi .
    \label{eq:minimal-standard-infinite-variation}
\end{align}
Here, in the final expression, the integrals over $M$, $\Sigma_i$, $\Sigma_f$ converge respectively.
And, in deriving (\ref{eq:minimal-standard-infinite-variation}), we have used
\begin{align}
& \sqrt{-g} \big(\nabla^2\phi-\Delta(\Delta-d) \phi \big) \delta \phi = o(r^{-1}) \notag \\
& \sqrt{-\gamma} n^\mu \nabla_\mu \phi \delta \phi = o(r^0) \notag \\
& \sqrt{\sigma} \tau^\mu \nabla_\mu \phi \delta \phi = o(r^{-3})
,
\end{align}
which can be verified with (\ref{eq:global-ads-metric}), (\ref{connection}), (\ref{sigma}), (\ref{tau}), (\ref{gamma}), (\ref{n}),
(\ref{eq:minimal-standard-off-shell}).

From the variation of the action (\ref{eq:minimal-standard-infinite-variation}), we read out the equations of motion
\begin{equation}
\big(\nabla^2 \phi - \Delta (\Delta-d) \phi\big) \big|_{\widetilde{\cal{P}}} = 0 .
    \label{eq:minimal-standard-pre-phase-space}
\end{equation}
And we read out the symplectic potential
\begin{equation}\label{eq:thetafast}
\theta=\int_{\Sigma} \mathrm{d}^d x \sqrt{\sigma} \tau^{\mu} \nabla_{\mu} \phi \delta\phi,
\end{equation}
which is finite, and which is a one-form on the set of configurations.
Then, we define the pre-phase space $\widetilde{\cal{P}}$ as the set of solutions.
And, with the notion of the pre-phase space $\widetilde{\cal{P}}$, we interpret $|_{\widetilde{\cal{P}}}$ in (\ref{eq:minimal-standard-pre-phase-space}) as the pullback from the set of configurations to the pre-phase space $\widetilde{\cal{P}}$.
Then, by taking an exterior derivative of the symplectic potential $\theta$ (\ref{eq:thetafast}) on the set of configurations, we define the symplectic form
\begin{equation}\label{eq:omegafast}
\omega=\int_{\Sigma} \mathrm{d}^d x \sqrt{\sigma}
\big( \tau^{\mu} \nabla_\mu \delta_1 \phi \delta_2 \phi - \delta_1 \phi \tau^{\mu} \nabla_\mu \delta_2 \phi \big) ,
\end{equation}
which is a two-form on the set of configurations.
By taking a pullback of the symplectic form $\omega$ from the set of configurations to the pre-phase space $\widetilde{\cal{P}}$, we get the symplectic form on the pre-phase space $\omega|_{\widetilde{\cal{P}}}$.
And we can show that the symplectic form $\omega|_{\widetilde{\cal{P}}}$ is conserved as
\begin{align}\label{eq:conservefast}
&\omega |_{\Sigma_f,\widetilde{\cal{P}}} - \omega|_{\Sigma_i,\widetilde{P}} \notag \\
=&\Big[\int_{\Sigma_{f}} \mathrm{d}^d x \sqrt{\sigma} \tau^\mu
\big(\nabla_\mu \delta_1 \phi \delta_2 \phi - \delta_1 \phi \nabla_\mu \delta_2 \phi \big)
- \int_{\Sigma_{i}} \mathrm{d}^d x \sqrt{\sigma} \tau^\mu
\big( \nabla_\mu \delta_1 \phi \delta_2 \phi - \delta_1 \phi \nabla_\mu \delta_2 \phi \big) \Big] \Big|_{\widetilde{P}} \notag \\
=&\lim_{r_{\infty} \rightarrow \infty}
\Big[\int_{\Sigma_{f,r_{\infty}}} \mathrm{d}^d x \sqrt{\sigma} \tau^\mu
\big( \nabla_\mu \delta_1 \phi \delta_2 \phi - \delta_1 \phi \nabla_\mu \delta_2 \phi \big)
- \int_{\Sigma_{i,r_{\infty}}} \mathrm{d}^d x \sqrt{\sigma} \tau^\mu
\big( \nabla_\mu \delta_1 \phi \delta_2 \phi - \delta_1 \phi \nabla_\mu \delta_2 \phi \big) \notag \\
&- \int_{\Gamma_{r_{\infty}}} \mathrm{d}^d x \sqrt{-\gamma} n^\mu
\big( \nabla_\mu \delta_1 \phi \delta_2 \phi - \delta_1 \phi \nabla_\mu \delta_2 \phi \big)
 \Big] \Big|_{\widetilde{P}} \notag \\
=&\lim_{r_{\infty}\rightarrow \infty}
\int_{M_{r_\infty}} \mathrm{d}^{d+1}x \sqrt{-g} (-1)
\nabla_\mu \big(\nabla^\mu \delta_1 \phi \delta_2 \phi - \delta_1 \phi \nabla^\mu \delta_2 \phi \big)
\Big|_{\widetilde{P}} \notag \\
=&\lim_{r_\infty\to\infty} \int_{M_{r_\infty}} \mathrm{d}^{d+1}x \sqrt{-g}
\Big[-\big(\nabla^2\delta_1 \phi-\Delta(\Delta-d) \delta_1\phi \big) \delta_2 \phi
+\delta_1 \phi \big(\nabla^2 \delta_2 \phi-\Delta(\Delta-d)\delta_2\phi \big) \Big]
\Big|_{\widetilde{P}} \notag \\
=&0.
\end{align}
Here, we have used (\ref{eq:minimal-standard-pre-phase-space}), (\ref{eq:omegafast}).
And we have used
\begin{equation}
\sqrt{-\gamma} n^\mu \big(\nabla_{\mu} \delta_1\phi \delta_2\phi - \delta_1\phi \nabla_{\mu} \delta_2\phi \big) = o(r^0) ,
\end{equation}
which can be verified with (\ref{gamma}), (\ref{n}), (\ref{eq:minimal-standard-off-shell}).

So far, we have reformulated the model to a Hamiltonian system, which is specified by the pre-phase space $\widetilde{\cal{P}}$ and the symplectic form $\omega|_{\widetilde{\cal{P}}}$.

We now apply Noether's theorem to the model for Killing symmetries.

We first specify the Killing symmetries.
Specifically, we represent the Killing symmetries as
\begin{equation}
    X_\xi = \int_M \mathrm{d}^{d+1}x \xi^{\mu} \nabla_{\mu} \phi(x) \frac{\delta}{\delta \phi (x)}.
    \label{eq:minimal-standard-transformation}
\end{equation}
Here, $\xi^{\mu}$ are the Killing fields of the metric (\ref{eq:global-ads-metric}), whose detailed expressions are collected in Appendix \ref{sec:expKfield}.
And, for the application below, we specify that the Killing fields $\xi^{\mu}$ satisfy the Killing equations
\begin{equation}\label{Killingequf}
\nabla_\mu \xi_\nu + \nabla_\nu \xi_\mu = 0, \end{equation}
and the following asymptotic behaviors
\begin{align}
&\xi^A = \mathcal{O}(r^0) \notag \\
&\xi^r = \mathcal{O}(r),
\label{eq:minimal-standard-killing-asymptotics}
\end{align}
with $A=(t,a)$ collectively denoting the boundary coordinate components.

We now show that the Killing symmetries $X_{\xi}$ (\ref{eq:minimal-standard-transformation}) are indeed symmetries in the sense of Noether's theorem.
First, we show that the Killing symmetries $X_{\xi}$ (\ref{eq:minimal-standard-transformation}) preserve the asymptotic boundary conditions (\ref{eq:minimal-standard-off-shell}) as
\begin{equation}
    X_\xi \cdot \delta \phi=o(r^{-\frac{d}{2}})
    \label{eq:minimal-standard-asymptotic-transformation},
\end{equation}
where we have used (\ref{eq:minimal-standard-killing-asymptotics}).
Second, we show that acting the Killing symmetries $X_{\xi}$ (\ref{eq:minimal-standard-transformation}) to the action $S$ (\ref{eq:minimal-standard-action}) produces only terms supported on the initial Cauchy surface $\Sigma_i$ and the final Cauchy surface $\Sigma_f$ as
\begin{align}
X_\xi \cdot \delta S_{}=&
\lim_{r_{\infty} \rightarrow \infty}
\int_{M_{r_{\infty}}} \mathrm{d}^{d+1} x \sqrt{-g}
\nabla_{\rho} \bigg[ \xi^{\rho}
\Big(-\frac{1}{2} g^{\mu\nu} \nabla_{\mu} \phi \nabla_{\nu}\phi -\frac{1}{2} \Delta(\Delta-d)\phi^2 \Big) \bigg]
\notag \\
=&\lim_{r_{\infty}\rightarrow \infty}
\bigg[\int_{\Sigma_{f,r_\infty}} \mathrm{d}^d x \sqrt{\sigma} \tau_\rho \xi^\rho
\Big(\frac{1}{2} g^{\mu\nu} \nabla_\mu \phi \nabla_\nu \phi + \frac{1}{2} \Delta (\Delta-d) \phi^2 \Big) \notag \\
&-\int_{\Sigma_{i,r_\infty}} \mathrm{d}^d x \sqrt{\sigma} \tau_\rho \xi^\rho
\Big(\frac{1}{2}g^{\mu\nu} \nabla_\mu \phi \nabla_\nu \phi + \frac{1}{2}\Delta (\Delta-d) \phi^2 \Big) \notag \\
&-\int_{\Gamma_{r_\infty}} \mathrm{d}^d x \sqrt{-\gamma} n_\rho \xi^\rho
\Big( \frac{1}{2} g^{\mu\nu} \nabla_\mu \phi \nabla_\nu \phi + \frac{1}{2} \Delta (\Delta-d) \phi^2 \Big) \bigg] \notag \\
=&\int_{\Sigma_{f}} \mathrm{d}^d x \sqrt{\sigma} \tau_\rho \xi^\rho
\Big( \frac{1}{2} g^{\mu\nu} \nabla_\mu \phi \nabla_\nu \phi + \frac{1}{2} \Delta (\Delta-d) \phi^2 \Big) \notag \\
&-\int_{\Sigma_{i}} \mathrm{d}^d x \sqrt{\sigma} \tau_\rho \xi^\rho
\Big( \frac{1}{2}g^{\mu\nu}  \nabla_\mu \phi \nabla_\nu \phi + \frac{1}{2} \Delta (\Delta-d) \phi^2 \Big) .
    \label{eq:minimal-standard-action-transformation}
\end{align}
Here, in the final expression, the integrals over $\Sigma_i$, $\Sigma_f$ converge respectively.
In deriving (\ref{eq:minimal-standard-action-transformation}), we have used (\ref{Killingequf}). And we have used
\begin{align}
&\sqrt{\sigma} \tau_\rho \xi^\rho
\Big( \frac{1}{2} g^{\mu\nu} \nabla_\mu \phi \nabla_\nu \phi + \frac{1}{2} \Delta (\Delta-d) \phi^2 \Big)=o(r^{-1}) \notag \\
&\sqrt{-\gamma} n_\rho \xi^\rho
\Big( \frac{1}{2} g^{\mu\nu} \nabla_\mu \phi \nabla_\nu \phi + \frac{1}{2} \Delta (\Delta-d) \phi^2 \Big)=o(r^0),
\end{align}
which can be verified with (\ref{eq:global-ads-metric}), (\ref{sigma}), (\ref{tau}), (\ref{gamma}), (\ref{n}),
(\ref{eq:minimal-standard-off-shell}), (\ref{eq:minimal-standard-killing-asymptotics}).
Altogether, from (\ref{eq:minimal-standard-asymptotic-transformation}) and (\ref{eq:minimal-standard-action-transformation}), we show that the Killing symmetries $X_\xi$ (\ref{eq:minimal-standard-transformation}) are indeed symmetries in the sense of Noether's theorem. And we read out the corresponding $\alpha_{\xi}$ as
\begin{equation}
\alpha_{\xi} =\int_{\Sigma} \mathrm{d}^d x \sqrt{\sigma}
\tau_\rho \xi^\rho \left(\frac{1}{2} g^{\mu\nu} \nabla_\mu \phi \nabla_{\nu} \phi + \frac{1}{2} \Delta (\Delta-d) \phi^2\right),
\label{eq:minimal-standard-alpha}
\end{equation}
which is finite.

We now compute the Noether charges.
Specifically, by applying $X_{\xi}$ (\ref{eq:minimal-standard-transformation}), $\theta$ (\ref{eq:thetafast}), $\alpha_{\xi}$ (\ref{eq:minimal-standard-alpha}) to (\ref{eq:noether-field-charge}), we compute the Noether charges as
\begin{equation}
Q_\xi |_{\widetilde{P}}
=\big(X_\xi \cdot \theta - \alpha_{\xi} \big) \big|_{\widetilde{P}}
=\int_{\Sigma} \mathrm{d}^d x \sqrt{\sigma} \tau^{\mu} \xi^{\nu} T_{0;\mu\nu} \Big|_{\widetilde{P}}.
    \label{eq:minimal-standard-charge}
\end{equation}
Here, $T_{\lambda;\mu\nu}$ is introduced in (\ref{eq:curvature-coupling-T-ads}).
And the expression (\ref{eq:minimal-standard-charge}) is finite, which can be seen from the finiteness of $\theta$ (\ref{eq:thetafast}) and $\alpha_{\xi}$ (\ref{eq:minimal-standard-alpha}).

We now perform two cross checks in terms of Noether's theorem.
First, we show that the Noether charges $Q_{\xi}|_{\widetilde{\cal{P}}}$ (\ref{eq:minimal-standard-charge}) are conserved as
\begin{align}
&Q_\xi|_{\Sigma_f,\widetilde{P}}-Q_\xi|_{\Sigma_i,\widetilde{P}} \notag \\
=& \Big[ \int_{\Sigma_{f}} \mathrm{d}^d x \sqrt{\sigma} \tau^{\mu} \xi^{\nu} T_{0;\mu\nu}
- \int_{\Sigma_{i}} \mathrm{d}^d x \sqrt{\sigma} \tau^{\mu} \xi^{\nu} T_{0;\mu\nu} \Big]  \Big|_{\widetilde{P}} \notag \\
=&\lim_{r_{\infty} \rightarrow \infty}
\bigg[ \int_{\Sigma_{f;r_{\infty}}} \mathrm{d}^{d} x \sqrt{\sigma} \tau^{\mu} \xi^{\nu} T_{0;\mu\nu}
-\int_{\Sigma_{i;r_{\infty}}} \mathrm{d}^d x \sqrt{\sigma} \tau^{\mu} \xi^{\nu} T_{0;\mu\nu}
-\int_{\Gamma_{r_{\infty}}} \mathrm{d}^d x \sqrt{-\gamma} n^{\mu} \xi^{\nu} T_{0;\mu\nu} \bigg] \bigg|_{\widetilde{\cal{P}}}
\notag \\
=&\lim_{r_\infty\to\infty} \int_{M_{r_\infty}} \mathrm{d}^{d+1}x \sqrt{-g}
(-1) \nabla_\mu \big( \xi_\nu T_{0;}^{\phantom{0;}\mu\nu} \big)
\Big|_{\widetilde{P}} \notag \\
=&\lim_{r_\infty\to\infty} \int_{M_{r_\infty}} \mathrm{d}^{d+1}x \sqrt{-g}
\Big[-\xi_{\nu} \nabla_{\mu} T_{0;}^{\phantom{0;}\mu\nu}
-\frac{1}{2} \big(\nabla_\mu \xi_\nu + \nabla_\nu \xi_\mu \big) T_{0;}^{\phantom{0;} \mu\nu} \Big] \Big|_{\widetilde{P}} \notag \\
=& 0.
\label{eq:minimal-standard-charge-conservation}
\end{align}
Here, we have used (\ref{Killingequf}).
We have used
\begin{equation}
\nabla_{\mu}T_{0;}^{\phantom{0;}\mu\nu} \big|_{\widetilde{\cal{P}}}=0,
\end{equation}
which can be shown as
\begin{align}\label{Tconservation}
&\nabla_{\mu} T_{0;}^{\phantom{0;}\mu\nu} \big|_{\widetilde{\cal{P}}} \notag \\
=&\nabla_{\mu} \Big(\nabla^{\mu}\phi \nabla^{\nu}\phi
-\frac{1}{2} g^{\mu\nu} \nabla_{\rho}\phi \nabla^{\rho}\phi-\frac{1}{2} \Delta(\Delta-d) g^{\mu\nu}\phi^2 \Big)
\Big|_{\widetilde{\cal{P}}} \notag \\
=&\big(\nabla^2\phi-\Delta(\Delta-d)\phi \big) \nabla^{\nu}\phi \big|_{\widetilde{\cal{P}}} \notag \\
=&0,
\end{align}
with (\ref{eq:curvature-coupling-T-ads}), (\ref{eq:minimal-standard-pre-phase-space}).
And we have used
\begin{align}
\sqrt{-\gamma} n^{\mu} \xi^{\nu} T_{0;\mu\nu} = o(r^0),
\end{align}
which can be verified with (\ref{eq:global-ads-metric}), (\ref{gamma}), (\ref{n}),
(\ref{eq:curvature-coupling-T-ads}), (\ref{eq:minimal-standard-off-shell}), (\ref{eq:minimal-standard-killing-asymptotics}).
Second, we show that the Noether charges $Q_{\xi}|_{\widetilde{\cal{P}}}$ (\ref{eq:minimal-standard-charge}) are the Hamiltonian generators of the Killing symmetries
$X_{\xi}$ (\ref{eq:minimal-standard-transformation}) as
\begin{align}
&X_\xi \cdot \omega |_{\widetilde{P}} \notag \\
=&\lim_{r_{\infty} \rightarrow \infty}
\int_{\Sigma_{r_{\infty}}} \mathrm{d}^d x \sqrt{\sigma}
\Big( \tau^{\mu} \nabla_\mu \big(\xi^\nu \nabla_\nu \phi \big) \delta \phi
- \xi^\nu \nabla_\nu \phi \tau^{\mu} \nabla_\mu \delta \phi \Big)
\Big|_{\widetilde{P}} \notag \\
=& \lim_{r_\infty\to\infty} \int_{\Sigma_{r_\infty}} \mathrm{d}^d x \sqrt{\sigma}
\bigg[-\tau^{\mu} \xi^{\nu} \delta T_{0;\mu\nu} +
\tau_\nu \nabla_\mu \big(\xi^\mu \nabla^\nu \phi \delta \phi - \xi^\nu \nabla^\mu \phi \delta \phi \big) \notag\\
&+ \tau_\mu \xi^\mu \big(\nabla^2\phi-\Delta(\Delta-d)\phi \big) \delta \phi
+\tau^\mu \big(\nabla_{\mu} \xi_{\nu} + \nabla_{\nu} \xi_{\mu} \big) \nabla^{\nu} \phi \delta \phi
-\nabla_\mu \xi^\mu \tau^\nu \nabla_\nu \phi \delta \phi \bigg]
\bigg|_{\widetilde{P}} \notag \\
=&\lim_{r_\infty\to\infty} \int_{\Sigma_{r_\infty}} \mathrm{d}^d x \sqrt{\sigma}
\bigg[-\tau^{\mu} \xi^{\nu} \delta T_{0;\mu\nu} +
D_{\rho}\Big(\sigma^{\rho}_{\phantom{\rho}\mu} \tau_{\nu}
 \big(\xi^{\mu} \nabla^\nu \phi \delta \phi - \xi^\nu \nabla^{\mu} \phi \delta \phi \big) \Big) \bigg] \bigg|_{\widetilde{\cal{P}}}
\notag \\
=& \lim_{r_\infty\to\infty}
\bigg[- \int_{\Sigma_{r_\infty}} \mathrm{d}^d x \sqrt{\sigma} \tau^{\mu} \xi^{\nu} \delta T_{0;\mu\nu}
+ \int_{\partial\Sigma_{r_\infty}} \mathrm{d}^{d-1}x \sqrt{h} \tilde{n}^\rho \sigma_{\rho}^{\phantom{\rho}\mu} \tau^{\nu}
\big(\xi_{\mu} \nabla_{\nu} \phi \delta \phi - \xi_{\nu} \nabla_{\mu} \phi \delta \phi \big) \bigg] \bigg|_{\widetilde{P}} \notag \\
=&- \delta Q_\xi |_{\widetilde{P}}.
    \label{eq:minimal-standard-hamiltonian-equation}
\end{align}
Here, $D_{\mu}$ denotes the covariant derivative along the Cauchy surface $\Sigma$ associated with the induced metric $\sigma_{\mu\nu}$.
In deriving (\ref{eq:minimal-standard-hamiltonian-equation}), we have used the following relation for an anti-symmetric tensor $S^{\mu\nu}$ as
\begin{equation}\label{totald}
 \tau_{\nu} \nabla_{\mu} S^{\mu\nu}=D_{\rho} \big(\sigma^{\rho}_{\phantom{\rho}\mu} \tau_{\nu}S^{\mu\nu} \big).
\end{equation}
We have used
(\ref{eq:curvature-coupling-T-ads}), (\ref{eq:minimal-standard-pre-phase-space}), (\ref{Killingequf}).
We have used the finiteness of $Q_{\xi}|_{\widetilde{\cal{P}}}$ (\ref{eq:minimal-standard-charge}).
And we have used
\begin{equation}
\sqrt{h} \tilde{n}^{\rho} \sigma_{\rho}^{\phantom{\rho}\mu} \tau^{\nu}
\big(\xi_{\mu} \nabla_{\nu} \phi \delta \phi - \xi_{\nu} \nabla_{\mu} \phi \delta \phi \big) = o(r^0),
\end{equation}
which can be verified with (\ref{eq:global-ads-metric}), (\ref{sigma}), (\ref{tau}), (\ref{eq:h}), (\ref{eq:ntilde}),
(\ref{eq:minimal-standard-off-shell}), (\ref{eq:minimal-standard-killing-asymptotics}).

So far, we have computed the Noether charges $Q_{\xi}|_{\widetilde{\cal{P}}}$ (\ref{eq:minimal-standard-charge}) and shown their finiteness and conservation.
We now show that the Noether charges $Q_{\xi}|_{\widetilde{\cal{P}}}$ reproduce the energy from the metric variation approach reviewed in section \ref{naive}.
Specifically, we reexpress the Noether charges $Q_{\xi}|_{\widetilde{\cal{P}}}$ (\ref{eq:minimal-standard-charge}) as
\begin{align}\label{eq:Qtrf}
&Q_{\xi}|_{\widetilde{\cal{P}}} \notag \\
=&
\bigg[\int_{\Sigma} \mathrm{d}^d x \sqrt{\sigma} \tau^{\mu} \xi^{\nu} T_{0;\mu\nu}
+\lim_{r_{\infty} \rightarrow \infty}
\int_{\Sigma_{r_{\infty}}} \mathrm{d}^d x \sqrt{\sigma}
\Big[2\lambda \tau^{\mu} \xi^{\nu}  \big(\nabla_{\mu}\nabla_{\nu}\phi^2-g_{\mu\nu}\nabla^2\phi^2+d g_{\mu\nu}\phi^2 \big)
\notag \\
&-2\lambda \tau^{\mu} \xi^{\nu}  \big(\nabla_{\mu}\nabla_{\nu}\phi^2-g_{\mu\nu}\nabla^2\phi^2+d g_{\mu\nu}\phi^2 \big) \Big]
\bigg] \bigg|_{\widetilde{\cal{P}}} \notag \\
=&
\Bigg[\int_{\Sigma} \mathrm{d}^dx \sqrt{\sigma} \tau^{\mu} \xi^{\nu} T_{0;\mu\nu}
+\lim_{r_{\infty} \rightarrow \infty}
\int_{\Sigma_{r_{\infty}}} \mathrm{d}^d x \sqrt{\sigma}
\bigg[2\lambda \tau^{\mu} \xi^{\nu} \big(\nabla_{\mu} \nabla_{\nu} \phi^2-g_{\mu\nu} \nabla^2\phi^2+dg_{\mu\nu}\phi^2 \big) \notag \\
&+\lambda \tau_{\nu} \nabla_{\mu}
\Big(2 \big(-\xi^{\mu} \nabla^{\nu} \phi^2+\xi^{\nu} \nabla^{\mu}\phi^2 \big)
+\big(-\nabla^{\mu} \xi^{\nu}+\nabla^{\nu} \xi^{\mu} \big) \phi^2 \Big) \notag \\
&+\lambda \Big(\tau_{\mu} \big( \nabla_{\nu} \nabla^{\nu} \xi^{\mu}-\nabla_{\nu} \nabla^{\mu} \xi^{\nu}-2d \xi^{\mu} \big) \phi^2
-\tau^{\mu} \big(\nabla_{\mu} \xi_{\nu}+\nabla_{\nu} \xi_{\mu} \big) \nabla^{\nu}\phi^2
+2\nabla_{\mu}\xi^{\mu} \tau^{\nu}\nabla_{\nu}\phi^2 \Big) \bigg] \Bigg] \Bigg|_{\widetilde{\cal{P}}} \notag \\
=&\Bigg\{\int_{\Sigma} \mathrm{d}^dx \sqrt{\sigma} \tau^{\mu} \xi^{\nu} T_{0;\mu\nu}
+\lim_{r_{\infty} \rightarrow \infty}
\int_{\Sigma_{r_{\infty}}} \mathrm{d}^d x \sqrt{\sigma}
\Bigg[2\lambda \tau^{\mu} \xi^{\nu} \big(\nabla_{\mu} \nabla_{\nu} \phi^2-g_{\mu\nu} \nabla^2\phi^2+dg_{\mu\nu}\phi^2 \big) \notag \\
&+\lambda D_{\rho} \bigg[ \sigma^{\rho}_{\phantom{\rho}\mu} \tau_{\nu}
\Big(2 \big(-\xi^{\mu} \nabla^{\nu} \phi^2+\xi^{\nu} \nabla^{\mu}\phi^2 \big)
+\big(-\nabla^{\mu} \xi^{\nu}+\nabla^{\nu} \xi^{\mu} \big) \phi^2 \Big) \bigg] \Bigg] \Bigg\} \Bigg|_{\widetilde{\cal{P}}} \notag \\
=&\Bigg[ \int_{\Sigma} \mathrm{d}^d x \sqrt{\sigma} \tau^{\mu} \xi^{\nu} T_{0;\mu\nu}
+\lim_{r_{\infty} \rightarrow \infty}
\bigg[ \int_{\Sigma_{r_{\infty}}} \mathrm{d}^dx \sqrt{\sigma}
2\lambda \tau^{\mu} \xi^{\nu} \big(\nabla_{\mu} \nabla_{\nu} \phi^2-g_{\mu\nu} \nabla^2\phi^2+dg_{\mu\nu}\phi^2 \big) \notag \\
&+\int_{\partial\Sigma_{r_{\infty}}} \mathrm{d}^{d-1} x \sqrt{h}
\lambda \tilde{n}^{\rho} \sigma_{\rho}^{\phantom{\rho}\mu} \tau^{\nu}
\Big(2\big(-\xi_{\mu} \nabla_{\nu}\phi^2+\xi_{\nu} \nabla_{\mu}\phi^2\big)
+\big(-\nabla_{\mu} \xi_{\nu}+\nabla_{\nu} \xi_{\mu} \big) \phi^2 \Big) \bigg] \Bigg] \Bigg|_{\widetilde{\cal{P}}} \notag \\
=&\int_{\Sigma} \mathrm{d}^dx \sqrt{\sigma} \tau^{\mu} \xi^{\nu} T_{\lambda;\mu\nu} \Big|_{\widetilde{\cal{P}}}.
\end{align}
Here, we have used (\ref{Killingequf}), (\ref{totald}).
We have used
\begin{equation}
\nabla_{\nu} \nabla^{\nu} \xi^{\mu}-\nabla_{\nu} \nabla^{\mu} \xi^{\nu}-2d \xi^{\mu}=0,
\end{equation}
which can be verified with (\ref{Riccit}), (\ref{Killingequf}).
And we have used
\begin{align}
&\sqrt{\sigma}  \tau^{\mu} \xi^{\nu}  \big(\nabla_{\mu}\nabla_{\nu}\phi^2-g_{\mu\nu}\nabla^2\phi^2+d g_{\mu\nu}\phi^2 \big)
= o(r^{-1}) \notag \\
&\sqrt{h} \tilde{n}^{\rho} \sigma_{\rho}^{\phantom{\rho}\mu} \tau^{\nu}
\Big(2\big(-\xi_{\mu} \nabla_{\nu}\phi^2+\xi_{\nu} \nabla_{\mu}\phi^2\big)
+\big(-\nabla_{\mu} \xi_{\nu}+\nabla_{\nu} \xi_{\mu} \big) \phi^2 \Big)= o(r^0),
\end{align}
which can be verified with
(\ref{eq:global-ads-metric}), (\ref{connection}), (\ref{sigma}), (\ref{tau}), (\ref{eq:h}), (\ref{eq:ntilde}), (\ref{eq:minimal-standard-off-shell}), (\ref{eq:minimal-standard-killing-asymptotics}).
Then, by setting $\xi^{\mu}=(1,0,\mathbf{0})$ in (\ref{eq:Qtrf}), we reproduce the energy derived in section \ref{naive}.

\subsection{The case $\frac{d}{2}-1<\Delta<\frac{d}{2}$}\label{subsec:minimal-alternative-quantization}

We now consider the case $\frac{d}{2}-1<\Delta<\frac{d}{2}$.

We first introduce the model.
Specifically, we adopt the following asymptotic boundary conditions
\begin{equation}
\phi = r^{-\Delta} \psi(t,\Omega) + o(r^{-\frac{d}{2}}),
    \label{eq:minimal-alternative-off-shell}
\end{equation}
where we allow $\psi(t,\Omega)$ to vary under the variational principle.
We then represent the action as
\begin{align}
S=\lim_{r_{\infty}\rightarrow \infty}
\bigg[\int_{M_{r_\infty}} \mathrm{d}^{d+1}x \sqrt{-g}
\Big(-\frac{1}{2}g^{\mu\nu} \nabla_\mu \phi \nabla_\nu \phi -\frac{1}{2} \Delta (\Delta-d) \phi^2 \Big)
-\int_{\Gamma_{r_\infty}} \mathrm{d}^d x \sqrt{-\gamma} \frac{\Delta}{2} \phi^2\, \bigg].
\label{eq:minimal-alternative-finite-action}
\end{align}
Here, the action $S$ (\ref{eq:minimal-alternative-finite-action}) under the asymptotic boundary conditions (\ref{eq:minimal-alternative-off-shell}) is finite, which can be shown with
\begin{align}\label{finiteasy}
&\sqrt{-g} \Big(-\frac{1}{2} g^{\mu\nu} \nabla_{\mu}\phi \nabla_{\nu}\phi -\frac{1}{2} \Delta(\Delta-d) \phi^2 \Big)
=\frac{\partial}{\partial r}
\bigg[ \sqrt{\bar{h}} \Delta
\Big(\frac{1}{2} r^{-2\Delta+d} \psi^2+r^{-\Delta+d}\psi \big(\phi-r^{-\Delta}\psi \big) \Big) \bigg]+o(r^{-1})
\notag \\
&\sqrt{-\gamma} \frac{\Delta}{2} \phi^2=
\sqrt{\bar{h}} \Delta
\Big(\frac{1}{2} r^{-2\Delta+d}\psi^2+r^{-\Delta+d} \psi \big(\phi-r^{-\Delta}\psi \big) \Big)+o(r^0),
\end{align}
which in turn can be verified with (\ref{eq:global-ads-metric}), (\ref{gamma}), (\ref{eq:minimal-alternative-off-shell}).
As an illustration of several similar finiteness arguments in this paper, we show in more detail the finiteness of (\ref{eq:minimal-alternative-finite-action}) with (\ref{finiteasy}) as
\begin{align}
S=&\lim_{r_{\infty} \rightarrow \infty}
\Bigg\{
\int_{t_i}^{t_f} \mathrm{d}t \int_{0}^{r_0} \mathrm{d}r \int_{S^{d-1}} \mathrm{d}^{d-1} \Omega
\sqrt{-g} \Big(-\frac{1}{2} g^{\mu\nu} \nabla_{\mu}\phi \nabla_{\nu} \phi-\frac{1}{2} \Delta(\Delta-d)\phi^2 \Big) \notag \\
&+\int_{t_i}^{t_f} \mathrm{d}t \int_{r_0}^{r_{\infty}} \mathrm{d}r \int_{S^{d-1}} \mathrm{d}^{d-1} \Omega
\Bigg[\sqrt{-g} \Big(-\frac{1}{2} g^{\mu\nu} \nabla_{\mu}\phi \nabla_{\nu} \phi-\frac{1}{2} \Delta(\Delta-d)\phi^2 \Big) \notag \\
&-\frac{\partial}{\partial r}
\bigg[ \sqrt{\bar{h}} \Delta
\Big(\frac{1}{2} r^{-2\Delta+d} \psi^2+r^{-\Delta+d}\psi \big(\phi-r^{-\Delta}\psi \big) \Big) \bigg] \Bigg] \notag \\
&-\int_{t_i}^{t_f} \mathrm{d}t \int_{S^{d-1}} \mathrm{d}^{d-1}\Omega \sqrt{\bar{h}} \Delta
\Big(\frac{1}{2} r^{-2\Delta+d} \psi^2+r^{-\Delta+d}\psi \big(\phi-r^{-\Delta}\psi \big) \Big) \Big|_{r=r_0} \notag \\
&+\int_{t_i}^{t_f} \mathrm{d} t \int_{S^{d-1}} \mathrm{d}^{d-1} \Omega
\bigg[-\sqrt{-\gamma} \frac{\Delta}{2}\phi^2
+\sqrt{\bar{h}} \Delta \Big(\frac{1}{2} r^{-2\Delta+d} \psi^2+r^{-\Delta+d}\psi \big(\phi-r^{-\Delta}\psi \big) \Big) \bigg]
\bigg|_{r=r_{\infty}}
\Bigg\} \notag \\
=&\int_{t_i}^{t_f} \mathrm{d}t \int_{0}^{r_0} \mathrm{d}r \int_{S^{d-1}} \mathrm{d}^{d-1} \Omega
\sqrt{-g} \Big(-\frac{1}{2} g^{\mu\nu} \nabla_{\mu}\phi \nabla_{\nu} \phi-\frac{1}{2} \Delta(\Delta-d)\phi^2 \Big) \notag \\
&+\int_{t_i}^{t_f} \mathrm{d}t \int_{r_0}^{\infty} \mathrm{d}r \int_{S^{d-1}} \mathrm{d}^{d-1} \Omega
\Bigg[\sqrt{-g} \Big(-\frac{1}{2} g^{\mu\nu} \nabla_{\mu}\phi \nabla_{\nu} \phi-\frac{1}{2} \Delta(\Delta-d)\phi^2 \Big) \notag \\
&-\frac{\partial}{\partial r}
\bigg[ \sqrt{\bar{h}} \Delta
\Big(\frac{1}{2} r^{-2\Delta+d} \psi^2+r^{-\Delta+d}\psi \big(\phi-r^{-\Delta}\psi \big) \Big) \bigg] \Bigg] \notag \\
&-\int_{t_i}^{t_f} \mathrm{d}t \int_{S^{d-1}} \mathrm{d}^{d-1}\Omega \sqrt{\bar{h}} \Delta
\Big(\frac{1}{2} r^{-2\Delta+d} \psi^2+r^{-\Delta+d}\psi \big(\phi-r^{-\Delta}\psi \big) \Big) \Big|_{r=r_0}.
\end{align}

We now apply the covariant phase space formalism to the model.

Following the prescription, we first take a variation of the action $S$ (\ref{eq:minimal-alternative-finite-action}) as
\begin{align}
\delta S =&\lim_{r_{\infty} \rightarrow \infty} \bigg[
\int_{M_{r_\infty}} \mathrm{d}^{d+1}x \sqrt{-g} \big(\nabla^2\phi-\Delta(\Delta-d) \phi \big)  \delta \phi
-\int_{\Gamma_{r_\infty}} \mathrm{d}^d x \sqrt{-\gamma} \big( n^\mu \nabla_\mu \phi + \Delta \phi \big) \delta \phi \notag \\
& + \int_{\Sigma_{f,r_\infty}} \mathrm{d}^d x \sqrt{\sigma} \tau^\mu \nabla_\mu \phi \delta \phi
- \int_{\Sigma_{i,r_\infty}} \mathrm{d}^d x \sqrt{\sigma} \tau^\mu \nabla_\mu \phi \delta \phi \bigg] \notag  \\
=& \lim_{r_\infty\to\infty}
\bigg[\int_{M_{r_\infty}} \mathrm{d}^{d+1}x \sqrt{-g} \big(\nabla^2\phi-\Delta(\Delta-d)\phi \big) \delta \phi
- \int_{\Gamma_{r_\infty}} \mathrm{d}^d x \sqrt{-\gamma} \big(n^\mu \nabla_\mu \phi + \Delta \phi \big) \delta \phi \bigg] \notag \\
& + \int_{\Sigma_{f}} \mathrm{d}^d x \sqrt{\sigma} \tau^\mu \nabla_\mu \phi \delta \phi
- \int_{\Sigma_{i}} \mathrm{d}^d x \sqrt{\sigma} \tau^\mu \nabla_\mu \phi \delta \phi .
\label{eq:minimal-alternative-variation}
\end{align}
Here, in the final expression, the combination of the terms on $M_{r_{\infty}}$ and the terms on $\Gamma_{r_{\infty}}$ converges under the $r_{\infty}\rightarrow \infty$ limit. The integrals over $\Sigma_i$, $\Sigma_f$ converge respectively.
And, in deriving (\ref{eq:minimal-alternative-variation}), we have used
\begin{align}
&\sqrt{-g} \big(\nabla^2\phi-\Delta(\Delta-d)\phi \big) \delta \phi
=\frac{\partial}{\partial r}
\bigg[\sqrt{\bar{h}} \Big(r^{-\Delta+d+1} \partial_r \big(\phi-r^{-\Delta}\psi \big) \delta\psi
+\Delta r^{-\Delta+d} \big(\phi-r^{-\Delta}\psi \big) \delta\psi \Big) \bigg] + o(r^{-1})
\notag \\
&\sqrt{-\gamma} \big(n^\mu \nabla_\mu \phi + \Delta \phi \big) \delta \phi
=\sqrt{\bar{h}} \Big( r^{-\Delta+d+1} \partial_r \big(\phi-r^{-\Delta}\psi \big) \delta\psi
+ \Delta r^{-\Delta+d} \big(\phi-r^{-\Delta}\psi \big) \delta\psi \Big) + o(r^0) \notag \\
&\sqrt{\sigma} \tau^{\mu} \nabla_{\mu} \phi \delta \phi={\cal{O}}(r^{-2\Delta+d-3}),
\end{align}
which can be verified with (\ref{eq:global-ads-metric}), (\ref{connection}), (\ref{sigma}), (\ref{tau}), (\ref{gamma}), (\ref{n}), (\ref{eq:minimal-alternative-off-shell}).

From the variation of the action (\ref{eq:minimal-alternative-variation}), we read out the equations of motion
\begin{equation}\label{eq:equs}
\big(\nabla^2 \phi - \Delta (\Delta-d) \phi \big) \big|_{\widetilde{\cal{P}}}=0.
\end{equation}
We read out the stronger asymptotic boundary conditions
\begin{equation}\label{strongasb}
\phi|_{\widetilde{\cal{P}}}=
\big(r^{-\Delta} \psi(t,\Omega) + o(r^{\Delta-d}) \big) \big|_{\widetilde{\cal{P}}},
\end{equation}
which are viewed as the equations of motion conjugate to the variations of the asymptotic behaviors of the field $\phi$, and which ensure that the terms on $\Gamma_{r_{\infty}}$ in the variation of the action (\ref{eq:minimal-alternative-variation}) vanish on-shell under the $r_{\infty} \rightarrow \infty$ limit.
And we read out the symplectic potential
\begin{equation}
\theta=\int_{\Sigma} \mathrm{d}^d x \sqrt{\sigma} \tau^\mu \nabla_\mu \phi \delta \phi,
 \label{eq:minimal-alternative-symplectic-potential}
\end{equation}
which is finite, and which is a one-form on the set of configurations.

Then, we define the pre-phase space $\widetilde{\cal{P}}$ as the set of solutions.
And, with the notion of the pre-phase space $\widetilde{\cal{P}}$, we interpret $|_{\widetilde{\cal{P}}}$ in (\ref{eq:equs}), (\ref{strongasb}) as a pullback from the set of configurations to the pre-phase space $\widetilde{\cal{P}}$.
Then, by taking an exterior derivative of the symplectic potential $\theta$ (\ref{eq:minimal-alternative-symplectic-potential}) on the set of configurations, we define the symplectic form as
\begin{equation}
\omega=\int_{\Sigma} \mathrm{d}^d x \sqrt{\sigma}
\big(\tau^{\mu} \nabla_\mu \delta_1 \phi \delta_2 \phi - \delta_1 \phi \tau^{\mu} \nabla_\mu \delta_2 \phi \big).
    \label{eq:minimal-alternative-symplectic}
\end{equation}
By taking a pullback of the symplectic form $\omega$ from the set of configurations to the pre-phase space $\widetilde{\cal{P}}$, we get the symplectic form on the pre-phase space $\omega|_{\widetilde{\cal{P}}}$.
And we can show that the symplectic form $\omega|_{\widetilde{\cal{P}}}$ is conserved as
\begin{align}
&\omega |_{\Sigma_f,\widetilde{P}} - \omega |_{\Sigma_i,\widetilde{P}} \notag \\
=&\bigg[\int_{\Sigma_{f}} \mathrm{d}^d x \sqrt{\sigma} \tau^\mu
\big( \nabla_\mu \delta_1 \phi \delta_2 \phi - \delta_1 \phi \nabla_\mu \delta_2 \phi \big)
-\int_{\Sigma_{i}} \mathrm{d}^d x \sqrt{\sigma} \tau^\mu
\big(\nabla_\mu \delta_1 \phi \delta_2 \phi - \delta_1 \phi \nabla_\mu \delta_2 \phi \big) \bigg] \bigg|_{\widetilde{P}} \notag \\
=&\lim_{r_\infty\to\infty}
\bigg[ \int_{\Sigma_{f,r_{\infty}}} \mathrm{d}^d x \sqrt{\sigma} \tau^\mu
\big( \nabla_\mu \delta_1 \phi \delta_2 \phi - \delta_1 \phi \nabla_\mu \delta_2 \phi \big)
-\int_{\Sigma_{i,r_{\infty}}} \mathrm{d}^d x \sqrt{\sigma} \tau^\mu
\big(\nabla_\mu \delta_1 \phi \delta_2 \phi - \delta_1 \phi \nabla_\mu \delta_2 \phi \big) \notag \\
&-\int_{\Gamma_{r_\infty}} \mathrm{d}^d x \sqrt{-\gamma} n^{\mu}
\big(\nabla_{\mu} \delta_1 \phi \delta_2 \phi - \delta_1 \phi \nabla_{\mu} \delta_2 \phi \big) \bigg] \bigg|_{\widetilde{\cal{P}}} \notag \\
=&\lim_{r_\infty\to\infty} \int_{M_{r_\infty}} \mathrm{d}^{d+1}x \sqrt{-g}
(-1) \nabla_\mu \big(\nabla^\mu \delta_1 \phi \delta_2 \phi - \delta_1 \phi \nabla^\mu \delta_2 \phi \big) \bigg] \bigg|_{\widetilde{P}} \notag \\
=&\lim_{r_\infty\to\infty} \int_{M_{r_\infty}} \mathrm{d}^{d+1}x \sqrt{-g}
\Big[-\big(\nabla^2\delta_1\phi-\Delta(\Delta-d)\delta_1\phi \big) \delta_2 \phi
+\delta_1 \phi \big(\nabla^2\delta_2\phi-\Delta(\Delta-d) \delta_2\phi \big) \Big] \Big|_{\widetilde{P}} \notag \\
=&0.
\label{eq:minimal-alternative-symplectic-conservation}
\end{align}
Here, we have used (\ref{eq:equs}).
And we have used
\begin{equation}
\sqrt{-\gamma} n^{\mu} \big(\nabla_{\mu} \delta_1 \phi \delta_2 \phi - \delta_1 \phi \nabla_{\mu} \delta_2 \phi \big)
\big|_{\widetilde{P}}= o(r^0),
\end{equation}
which can be verified with (\ref{gamma}), (\ref{n}), (\ref{strongasb}).

So far, we have reformulated the model to a Hamiltonian system, which is specified by the pre-phase space $\widetilde{\cal{P}}$ and the symplectic form $\omega|_{\widetilde{\cal{P}}}$.

We now apply Noether's theorem to the model for Killing symmetries.

We first specify the Killing symmetries.
Again, we represent the Killing symmetries as
\begin{equation}
    X_\xi = \int_M \mathrm{d}^{d+1}x \xi^\mu \nabla_\mu \phi (x) \frac{\delta}{\delta \phi (x)}.
    \label{eq:minimal-alternative-transformation}
\end{equation}
Here, $\xi^{\mu}$ are the Killing fields of the metric (\ref{eq:global-ads-metric}).
And, for the application below, we specify that the Killing fields $\xi^{\mu}$ satisfy the Killing equations
\begin{equation}\label{Killingequs}
\nabla_{\mu} \xi_{\nu}+\nabla_{\nu} \xi_{\mu}=0,
\end{equation}
and the following asymptotic behaviors
\begin{align}
& \xi^A = \zeta^A (t,\Omega) + \mathcal{O}(r^{-2}) \notag \\
&\xi^r = - r\cdot \frac{1}{d} \hat{D}_A \zeta^A (t,\Omega) + \mathcal{O}(r^{-1}).
    \label{eq:minimal-alternative-killing-asymptotics}
\end{align}
In the expressions (\ref{eq:minimal-alternative-killing-asymptotics}), $A=(t,a)$ collectively denotes the boundary coordinate components.
 $\hat{D}_A$ denotes the covariant derivative along the boundary coordinates associated with the metric
\begin{equation}\label{gammahat}
\hat{\gamma}_{AB} dx^A dx^B=-dt^2+\bar{h}_{ab}(\Omega) d\Omega^a d\Omega^b,
\end{equation}
and with the connection
\begin{equation}\label{connectionhat}
\left\{
\begin{array}{l}
\hat{\Gamma}_{tt}^t=0 \\
\hat{\Gamma}_{tt}^a=0
\end{array} \right.
~~~~~~
\left\{
\begin{array}{l}
\hat{\Gamma}_{ta}^t=0 \\
\hat{\Gamma}_{ta}^b=0
\end{array} \right.
~~~~~~
\left\{
\begin{array}{l}
\hat{\Gamma}_{ab}^t=0 \\
\hat{\Gamma}_{ab}^c=\bar{\Gamma}_{ab}^c
\end{array} \right. .
\end{equation}
And $\zeta^A$ are the conformal Killing fields of the boundary metric $\hat{\gamma}_{AB}$ (\ref{gammahat}) which satisfy
\begin{equation}
\hat{D}_A \big(\hat{\gamma}_{BC} \zeta^C \big)+
\hat{D}_B \big(\hat{\gamma}_{AC} \zeta^C \big)
-\frac{2}{d} \hat{\gamma}_{AB} \hat{D}_C \zeta^C = 0.
    \label{eq:minimal-alternative-boundary-killing}
\end{equation}

We now show that the Killing symmetries $X_{\xi}$ (\ref{eq:minimal-alternative-transformation}) are indeed symmetries in the sense of Noether's theorem.
First, we show that the Killing symmetries $X_{\xi}$ (\ref{eq:minimal-alternative-transformation}) preserve the asymptotic boundary conditions (\ref{eq:minimal-alternative-off-shell}) as
\begin{equation}
    X_\xi \cdot \delta \phi = r^{-\Delta} \big(\zeta^A \hat{D}_A \psi + \frac{\Delta}{d} \hat{D}_A \zeta^A \psi \big) + o(r^{-\frac{d}{2}}),
    \label{eq:minimal-alternative-asymptotic-transformation}
\end{equation}
where we have used (\ref{eq:minimal-alternative-killing-asymptotics}).
Second, we show that acting the Killing symmetries $X_{\xi}$ (\ref{eq:minimal-alternative-transformation}) to the action $S$ (\ref{eq:minimal-alternative-finite-action}) produces only terms supported on the initial Cauchy surface $\Sigma_i$ and the final Cauchy surface $\Sigma_f$ as
\begin{align}
&X_\xi \cdot \delta S \notag \\
=&\lim_{r_{\infty} \rightarrow \infty}
\Bigg\{
\int_{M_{r_{\infty}}} \mathrm{d}^{d+1} x \sqrt{-g}
\nabla_{\rho} \bigg[\xi^{\rho}
\Big(-\frac{1}{2} g^{\mu\nu} \nabla_{\mu}\phi \nabla_{\nu} \phi-\frac{1}{2} \Delta(\Delta-d) \phi^2 \Big) \bigg]
-\int_{\Gamma_{r_{\infty}}} \mathrm{d}^d x \sqrt{-\gamma} \frac{\Delta}{2} \xi^{\mu} \nabla_{\mu} \phi^2 \Bigg\}
\notag \\
=&\lim_{r_{\infty} \rightarrow \infty}
\Bigg\{
\int_{\Sigma_{f,r_{\infty}}} \mathrm{d}^d x \sqrt{\sigma}
\tau_{\rho} \xi^{\rho} \Big(\frac{1}{2} g^{\mu\nu} \nabla_{\mu}\phi \nabla_{\nu}\phi
+\frac{1}{2} \Delta(\Delta-d)\phi^2 \Big) \notag \\
&-\int_{\Sigma_{i,r_{\infty}}} \mathrm{d}^d x \sqrt{\sigma}
\tau_{\rho} \xi^{\rho} \Big(\frac{1}{2} g^{\mu\nu} \nabla_{\mu}\phi \nabla_{\nu}\phi
+\frac{1}{2} \Delta(\Delta-d)\phi^2 \Big)
\notag \\
&-\int_{\Gamma_{r_{\infty}}} \mathrm{d}^d x \sqrt{-\gamma}
\bigg[n_{\rho} \xi^{\rho} \Big(\frac{1}{2} g^{\mu\nu} \nabla_{\mu}\phi \nabla_{\nu} \phi+\frac{1}{2} \Delta(\Delta-d) \phi^2 \Big)
+\frac{\Delta}{2} \xi^{\mu} \nabla_{\mu} \phi^2 \bigg] \Bigg\}
\notag \\
=&\lim_{r_{\infty} \rightarrow \infty}
\Bigg\{
\int_{\Sigma_{f,r_\infty}} \mathrm{d}^d x \sqrt{\sigma} \tau_{\rho} \xi^{\rho}
\Big(\frac{1}{2} g^{\mu\nu} \nabla_{\mu} \phi \nabla_{\nu} \phi + \frac{1}{2} \Delta (\Delta-d) \phi^2 \Big) \notag \\
&-\int_{\Sigma_{i,r_\infty}} \mathrm{d}^d x \sqrt{\sigma} \tau_{\rho} \xi^{\rho}
\Big(\frac{1}{2} g^{\mu\nu} \nabla_{\mu} \phi \nabla_{\nu} \phi + \frac{1}{2} \Delta (\Delta-d) \phi^2 \Big) \notag \\
&+\int_{\Gamma_{r_\infty}} \mathrm{d}^d x \sqrt{-\gamma}
\bigg[\Big(-\frac{1}{2} n_{\rho} \xi^{\rho}
\big(g^{\mu\nu} \nabla_{\mu} \phi \nabla_{\nu} \phi + \Delta^2 \phi^2 + \Delta n^{\mu} \nabla_{\mu} \phi^2 \big)
+\frac{\Delta}{2} \big(\widetilde{D}_{\mu} (\gamma^{\mu}_{\phantom{\mu}\nu} \xi^{\nu})+d n_{\mu} \xi^{\mu} \big) \phi^2 \Big) \notag \\
&-\frac{\Delta}{2} \widetilde{D}_{\mu} \big(\gamma^{\mu}_{\phantom{\mu}\nu} \xi^{\nu} \phi^2 \big) \bigg] \Bigg\} \notag \\
=& \lim_{r_{\infty} \rightarrow \infty}
\bigg[
\int_{\Sigma_{f,r_\infty}} \mathrm{d}^d x \sqrt{\sigma} \tau_{\rho} \xi^{\rho}
\Big(\frac{1}{2} g^{\mu\nu} \nabla_{\mu} \phi \nabla_{\nu} \phi + \frac{1}{2} \Delta (\Delta-d) \phi^2 \Big) \notag \\
&-\int_{\Sigma_{i,r_\infty}} \mathrm{d}^d x \sqrt{\sigma} \tau_{\rho} \xi^{\rho}
\Big(\frac{1}{2} g^{\mu\nu} \nabla_{\mu} \phi \nabla_{\nu} \phi + \frac{1}{2} \Delta (\Delta-d) \phi^2 \Big) \notag \\
&+\int_{\partial \Sigma_{f,r_{\infty}}} \mathrm{d}^{d-1} x
\sqrt{h} \frac{\Delta}{2} \tilde{\tau}_{\mu} \gamma^{\mu}_{\phantom{\mu}\nu} \xi^{\nu} \phi^2
-\int_{\partial \Sigma_{i,r_{\infty}}} \mathrm{d}^{d-1} x
 \sqrt{h} \frac{\Delta}{2} \tilde{\tau}_{\mu} \gamma^{\mu}_{\phantom{\mu}\nu} \xi^{\nu} \phi^2
\bigg]
\notag \\
=&\lim_{r_{\infty} \rightarrow \infty}
\bigg[\int_{\Sigma_{f,r_\infty}} \mathrm{d}^d x \sqrt{\sigma} \tau_\rho \xi^\rho
\Big( \frac{1}{2} g^{\mu\nu} \nabla_\mu \phi \nabla_\nu \phi + \frac{1}{2} \Delta (\Delta-d) \phi^2 \Big)
+ \int_{\partial\Sigma_{f,r_\infty}} \mathrm{d}^{d-1}x \sqrt{h}
\frac{\Delta}{2} \tilde{\tau}_\mu \gamma^{\mu}_{\phantom{\mu}\nu} \xi^\nu \phi^2 \bigg]
\notag \\
&-\lim_{r_{\infty} \rightarrow \infty}
\bigg[ \int_{\Sigma_{i,r_\infty}} \mathrm{d}^d x \sqrt{\sigma} \tau_\rho \xi^\rho
\Big(\frac{1}{2} g^{\mu\nu} \nabla_\mu \phi \nabla_\nu \phi + \frac{1}{2} \Delta (\Delta-d) \phi^2 \Big)
+ \int_{\partial\Sigma_{i,r_\infty}} \mathrm{d}^{d-1}x \sqrt{h}
\frac{\Delta}{2} \tilde{\tau}_\mu \gamma^{\mu}_{\phantom{\mu}\nu} \xi^\nu \phi^2 \bigg].
    \label{eq:minimal-alternative-action-transformation}
\end{align}
Here, $\widetilde{D}_{\mu}$ denotes the covariant derivative along the cutoff surface $\Gamma_{r_{\infty}}$ associated with the induced metric $\gamma_{\mu\nu}$ (\ref{gamma}) and with the connection
\begin{equation}\label{connectiontilde}
\left\{
\begin{array}{l}
\widetilde{\Gamma}_{tt}^t=0 \\
\widetilde{\Gamma}_{tt}^a=0
\end{array} \right.
~~~~~~
\left\{
\begin{array}{l}
\widetilde{\Gamma}_{ta}^t=0 \\
\widetilde{\Gamma}_{ta}^b=0
\end{array} \right.
~~~~~~
\left\{
\begin{array}{l}
\widetilde{\Gamma}_{ab}^t=0 \\
\widetilde{\Gamma}_{ab}^c=\bar{\Gamma}_{ab}^c
\end{array} \right. .
\end{equation}
In the final expression of (\ref{eq:minimal-alternative-action-transformation}), the terms on the initial Cauchy surface $\Sigma_i$ and on the final Cauchy surface $\Sigma_f$ converge respectively under the $r_{\infty} \rightarrow \infty$ limit.
And, in deriving (\ref{eq:minimal-alternative-action-transformation}), we have used
\begin{align}
&\sqrt{-\gamma} n_{\rho} \xi^{\rho}
\big(g^{\mu\nu} \nabla_{\mu} \phi \nabla_{\nu} \phi + \Delta^2 \phi^2 + \Delta n^{\mu} \nabla_{\mu} \phi^2 \big) = o(r^0) \notag \\
&\sqrt{-\gamma} \big( \widetilde{D}_{\mu} (\gamma^{\mu}_{\phantom{\mu}\nu} \xi^\nu) + d n_{\mu} \xi^{\mu} \big) \phi^2
=\mathcal{O}(r^{-2\Delta+d-2}) \notag \\
&\sqrt{\sigma} \tau_{\rho} \xi^{\rho}
\Big(\frac{1}{2} g^{\mu\nu} \nabla_{\mu}\phi \nabla_{\nu} \phi +\frac{1}{2} \Delta(\Delta-d) \phi^2 \Big)=
\frac{\partial}{\partial r}
\bigg[\sqrt{\bar{h}} \Delta \Big(\frac{1}{2} r^{-2\Delta+d} \zeta^t \psi^2
+r^{-\Delta+d} \zeta^t \psi \big(\phi-r^{-\Delta}\psi \big) \Big) \bigg] +o(r^{-1}) \notag \\
&\sqrt{h} \frac{\Delta}{2} \tilde{\tau}_{\mu} \gamma^{\mu}_{\phantom{\mu}\nu} \xi^{\nu} \phi^2=
-\sqrt{\bar{h}} \Delta \Big(\frac{1}{2} r^{-2\Delta+d} \zeta^t \psi^2
+r^{-\Delta+d} \zeta^t \psi \big(\phi-r^{-\Delta} \psi \big) \Big)+o(r^0),
\end{align}
which can be verified with (\ref{eq:global-ads-metric}), (\ref{sigma}), (\ref{tau}), (\ref{gamma}), (\ref{n}), (\ref{eq:h}), (\ref{eq:tautilde}), (\ref{eq:minimal-alternative-off-shell}), (\ref{eq:minimal-alternative-killing-asymptotics}), (\ref{connectionhat}), (\ref{connectiontilde}).
Altogether, from (\ref{eq:minimal-alternative-asymptotic-transformation}), (\ref{eq:minimal-alternative-action-transformation}), we show that the Killing symmetries $X_{\xi}$ (\ref{eq:minimal-alternative-transformation}) are indeed symmetries in the sense of Noether's theorem.
And we read out the corresponding $\alpha_{\xi}$ as
\begin{equation}
\alpha_{\xi} = \lim_{r_\infty\to\infty}
\bigg[\int_{\Sigma_{r_\infty}} \mathrm{d}^d x \sqrt{\sigma} \tau_{\rho} \xi^{\rho}
\Big(\frac{1}{2} g^{\mu\nu} \nabla_{\mu} \phi \nabla_{\nu} \phi + \frac{1}{2} \Delta (\Delta-d) \phi^2 \Big)
+\int_{\partial\Sigma_{r_\infty}} \mathrm{d}^{d-1}x \sqrt{h}
\frac{\Delta}{2} \tilde{\tau}_{\mu} \gamma^{\mu}_{\phantom{\mu}\nu} \xi^\nu \phi^2
\bigg],
\label{eq:minimal-alternative-alpha}
\end{equation}
which is finite.

We now compute the Noether charges.
Specifically, by applying $X_{\xi}$ (\ref{eq:minimal-alternative-transformation}), $\theta$ (\ref{eq:minimal-alternative-symplectic-potential}), $\alpha_{\xi}$ (\ref{eq:minimal-alternative-alpha}) to (\ref{eq:noether-field-charge}), we compute the Noether charges as
\begin{align}
Q_\xi |_{\widetilde{P}}=&\big(X_\xi \cdot \theta - \alpha_{\xi} \big) \big|_{\widetilde{P}} \notag \\
=& \lim_{r_\infty\to\infty} \bigg[\int_{\Sigma_{r_\infty}} \mathrm{d}^d x \sqrt{\sigma} \tau^{\mu} \xi^{\nu} T_{0;\mu\nu}
- \frac{\Delta}{2} \int_{\partial\Sigma_{r_\infty}} \mathrm{d}^{d-1}x \sqrt{h}
\tilde{\tau}_\mu \gamma^{\mu}_{\phantom{\mu}\nu} \xi^\nu \phi^2 \bigg] \bigg|_{\widetilde{P}}.
\label{eq:minimal-alternative-charge}
\end{align}
Here, $T_{\lambda;\mu\nu}$ is introduced in (\ref{eq:curvature-coupling-T-ads}).
And the expression (\ref{eq:minimal-alternative-charge}) is finite, which can be seen from the finiteness of $\theta$ (\ref{eq:minimal-alternative-symplectic-potential}) and $\alpha_{\xi}$ (\ref{eq:minimal-alternative-alpha}).

We now perform three cross checks in terms of Noether's theorem.
First, we show that the Noether charges $Q_{\xi}|_{\widetilde{\cal{P}}}$ (\ref{eq:minimal-alternative-charge}) are conserved as
\begin{align}
&Q_{\xi} |_{\Sigma_f,\widetilde{P}} - Q_{\xi} |_{\Sigma_i,\widetilde{P}} \\
=& \lim_{r_{\infty} \rightarrow \infty} \bigg[
\int_{\Sigma_{f,r_{\infty}}} \mathrm{d}^d x \sqrt{\sigma} {\tau}^{\mu} \xi^{\nu} T_{0;\mu\nu}
-\int_{\Sigma_{i,r_{\infty}}} \mathrm{d}^d x \sqrt{\sigma} {\tau}^{\mu} \xi^{\nu} T_{0;\mu\nu} \notag \\
&-\frac{\Delta}{2} \int_{\partial\Sigma_{f,r_\infty}} \mathrm{d}^{d-1}x \sqrt{h}
\tilde{\tau}_{\mu} \gamma^{\mu}_{\phantom{\mu}\nu} \xi^{\nu} \phi^2
+\frac{\Delta}{2} \int_{\partial\Sigma_{i,r_\infty}} \mathrm{d}^{d-1}x \sqrt{h}
\tilde{\tau}_{\mu} \gamma^{\mu}_{\phantom{\mu}\nu} \xi^{\nu} \phi^2
 \bigg] \bigg|_{\widetilde{P}}
 \notag \\
=&\lim_{r_{\infty} \rightarrow \infty}
\bigg[\int_{\Sigma_{f,r_\infty}} \mathrm{d}^d x \sqrt{\sigma} \tau^{\mu} \xi^{\nu} T_{0;\mu\nu}
-\int_{\Sigma_{i,r_\infty}} \mathrm{d}^d x \sqrt{\sigma} \tau^{\mu} \xi^{\nu} T_{0;\mu\nu}
-\int_{\Gamma_{r_{\infty}}} \mathrm{d}^d x \sqrt{-\gamma} n^{\mu} \xi^{\nu} T_{0;\mu\nu} \notag \\
&+\int_{\Gamma_{r_{\infty}}} \mathrm{d}^d x \sqrt{-\gamma}
\Big(n^{\mu} \xi^{\nu} T_{0;\mu\nu}
+\frac{\Delta}{2} \widetilde{D}_{\mu} \big(\gamma^{\mu}_{\phantom{\mu}\nu} \xi^{\nu} \phi^2 \big) \Big) \bigg]
\bigg|_{\widetilde{\cal{P}}}
\notag \\
=&\lim_{r_{\infty} \rightarrow \infty}
\Bigg\{
\int_{M_{r_{\infty}}} \mathrm{d}^{d+1}x \sqrt{-g} (-1)\nabla_{\mu} \big(\xi_{\nu} T_{0;}^{\phantom{0;}\mu\nu} \big) \notag \\
&+\int_{\Gamma_{r_\infty}} \mathrm{d}^d x \sqrt{-\gamma}
\bigg[ n_\rho \xi^\rho \Big( (n^{\mu} \nabla_{\mu} \phi )^2 - \frac{1}{2} g^{\mu\nu} \nabla_\mu \phi \nabla_\nu \phi
-\frac{1}{2} \Delta^2 \phi^2 \Big) \notag \\
&+\frac{\Delta}{2} \big(\widetilde{D}_\mu (\gamma^{\mu}_{\phantom{\mu}\nu} \xi^\nu) + d n_\mu \xi^\mu \big) \phi^2
+\big( n^{\mu} \nabla_{\mu} \phi + \Delta \phi \big) \gamma^{\nu}_{\phantom{\nu}\rho} \xi^\rho \widetilde{D}_{\nu} \phi \bigg]
\Bigg\} \Bigg|_{\widetilde{P}} \notag \\
=&0.
\label{eq:minimal-alternative-charge-conservation}
\end{align}
Here, we have used (\ref{Killingequs}). We have used
\begin{equation}
\nabla_{\mu} T_{0;}^{\phantom{0;}\mu\nu} \big|_{\widetilde{\cal{P}}}=0,
\end{equation}
which can be shown with the same algebra as in (\ref{Tconservation}).
And we have used
\begin{align}
&\sqrt{-\gamma} n_{\rho} \xi^{\rho}
\Big( (n^{\mu} \nabla_{\mu} \phi)^2 - \frac{1}{2} g^{\mu\nu} \nabla_{\mu} \phi \nabla_{\nu} \phi - \frac{1}{2} \Delta^2 \phi^2 \Big)
\Big|_{\widetilde{P}} = o(r^0) \notag \\
&\sqrt{-\gamma} \big(\widetilde{D}_{\mu} (\gamma^{\mu}_{\phantom{\mu}\nu} \xi^\nu)
+ d n_{\mu} \xi^{\mu} \big) \phi^2 = {\cal{O}}(r^{-2\Delta+d-2}) \notag \\
&\sqrt{-\gamma} \big(n^{\mu} \nabla_{\mu} \phi + \Delta \phi \big) \gamma^{\nu}_{\phantom{\nu}\rho} \xi^{\rho}
\widetilde{D}_{\nu} \phi \big|_{\widetilde{P}} = o(r^0),
    \label{eq:appendix-alternative-charge-conservation-asymptotics}
\end{align}
which can be verified with (\ref{eq:global-ads-metric}), (\ref{gamma}), (\ref{n}), (\ref{eq:minimal-alternative-off-shell}), (\ref{strongasb}), (\ref{eq:minimal-alternative-killing-asymptotics}) (\ref{connectionhat}), (\ref{connectiontilde}).
Second, we show that the Killing symmetries $X_{\xi}$ (\ref{eq:minimal-alternative-transformation}) preserve the stronger asymptotic boundary conditions (\ref{strongasb}) as
\begin{equation}
X_{\xi} \cdot \delta \phi \big|_{\widetilde{\cal{P}}}=
\bigg[r^{-\Delta} \Big(\zeta^A \hat{D}_A\psi+\frac{\Delta}{d} \hat{D}_A \zeta^A \psi \Big)+o(r^{\Delta-d})\bigg] \bigg|_{\widetilde{\cal{P}}}.
\end{equation}
Third, we show that the Noether charges $Q_{\xi}|_{\widetilde{\cal{P}}}$ (\ref{eq:minimal-alternative-charge}) are the Hamiltonian generators of the Killing symmetries $X_{\xi}$ (\ref{eq:minimal-alternative-transformation}) as
\begin{align}
& X_{\xi} \cdot \omega |_{\widetilde{P}} \notag \\
=& \lim_{r_{\infty} \rightarrow \infty} \bigg[
- \int_{\Sigma_{r_{\infty}}} \mathrm{d}^d x \sqrt{\sigma} \tau^{\mu} \xi^{\nu} \delta T_{0;\mu\nu}
+ \int_{\partial\Sigma_{r_\infty}} \mathrm{d}^{d-1}x \sqrt{h} \tilde{n}^{\rho} \sigma_{\rho}^{\phantom{\rho}\mu} \tau^{\nu}
\big(\xi_{\mu} \nabla_{\nu} \phi \delta \phi - \xi_{\nu} \nabla_{\mu} \phi \delta \phi \big) \bigg]
\bigg|_{\widetilde{P}} \notag \\
=&\lim_{r_\infty\to\infty}
\bigg [- \int_{\Sigma_{r_\infty}} \mathrm{d}^d x \sqrt{\sigma} \tau^{\mu} \xi^{\nu} \delta T_{0;\mu\nu}
+ \frac{\Delta}{2} \int_{\partial\Sigma_{r_\infty}} \mathrm{d}^{d-1}x \sqrt{h}
\tilde{\tau}_\mu \gamma^{\mu}_{\phantom{\mu}\nu} \xi^\nu \delta \phi^2 \bigg]
\bigg|_{\widetilde{P}} \notag \\
=&-\delta Q_\xi |_{\widetilde{P}}.
    \label{eq:minimal-alternative-symplectic-transformation}
\end{align}
Here, we have omitted the algebra similar to that in (\ref{eq:minimal-standard-hamiltonian-equation}).
And we have used
\begin{equation}
\sqrt{h} \Big( \tilde{n}^{\rho} \sigma_{\rho}^{\phantom{\rho}\mu} \tau^\nu
\big(\xi_{\mu} \nabla_{\nu} \phi \delta \phi - \xi_{\nu} \nabla_{\mu} \phi \delta \phi \big)
-\frac{\Delta}{2} \tilde{\tau}_\mu \gamma^\mu{}_{\nu} \xi^\nu \delta \phi^2 \Big) \Big|_{\widetilde{\cal{P}}}=o(r^0) ,
    \label{eq:appendix-alternative-hamiltonian-boundary}
\end{equation}
which can be verified with (\ref{eq:global-ads-metric}), (\ref{sigma}), (\ref{tau}), (\ref{gamma}), (\ref{eq:h}), (\ref{eq:tautilde}), (\ref{eq:ntilde}), (\ref{strongasb}), (\ref{eq:minimal-alternative-killing-asymptotics}).

So far, we have computed the Noether charges $Q_{\xi}|_{\widetilde{\cal{P}}}$ (\ref{eq:minimal-alternative-charge}) and shown their finiteness and conservation.
We now show that the Noether charges $Q_{\xi}|_{\widetilde{\cal{P}}}$  reproduce the energy from the metric variation approach reviewed in section \ref{naive}.
Specifically, we reexpress the Noether charges $Q_{\xi}|_{\widetilde{\cal{P}}}$ (\ref{eq:minimal-alternative-charge}) as
\begin{align}\label{eq:Qtrs}
&Q_\xi |_{\widetilde{P}} \notag \\
=&
\lim_{r_\infty\to\infty}
\bigg[\int_{\Sigma_{r_\infty}} \mathrm{d}^d x \sqrt{\sigma} \tau^{\mu} \xi^{\nu} T_{0;\mu\nu}
-\int_{\partial\Sigma_{r_\infty}} \mathrm{d}^{d-1}x \sqrt{h} \frac{\Delta}{2} \tilde{\tau}_\mu \gamma^\mu{}_\nu \xi^\nu \phi^2
\notag \\
&+\int_{\Sigma_{r_{\infty}}} \mathrm{d}^d x \sqrt{\sigma}
\Big[2\lambda_{*} \tau^{\mu} \xi^{\nu}
\big(\nabla_{\mu} \nabla_{\nu}\phi^2-g_{\mu\nu} \nabla^2\phi^2+dg_{\mu\nu}\phi^2 \big) \notag \\
&-2\lambda_{*} \tau^{\mu} \xi^{\nu}
\big(\nabla_{\mu} \nabla_{\nu}\phi^2-g_{\mu\nu} \nabla^2\phi^2+dg_{\mu\nu}\phi^2 \big) \Big] \bigg] \bigg|_{\widetilde{\cal{P}}}
\notag \\
=&\lim_{r_{\infty} \rightarrow \infty}
\Bigg\{ \int_{\Sigma_{r_{\infty}}} \mathrm{d}^d x \sqrt{\sigma} \tau^{\mu} \xi^{\nu} T_{\lambda_{*};\mu\nu}
\notag \\
&+\int_{\partial\Sigma_{r_{\infty}}} \mathrm{d}^{d-1} x \sqrt{h}
\bigg[\lambda_{*} \tilde{n}^{\rho} \sigma_{\rho}^{\phantom{\rho}\mu} \tau^{\nu}
\Big(2\big(-\xi_{\mu} \nabla_{\nu}\phi^2+\xi_{\nu}\nabla_{\mu}\phi^2 \big)
+\big(-\nabla_{\mu} \xi_{\nu}+\nabla_{\nu} \xi_{\mu} \big) \phi^2 \Big)
-\frac{\Delta}{2} \tilde{\tau}_{\mu} \gamma^{\mu}_{\phantom{\mu}\nu} \xi^{\nu} \phi^2 \bigg]
\Bigg\} \Bigg|_{\widetilde{\cal{P}}}
\notag \\
=&\int_{\Sigma} \mathrm{d}^d x \sqrt{\sigma} \tau^{\mu} \xi^{\nu} T_{\lambda_{*};\mu\nu} \Big|_{\widetilde{\cal{P}}}.
\end{align}
Here, $\lambda_{*}$ is set to
\begin{equation} \lambda_{*}=-\frac{\Delta}{4(2\Delta+1)}.
\end{equation}
In deriving (\ref{eq:Qtrs}), we have omitted the algebra similar to that in (\ref{eq:Qtrf}).
And we have used
\begin{align}
&\sqrt{\sigma} \tau^{\mu} \xi^{\nu} T_{\lambda_{*};\mu\nu} \big|_{\widetilde{\cal{P}}}=o(r^{-1}) \notag \\
&\sqrt{h}
\bigg[\lambda_{*} \tilde{n}^{\rho} \sigma_{\rho}^{\phantom{\rho}\mu} \tau^{\nu}
\Big(2\big(-\xi_{\mu} \nabla_{\nu}\phi^2+\xi_{\nu}\nabla_{\mu}\phi^2 \big)
+\big(-\nabla_{\mu} \xi_{\nu}+\nabla_{\nu} \xi_{\mu} \big) \phi^2 \Big)
-\frac{\Delta}{2} \tilde{\tau}_{\mu} \gamma^{\mu}_{\phantom{\mu}\nu} \xi^{\nu} \phi^2 \bigg]
\bigg|_{\widetilde{\cal{P}}}=o(r^0),
\end{align}
which can be verified with (\ref{eq:global-ads-metric}), (\ref{sigma}), (\ref{tau}), (\ref{gamma}), (\ref{eq:h}), (\ref{eq:tautilde}), (\ref{eq:ntilde}), (\ref{eq:curvature-coupling-T-ads}), (\ref{strongasb}), (\ref{eq:minimal-alternative-killing-asymptotics}).
Then, by setting $\xi^{\mu}=(1,0,\mathbf{0})$ in (\ref{eq:Qtrs}), we reproduce the energy derived in section \ref{naive}.

\subsection{The case $\Delta=\frac{d}{2}$}\label{change}

The treatment for the case $\Delta=\frac{d}{2}$ is almost the same as the case $\frac{d}{2}-1<\Delta<\frac{d}{2}$ in subsection
\ref{subsec:minimal-alternative-quantization}.
Rather than repeating the same presentation, we only list the changes below:
\begin{itemize}
\item In the action $S$ (\ref{eq:minimal-alternative-finite-action}), the terms on $M_{r_{\infty}}$ and the terms on $\Gamma_{r_{\infty}}$ converge respectively under the $r_{\infty} \rightarrow \infty$ limit.
\item In the variation of the action (\ref{eq:minimal-alternative-variation}), the terms on $\Gamma_{r_{\infty}}$ vanish under the $r_{\infty}\rightarrow \infty$ limit. So no stronger asymptotic boundary conditions are required. And references to the stronger asymptotic boundary conditions (\ref{strongasb}) are replaced by references to the asymptotic boundary conditions (\ref{eq:minimal-alternative-off-shell}).
\item In (\ref{eq:minimal-alternative-action-transformation}), (\ref{eq:minimal-alternative-alpha}), (\ref{eq:minimal-alternative-charge}), the terms on $\Sigma_{r_{\infty}}$ and the terms on $\partial \Sigma_{r_{\infty}}$ converge respectively under the $r_{\infty} \rightarrow \infty$ limit.
\end{itemize}

\section{A modified metric variation approach}\label{sec:curvature-coupling-scalar}

In this section, we introduce a modified metric variation approach to computing the Noether charges associated with Killing symmetries.
Here, through an argument, we derive an expression of the Noether charges in terms of the variation of the action with respect to the metric.
\footnote{See \cite{Marolf:2012vvz,Harlow:2019yfa,Hollands:2005ya,Papadimitriou:2005ii,Saharian:2003dr} for some relevant discussions.}

\subsection{A system with no boundary}\label{noboundary}

We now illustrate the main idea of the metric variation approach in a system with no boundary.

We first introduce the model.
Specifically, we work on a $(d+1)$-dimensional manifold with topology $\Sigma \times R$, where $\Sigma$ has no boundary.
We represent the action as
\begin{equation}\label{eq:Snoboundary}
 S=\int_M \mathrm{d}^{d+1} x \sqrt{-g} L[\phi^a;g_{\mu\nu}].
\end{equation}
Here, $M$ is the region sandwiched between the initial Cauchy surface $\Sigma_i$ at $t=t_i$ and the final Cauchy surface $\Sigma_f$ at $t=t_f$.
$\phi^a$ are the dynamical fields, which may have tensor structures. $g_{\mu\nu}$ is the background metric.
And the Lagrangian density $L$ is covariant.

To introduce the metric variation approach, we view the model (\ref{eq:Snoboundary}) as representing a family of systems defined on different background metrics $g_{\mu\nu}$.
From this viewpoint, we introduce the extended set of configurations: the set whose elements are the configurations that specify both the dynamical fields $\phi^a$ and the background metric $g_{\mu\nu}$.
And we view the action $S$ (\ref{eq:Snoboundary}) as a function on the extended set of configurations.
\footnote{We apologize that, by taking use of the functional analysis viewpoint, we make the presentation of this section somewhat repetitive and less intuitive. While, we retain this viewpoint to keep the presentation unambiguous and consistent with the previous sections.}

We now introduce more relevant structures from this viewpoint.

We first take a variation of the action $S$ (\ref{eq:Snoboundary}).
Specifically, we have
\begin{equation}\label{eq:dSnoboundary}
\delta S=\int_M \mathrm{d}^{d+1} x \sqrt{-g} \Big(E_a \delta \phi^a+\frac{1}{2} T^{\mu\nu} \delta g_{\mu\nu} \Big)
+\theta|_{\Sigma_f}-\theta|_{\Sigma_i}.
\end{equation}
Here, the variation is on the extended set of configurations, that is, with respect to both the dynamical fields $\phi^a$ and the background metric $g_{\mu\nu}$.
From the variation of the action (\ref{eq:dSnoboundary}), we read out the equations of motion
\begin{equation}
E_a |_{\widetilde{\cal{P}}^e}=0.
\end{equation}
Here, $\widetilde{\cal{P}}^e$ denotes the subset of the extended set of configurations, in which the configurations satisfy the equations of motion, and which we refer to as the extended pre-phase space.
And $|_{\widetilde{\cal{P}}^e}$ denotes taking a pullback from the extended set of configurations to the extended pre-phase space $\widetilde{\cal{P}}^e$.
From the variation of the action (\ref{eq:dSnoboundary}), we also read out the expression of the stress energy tensor $T_{\mu\nu}$.
And we read out the expression of $\theta$, which is a one-form on the extended set of configurations.

We now act diffeomorphisms to the action $S$.
Specifically, we represent the diffeomorphisms as
\begin{equation}\label{diff}
X_{\xi}=\int \mathrm{d}^{d+1} x \bigg[{\cal{L}}_{\xi} \phi^a(x) \frac{\delta}{\delta \phi^a(x)}
+{\cal{L}}_{\xi} g_{\mu\nu}(x) \frac{\delta}{\delta g_{\mu\nu}(x)} \bigg].
\end{equation}
Here, the diffeomorphism parameters $\xi^{\mu}$ can be any functions on the $(d+1)$-dimensional manifold.
And the diffeomorphisms $X_{\xi}$ (\ref{diff}) are vector fields on the extended set of configurations, which act on both the dynamical fields $\phi^a$ and the background metric $g_{\mu\nu}$.
By acting the diffeomorphisms $X_{\xi}$ (\ref{diff}) to the action $S$ (\ref{eq:Snoboundary}), we get
\begin{align}\label{diffS}
&X_{\xi} \cdot \delta S \notag \\
=&\int_{M} \mathrm{d}^{d+1} x \sqrt{-g} \big(\nabla_{\mu} \xi^{\mu} L+\xi^{\mu} \nabla_{\mu} L \big) \notag \\
=&\int_{M} \mathrm{d}^{d+1} x \sqrt{-g} \nabla_{\mu} (\xi^{\mu} L ) \notag \\
=&-\int_{\Sigma_f} \mathrm{d}^{d} x \sqrt{\sigma} \tau_{\mu} \xi^{\mu} L
+\int_{\Sigma_i} \mathrm{d}^{d} x \sqrt{\sigma} \tau_{\mu} \xi^{\mu} L \notag \\
=&\alpha_{\xi} |_{\Sigma_f}-\alpha_{\xi} |_{\Sigma_i}.
\end{align}
Here, $\alpha_{\xi}$ denotes
\begin{equation}\label{alphadiff}
\alpha_{\xi}=-\int_{\Sigma} \mathrm{d}^{d} x \sqrt{\sigma} \tau_{\mu} \xi^{\mu}L.
\end{equation}
The final expression of (\ref{diffS}) only contains terms supported on the initial Cauchy surface $\Sigma_i$ and the final Cauchy surface $\Sigma_f$.
And, in deriving (\ref{diffS}), we have used the covariance of $L$ as
\begin{equation}
X_{\xi} \cdot \delta L={\cal{L}}_{\xi} L=\xi^{\mu} \nabla_{\mu} L.
\end{equation}

We now define a kind of quantities analogous to the Noether charges in Noether's theorem (\ref{eq:noether-field-charge}).
Specifically, with $X_{\xi}$ (\ref{diff}), $\theta$, $\alpha_{\xi}$ (\ref{alphadiff}), we define the quantities $Q_{\xi}$ as
\begin{equation}\label{Q}
Q_{\xi}=X_{\xi} \cdot \theta-\alpha_{\xi},
\end{equation}
which are functions on the extended set of configurations, and which are closely related to the Noether charges as will be explained below.

We now derive an expression of $Q_{\xi}$ in terms of the stress energy tensor $T_{\mu\nu}$. Specifically, by applying (\ref{diff}) to (\ref{eq:dSnoboundary}), by comparing with (\ref{diffS}), and by taking use of (\ref{Q}), we get
\begin{align}\label{equ}
0=&
\int_{M} \mathrm{d}^{d+1} x \sqrt{-g} \Big(-\nabla_{\mu}T^{\mu\nu}\xi_{\nu}
+E^a {\cal{L}}_{\xi} \phi_a \Big) \notag \\
&+\Big(Q_{\xi} |_{\Sigma_f}-\int_{\Sigma_f} \mathrm{d}^{d-1} x \sqrt{\sigma} \tau^{\mu} \xi^{\nu} T_{\mu\nu} \Big)
-\Big(Q_{\xi} |_{\Sigma_i}-\int_{\Sigma_i} \mathrm{d}^{d-1} x \sqrt{\sigma} \tau^{\mu} \xi^{\nu} T_{\mu\nu} \Big),
\end{align}
which is an equation on the extended set of configurations.
And, by evaluating the equation (\ref{equ}) on the extended pre-phase space $\widetilde{\cal{P}}^e$ and by setting the diffeomorphism parameters $\xi^{\mu}$ arbitrarily, we get
\begin{equation}\label{conservation}
\nabla_{\mu} T^{\mu\nu} |_{\widetilde{\cal{P}}^e}=0,
\end{equation}
and
\begin{equation}\label{QTequ}
Q_{\xi} |_{\widetilde{\cal{P}}^e}=
\int_{\Sigma} \mathrm{d}^{d} x \sqrt{\sigma} \tau^{\mu} \xi^{\nu} T_{\mu\nu} \Big|_{\widetilde{\cal{P}}^e},
\end{equation}
where (\ref{QTequ}) is the desired expression.

We now introduce the metric variation approach.
Here, we only need to specify to a system defined on a specific background metric with Killing symmetries.
Specifically, we set the background metric to a specific one $g_{\mu\nu}$.
And we set the diffeomorphism parameters to the Killing fields $\xi^{\mu}$ of the specified background metric $g_{\mu\nu}$.
Under this setup, we have the following correspondence:
\begin{itemize}
\item The family of systems defined on different background metrics is specified to the system defined on the specified background metric $g_{\mu\nu}$. Here, the set of configurations of the specified system is a subset of the extended set of configurations.
\item The pullback of the action $S$ (\ref{eq:Snoboundary}) from the extended set of configurations to the set of configurations of the specified system is the corresponding action $S$ of the specified system
\item The pullback of the variation of the action (\ref{eq:dSnoboundary}) from the extended set of configurations to the set of configurations of the specified system is the corresponding variation of the action of the specified system.
    Here, the pullback of $\delta g_{\mu\nu}$ from the extended set of configurations to the set of configurations of the specified system vanishes.
\item The intersection between the extended pre-phase space $\widetilde{\cal{P}}^e$ and the set of configurations of the specified system is the corresponding pre-phase space $\widetilde{\cal{P}}$ of the specified system.
     Here, the statement just says that the solutions with the background metrics equal to the specified metric $g_{\mu\nu}$ are precisely the solutions of the specified system.
\item The pullback of the one-form $\theta$ from the extended set of configurations to the set of configurations of the specified system is the corresponding symplectic potential $\theta$ of the specified system.
\item The diffeomorphisms $X_{\xi}$ (\ref{diff}) are tangent to the set of configurations of the specified system. And the restrictions of the diffeomorphisms $X_{\xi}$ (\ref{diff}) to the set of configurations of the specified system are the corresponding Killing symmetries of the specified system
\begin{equation}\label{XK}
X_{\xi}=\int \mathrm{d}^{d+1} x {\cal{L}}_{\xi}\phi^a(x) \frac{\delta}{\delta \phi^a(x)}.
\end{equation}
Here, the statement just says that, the diffeomorphisms generated by the chosen diffeomorphism parameters $\xi^{\mu}$ keep the specified background metric $g_{\mu\nu}$ fixed. And the diffeomorphisms are the Killing symmetries of the specified system.
\item The pullback of the equation for applying diffeomorphisms to the action (\ref{diffS}) from the extended set of configurations to the set of configurations of the specified system is the equation for applying Killing symmetries to the action of the specified system.
\item The pullback of $\alpha_{\xi}$ (\ref{alphadiff}) from the extended set of configurations to the set of configurations of the specified system are the corresponding $\alpha_{\xi}$ of the specified system for the Killing symmetries.
\item The pullback of $Q_{\xi}$ (\ref{Q}) from the extended set of configurations to the set of configurations of the specified system are the corresponding Noether charges $Q_{\xi}$ associated with the Killing symmetries of the specified system.
\item The pullback of the equation (\ref{QTequ}) from the extended pre-phase space $\widetilde{\cal{P}}^e$ to the pre-phase space of the specified system $\widetilde{\cal{P}}$ is
\begin{equation}\label{QT}
Q_{\xi} |_{\widetilde{\cal{P}}}=
\int_{\Sigma} \mathrm{d}^{d} x \sqrt{\sigma} \tau^{\mu} \xi^{\nu} T_{\mu\nu} \Big|_{\widetilde{\cal{P}}}.
\end{equation}
\end{itemize}
By the metric variation approach, we specifically mean the expression (\ref{QT}) to compute the Noether charges $Q_{\xi} |_{\widetilde{\cal{P}}}$ associated with the Killing symmetries $X_{\xi}$ (\ref{XK}) of the specified system.

So far, we have introduced the metric variation approach to computing the Noether charges for systems with no boundaries.
Below, we will generalize the approach to our model, the free scalar field in global AdS$_{d+1}$ spacetime.
There, we will modify the approach to deal with the arising boundary effects.
While, because of the various boundary effects in more general systems, we are satisfied in restricting the discussion to our model, rather than providing a general prescription.

\subsection{Some asymptotic behaviors}

To discuss the metric variation approach in our model, we first introduce some relevant asymptotic behaviors.

We first introduce the asymptotic behaviors of the spacetime geometry.
In the discussion below, we will adopt the following asymptotic boundary conditions for the background metric $g_{\mu\nu}$ as
\begin{align}\label{asymetric}
&g_{rr}=r^{-2}+\mathcal{O}(r^{-4}) \notag \\
&g_{rA}=\mathcal{O}(r^{-1}) \notag \\
&g_{AB}=r^2\hat{\gamma}_{AB}(X)+\mathcal{O}(r^0).
\end{align}
Here, $X^A=(t,\Omega^a)$ denotes the boundary coordinates. $A=(t,a)$ labels the boundary coordinate components.
And $\hat{\gamma}_{AB}$ can be any boundary metric.

For the metric $g_{\mu\nu}$ with the asymptotic boundary conditions (\ref{asymetric}), we compute the asymptotic behaviors of $g^{\mu\nu}$ as
\begin{align}\label{ginvasy}
&g^{rr}=r^2+{\cal{O}}(r^0) \notag \\
&g^{rA}=-\hat{\gamma}^{AB} g_{rB}+{\cal{O}}(r^{-3}) \notag \\
&g^{AB}=r^{-2} \hat{\gamma}^{AB}+{\cal{O}}(r^{-4}),
\end{align}
the asymptotic behaviors of $\sqrt{-g}$ as
\begin{equation}\label{gsqrtasy}
\sqrt{-g}=r^{d-1} \sqrt{-\hat{\gamma}}+{\cal{O}}(r^{d-3}).
\end{equation}
We compute the asymptotic behaviors of the connection as
\begin{align}\label{connectionasy}
&\Gamma_{rr}^r=-r^{-1}+{\cal{O}}(r^{-3}) \notag \\
&\Gamma_{rr}^A=r^{-2} \hat{\gamma}^{AB} \partial_r g_{rB}+r^{-3} \hat{\gamma}^{AB} g_{rB}+{\cal{O}}(r^{-6}) \notag \\
&\Gamma_{rA}^r=-rg_{rA}+{\cal{O}}(r^{-2}) \notag \\
&\Gamma_{rA}^B=r^{-1} \delta_A^{\phantom{A}B}+{\cal{O}}(r^{-3}) \notag \\
&\Gamma_{AB}^r=-r^3 \hat{\gamma}_{AB}+{\cal{O}}(r) \notag \\
&\Gamma_{AB}^C=r \hat{\gamma}_{AB} \hat{\gamma}^{CD} g_{rD}+\hat{\Gamma}_{AB}^C+{\cal{O}}(r^{-2}),
\end{align}
the asymptotic behaviors of the Ricci tensor as
\begin{align}\label{Riccitvar}
&R_{rr}=-dr^{-2}+\mathcal{O}(r^{-4}) \notag \\
& R_{rA}=-d g_{rA}+{\cal{O}}(r^{-3}) \notag \\
&R_{AB}=-dr^2 \hat{\gamma}_{AB}+\mathcal{O}(r^0),
\end{align}
and the asymptotic behaviors of the Ricci scalar as
\begin{equation}\label{Riccisvar}
R=-d(d+1)+\mathcal{O}(r^{-2}),
\end{equation}
where $\hat{\Gamma}_{AB}^C$ is the connection of the boundary metric $\hat{\gamma}_{AB}$.

We introduce the same submanifolds as those introduced around (\ref{eq:finite-truncation-regions}).
And we now compute the asymptotic behaviors of the geometric structures on these submanifolds.

On constant-$t$ surfaces, we compute the asymptotic behaviors of the future pointing unit normal vector as
\begin{align}\label{vartauasy}
&\tau^r=-r\hat{\tau}^A g_{rA}+{\cal{O}}(r^{-2}) \notag \\
&\tau^A=r^{-1} \hat{\tau}^A+{\cal{O}}(r^{-3}),
\end{align}
and
\begin{align}\label{vartaulasy}
&\tau_r=0 \notag \\
&\tau_A=r \hat{\tau}_A+{\cal{O}}(r^{-1}),
\end{align}
the asymptotic behaviors of the induced metric as
\begin{align}
&\sigma_{rr}=r^{-2}+{\cal{O}}(r^{-4}) \notag \\
&\sigma_{rA}=g_{rA} \notag \\
&\sigma_{AB}=r^2 \bar{h}_{AB}+{\cal{O}}(r^0),
\end{align}
and
\begin{align}
&\sigma^{rr}=r^2+{\cal{O}}(r^0) \notag \\
&\sigma^{rA}=-\bar{h}^{AB} g_{rB}+{\cal{O}}(r^{-3}) \notag \\
&\sigma^{AB}=r^{-2} \bar{h}^{AB}+{\cal{O}}(r^{-4}),
\end{align}
the asymptotic behaviors of $\sqrt{\sigma}$ as
\begin{equation}\label{sqrtsigma}
\sqrt{\sigma}=r^{d-2} \sqrt{\bar{h}}+{\cal{O}}(r^{d-4}).
\end{equation}
Here, $\hat{\tau}^A$ is the future pointing unit normal vector on the boundary coordinate system orthogonal to the constant-$t$ surface with respect to the boundary metric $\hat{\gamma}_{AB}$. $\bar{h}_{AB}$ is the induced metric of the boundary metric $\hat{\gamma}_{AB}$ on the constant-$t$ surface as
\begin{equation}
\bar{h}_{AB}=\hat{\gamma}_{AB}+\hat{\tau}_A\hat{\tau}_B.
\end{equation}

On constant-$r$ surfaces, we compute the asymptotic behaviors of the outward pointing unit normal vector as
\begin{align}\label{varnasy}
&n^{r}=r+{\cal{O}}(r^{-1}) \notag \\
&n^{A}=-r^{-1} \hat{\gamma}^{AB} g_{rB}+{\cal{O}}(r^{-4}),
\end{align}
and
\begin{align}\label{varnlasy}
&n_{r}=r^{-1}+{\cal{O}}(r^{-3}) \notag \\
&n_A=0,
\end{align}
the asymptotic behaviors of the induced metric as
\begin{align}\label{gammallasy}
&\gamma_{rr}={\cal{O}}(r^{-4}) \notag \\
&\gamma_{rA}=g_{rA} \notag \\
&\gamma_{AB}=r^2 \hat{\gamma}_{AB}+{\cal{O}}(r^0),
\end{align}
and
\begin{align}\label{gammalu}
&\gamma_{r}^{\phantom{r}r}=0 \notag \\
&\gamma_{r}^{\phantom{r}A}=r^{-2} \hat{\gamma}^{AB} g_{rB}+{\cal{O}}(r^{-5}) \notag \\
&\gamma_{A}^{\phantom{A}r}=0 \notag \\
&\gamma_{A}^{\phantom{A}B}=\delta_A^{\phantom{A}B},
\end{align}
and
\begin{align}\label{gammaul}
&\gamma^{r}_{\phantom{r}r}=0 \notag \\
&\gamma^{r}_{\phantom{r}A}=0 \notag \\
&\gamma^{A}_{\phantom{A}r}=r^{-2} \hat{\gamma}^{AB} g_{rB}+{\cal{O}}(r^{-5}) \notag \\
&\gamma^{A}_{\phantom{A}B}=\delta^A_{\phantom{A}B},
\end{align}
and
\begin{align}\label{gammauasy}
&\gamma^{rr}=\gamma^{rA}=0 \notag \\
&\gamma^{AB}=r^{-2} \hat{\gamma}^{AB}+{\cal{O}}(r^{-4}),
\end{align}
the asymptotic behaviors of $\sqrt{-\gamma}$ as
\begin{equation}\label{sqrtgamma}
\sqrt{-\gamma}=r^d \sqrt{-\hat{\gamma}}+{\cal{O}}(r^{d-2}).
\end{equation}
We compute the asymptotic behaviors of the connection of the induced metric as
\begin{equation}\label{gammatilde}
\widetilde{\Gamma}_{AB}^C=\hat{\Gamma}_{AB}^C+{\cal{O}}(r^{-2}),
\end{equation}
the asymptotic behaviors of the Ricci scalar of the induced metric as
\begin{equation}\label{Rtilde}
\widetilde{R}=r^{-2} \hat{R}+{\cal{O}}(r^{-4}),
\end{equation}
where $\hat{R}$ is the Ricci scalar of the boundary metric $\hat{\gamma}_{AB}$.
We compute the asymptotic behaviors of the extrinsic curvature as
\begin{align}\label{Klasy}
&K_{rr}={\cal{O}}(r^{-4}) \notag \\
&K_{rA}={\cal{O}}(r^{-1}) \notag \\
&K_{AB}=r^2 \hat{\gamma}_{AB}+\mathcal{O}(r^0),
\end{align}
and
\begin{align}\label{Kuasy}
&K^{rr}=K^{rA}=0 \notag \\
&K^{AB}=r^{-2} \hat{\gamma}^{AB}+\mathcal{O}(r^{-4}),
\end{align}
and
\begin{equation}\label{asyK} K=d+\mathcal{O}(r^{-2}).
\end{equation}

On the intersections of constant-$t$ surfaces and constant-$r$ surfaces, we compute the asymptotic behaviors of the future pointing unit normal vector tangent to the constant-$r$ surface and orthogonal to the intersection as
\begin{align}\label{tautildeu}
&\tilde{\tau}^{r}=0 \notag \\
&\tilde{\tau}^A=r^{-1} \hat{\tau}^A+{\cal{O}}(r^{-3}),
\end{align}
and
\begin{align}\label{asytautildel}
&\tilde{\tau}_r=0 \notag \\
&\tilde{\tau}_{A}=r \hat{\tau}_A+{\cal{O}}(r^{-1}),
\end{align}
the asymptotic behaviors of the induced metric as
\begin{align}
&h_{rr}={\cal{O}}(r^{-4}) \notag \\
&h_{rA}={\cal{O}}(r^{-1}) \notag \\
&h_{AB}=r^2 \bar{h}_{AB}+{\cal{O}}(r^0),
\end{align}
and
\begin{align}
&h^{rr}=h^{rA}=0 \notag \\
&h^{AB}=r^{-2} \bar{h}^{AB}+{\cal{O}}(r^{-4}),
\end{align}
and the asymptotic behaviors of $\sqrt{h}$ as
\begin{equation}\label{sqrth}
\sqrt{h}=r^{d-1} \sqrt{\bar{h}}+{\cal{O}}(r^{d-3}).
\end{equation}

We now compute the asymptotic behaviors in terms of the variations of the metric.
Specifically, we compute the asymptotic behaviors of $\delta g_{\mu\nu}$ as
\begin{align}\label{dg}
&\delta g_{rr}={\cal{O}}(r^{-4}) \notag \\
&\delta g_{rA}={\cal{O}}(r^{-1}) \notag \\
&\delta g_{AB}=r^2 \delta \hat{\gamma}_{AB}+{\cal{O}}(r^0),
\end{align}
the asymptotic behaviors of $g^{\mu\nu} \delta g_{\mu\nu}$ as
\begin{equation}\label{dgtrace}
g^{\mu\nu} \delta g_{\mu\nu}=\hat{\gamma}^{AB} \delta \hat{\gamma}_{AB}+{\cal{O}}(r^{-2}),
\end{equation}
and the asymptotic behaviors of $\nabla_{\mu} \delta g_{\nu\rho}$ as
\begin{align}\label{dgd}
&\nabla_{r} \delta g_{rr}={\cal{O}}(r^{-5}) \notag \\
&\nabla_{r} \delta g_{rA}={\cal{O}}(r^{-2}) \notag \\
&\nabla_{r} \delta g_{AB}={\cal{O}}(r^{-1}) \notag \\
&\nabla_A \delta g_{rr}={\cal{O}}(r^{-2}) \notag \\
&\nabla_A \delta g_{rB}=-r \delta \hat{\gamma}_{AB}+{\cal{O}}(r^{-1}) \notag \\
&\nabla_A \delta g_{BC}={\cal{O}}(r^2).
\end{align}

We now introduce the asymptotic behaviors in terms of diffeomorphisms.
In the discussion below, we will consider diffeomorphisms whose diffeomorphism parameters $\xi^{\mu}$ satisfy the following asymptotic behaviors
\begin{align}\label{varxi}
&\xi^r=r \eta(X)+{\cal{O}}(r^{-1}) \notag \\
&\xi^A=\zeta^A(X)+{\cal{O}}(r^{-2}).
\end{align}
Here, $\zeta^A$, $\eta$ can be arbitrary functions of the boundary coordinates.
We now show that the diffeomorphisms ${\cal{L}}_{\xi}$ preserve the asymptotic boundary conditions (\ref{asymetric}) as
\begin{align}\label{asydiff}
&{\cal{L}}_{\xi} g_{rr}={\cal{O}}(r^{-4}) \notag \\
&{\cal{L}}_{\xi} g_{rA}={\cal{O}}(r^{-1}) \notag \\
&{\cal{L}}_{\xi} g_{AB}=r^2 \Big(2\eta \hat{\gamma}_{AB}
+\hat{D}_A \big( \hat{\gamma}_{BC} \zeta^C \big)
+\hat{D}_B \big( \hat{\gamma}_{AC} \zeta^C \big) \Big) +{\cal{O}}(r^0).
\end{align}

\subsection{Generalizing the approach to our model}

We now generalize the metric variation approach illustrated in subsection \ref{noboundary} to our model, the free scalar field in global AdS$_{d+1}$ spacetime.
Here, we revisit the Noether charges computed in section \ref{sec:minimal-coupling-scalar}.
We treat the arising boundary effects systematically.
And, to distinguish from the metric variation approach of the previous literature reviewed in section \ref{naive}, we refer to the current approach as the modified metric variation approach.

Again, according to the value of $\Delta$, we organize the discussion into the following three cases.

\subsubsection{The case $\Delta>\frac{d}{2}$}\label{subsec:curvature-standard-quantization}

We now consider the case $\Delta>\frac{d}{2}$.

We first introduce the model. Specifically, we adopt the asymptotic boundary conditions
\begin{equation}
\phi=o(r^{-\frac{d}{2}})
\label{eq:standard-off-shell}
\end{equation}
for the dynamical field $\phi$.
We adopt the asymptotic boundary conditions (\ref{asymetric}) for the background metric $g_{\mu\nu}$.
And we represent the action as
\begin{equation}\label{eq:standard-finite-action}
S_{\lambda}=
\int_{M} \mathrm{d}^{d+1}x \sqrt{-g}L_{\lambda}
=\lim_{r_{\infty} \rightarrow \infty}
\int_{M_{r_{\infty}}} \mathrm{d}^{d+1}x \sqrt{-g}L_{\lambda},
\end{equation}
with the Lagrangian density $L_{\lambda}$ being
\begin{equation}\label{Llambdaf}
L_{\lambda}=-\frac{1}{2} g^{\mu\nu} \nabla_\mu \phi \nabla_\nu \phi -\frac{1}{2} \Delta (\Delta-d) \phi^2
+ \lambda \big(R+d(d+1)\big) \phi^2,
\end{equation}
and with $\lambda$ being an arbitrary constant.
Here, the action $S_{\lambda}$ (\ref{eq:standard-finite-action}) under the asymptotic boundary conditions (\ref{asymetric}), (\ref{eq:standard-off-shell}) is finite, which can be shown with (\ref{gsqrtasy}) and
\begin{equation}\label{Lasyf}
L_{\lambda}=o(r^{-d}),
\end{equation}
which in turn can be verified with
(\ref{ginvasy}), (\ref{Riccisvar}), (\ref{eq:standard-off-shell}).

We view the model (\ref{eq:standard-finite-action}) as representing a family of systems defined on different background metrics $g_{\mu\nu}$.
From this viewpoint, we introduce the notion of the extended set of configurations: the set whose elements are the configurations that specify both the dynamical field $\phi$ and the background metric $g_{\mu\nu}$, and that satisfy their asymptotic boundary conditions (\ref{asymetric}), (\ref{eq:standard-off-shell}). And we then view the action $S_{\lambda}$ (\ref{eq:standard-finite-action}) as a function on the extended set of configurations.

We now introduce more relevant structures from this viewpoint.

We first take a variation of the action $S_{\lambda}$ (\ref{eq:standard-finite-action}) on the extended set of configurations. Specifically, we have
\begin{align}\label{vardeltaSf}
\delta S_{\lambda}=&
\lim_{r_{\infty} \rightarrow \infty}
\int_{M_{r_{\infty}}} \mathrm{d}^{d+1} x \sqrt{-g}
\Big( E_{\lambda} \delta\phi+\frac{1}{2} T_{\lambda;}^{\phantom{\lambda;}\mu\nu} \delta g_{\mu\nu}
-\nabla_{\mu} \Theta_{\lambda;}^{\phantom{\lambda;}\mu} \Big)
\notag \\
=&\lim_{r_{\infty}\rightarrow \infty} \bigg[
\int_{M_{r_{\infty}}} \mathrm{d}^{d+1}x \sqrt{-g}
\Big(E_{\lambda}\delta\phi+\frac{1}{2}T_{\lambda;}^{\phantom{\lambda;}\mu\nu} \delta g_{\mu\nu} \Big)
-\int_{\Gamma_{r_{\infty}}} \mathrm{d}^d x \sqrt{-\gamma} n_{\mu} \Theta_{\lambda;}^{\phantom{\lambda;}\mu}
\notag \\
&+\int_{\Sigma_{f,r_{\infty}}} \mathrm{d}^d x \sqrt{\sigma} \tau_{\mu} \Theta_{\lambda;}^{\phantom{\lambda;}\mu}
-\int_{\Sigma_{i,r_{\infty}}} \mathrm{d}^d x \sqrt{\sigma} \tau_{\mu} \Theta_{\lambda;}^{\phantom{\lambda;}\mu} \bigg] \notag \\
=&\int_{M} \mathrm{d}^{d+1} x \sqrt{-g}
E_{\lambda} \delta\phi
+\int_{M} \mathrm{d}^{d+1} x \sqrt{-g}\frac{1}{2} T_{\lambda;}^{\phantom{\lambda;}\mu\nu} \delta g_{\mu\nu}
+\theta_{\lambda}|_{\Sigma_f}-\theta_{\lambda}|_{\Sigma_i}.
\end{align}
Here, $E_{\lambda}$, $T_{\lambda;}^{\phantom{\lambda;}\mu\nu}$, $\Theta_{\lambda;}^{\phantom{\lambda;}\mu}$, $\theta_{\lambda}$ denote
\begin{equation}
E_{\lambda}= \nabla^2 \phi - \Delta (\Delta-d) \phi + 2 \lambda \big(R+d(d+1)\big) \phi,
\end{equation}
and
\begin{align}\label{Tf}
T_{\lambda;}^{\phantom{\lambda;}\mu\nu}
=&\nabla^\mu \phi \nabla^\nu \phi - \frac{1}{2} g^{\mu\nu} g^{\rho\sigma} \nabla_\rho \phi \nabla_\sigma \phi
-\frac{1}{2} \Delta (\Delta-d) g^{\mu\nu} \phi^2 \notag \\
&+2 \lambda \Big( \nabla^\mu \nabla^\nu \phi^2 - g^{\mu\nu} \nabla^2 \phi^2
+\big(-R^{\mu\nu} + \frac{1}{2} R g^{\mu\nu} + \frac{1}{2}d(d+1) g^{\mu\nu}\big) \phi^2 \Big),
\end{align}
and
\begin{equation}
\Theta_{\lambda;}^{\phantom{\lambda;}\mu}=\nabla^{\mu} \phi \delta \phi
+\lambda \Big(-g^{\mu\nu} \nabla^{\rho} \delta g_{\nu\rho} \phi^2
+\nabla^{\mu}(g^{\nu\rho} \delta g_{\nu\rho}) \phi^2
+g^{\mu\nu} \delta g_{\nu\rho} \nabla^{\rho}\phi^2
-g^{\nu\rho} \delta g_{\nu\rho} \nabla^{\mu}\phi^2 \Big),
\end{equation}
and
\begin{equation}
\theta_{\lambda}=\int_{\Sigma} \mathrm{d}^d x \sqrt{\sigma} \tau_{\mu} \Theta_{\lambda;}^{\phantom{\lambda;}\mu}.
    \label{eq:standard-symplectic-potential}
\end{equation}
In the final expression of (\ref{vardeltaSf}), the integrals converge respectively.
In deriving (\ref{vardeltaSf}), we have used
\begin{equation}\label{deltaR} \delta R=-R^{\mu\nu}\delta g_{\mu\nu}
+\nabla^{\mu}\nabla^{\nu} \delta g_{\mu\nu}-\nabla^2(g^{\mu\nu}\delta g_{\mu\nu}).
\end{equation}
We have used (\ref{gsqrtasy}), (\ref{vartaulasy}), (\ref{sqrtsigma}), (\ref{varnlasy}), (\ref{sqrtgamma}), (\ref{dg}), (\ref{eq:standard-off-shell}).
And we have used
\begin{equation}
E_{\lambda}=o(r^{-\frac{d}{2}}),
\end{equation}
and
\begin{align}\label{Tasy}
&T_{\lambda;}^{\phantom{\lambda;}rr}=o(r^{-d+2}) \notag \\
&T_{\lambda;}^{\phantom{\lambda;}rA}=o(r^{-d-1}) \notag \\
&T_{\lambda;}^{\phantom{\lambda;}AB}=o(r^{-d-2}),
\end{align}
and
\begin{align}
&\Theta_{\lambda;}^{\phantom{\lambda;}r}=o(r^{-d+1}) \notag \\
&\Theta_{\lambda;}^{\phantom{\lambda;}A}=o(r^{-d-2})
\end{align}
which in turn can be verified with (\ref{ginvasy}), (\ref{connectionasy}), (\ref{Riccitvar}), (\ref{Riccisvar}), (\ref{dg}), (\ref{dgtrace}), (\ref{dgd}), (\ref{eq:standard-off-shell}).

From the variation of the action (\ref{vardeltaSf}), we read out the equations of motion
\begin{equation}\label{equfvar}
E_{\lambda} |_{\widetilde{\cal{P}}^e}=0.
\end{equation}
Here, $\widetilde{\cal{P}}^e$ denotes the subset of the extended set of configurations, in which the configurations satisfy the equations of motion (\ref{equfvar}), and which we refer to as the extended pre-phase space.
And $|_{\widetilde{\cal{P}}^e}$ denotes taking a pullback from the extended set of configurations to the extended pre-phase space $\widetilde{\cal{P}}^e$.
From the variation of the action (\ref{vardeltaSf}), we also read out the expression of the stress energy tensor $T_{\mu\nu}$ as (\ref{Tf}).
And we read out the expression of the one-form $\theta_{\lambda}$ as (\ref{eq:standard-symplectic-potential}).

We now introduce the diffeomorphisms.
Specifically, we represent the diffeomorphisms as
\begin{equation}
X_{\xi} = \int \mathrm{d}^{d+1}x
\Big({\cal{L}}_{\xi} \phi(x) \frac{\delta}{\delta \phi (x)}
+{\cal{L}}_{\xi} g_{\mu\nu}(x) \frac{\delta}{\delta g_{\mu\nu}(x)} \Big).
\label{eq:standard-transformation}
\end{equation}
Here, the diffeomorphism parameters $\xi^{\mu}$ can be any functions that satisfy the asymptotic behaviors (\ref{varxi}).
And the diffeomorphisms $X_{\xi}$ (\ref{eq:standard-transformation}) are vector fields on the extended set of configurations.
For the diffeomorphisms $X_{\xi}$ (\ref{eq:standard-transformation}), we have already shown that they preserve the asymptotic boundary conditions (\ref{asymetric}) for the background metric $g_{\mu\nu}$ in (\ref{asydiff}).
And we can also show that they preserve the asymptotic boundary conditions (\ref{eq:standard-off-shell}) for the dynamical field $\phi$ as
\begin{equation}\label{Xphifast}
X_{\xi} \cdot \delta \phi =o(r^{-\frac{d}{2}}).
\end{equation}

We now act the diffeomorphisms $X_{\xi}$ (\ref{eq:standard-transformation}) to the action $S_{\lambda}$ (\ref{eq:standard-finite-action}).
Specifically, we have
\begin{align}\label{difftoSf}
&X_\xi \cdot \delta S_{\lambda} \notag \\
=&\lim_{r_{\infty} \rightarrow \infty}
\int_{M_{r_{\infty}}} \mathrm{d}^{d+1} \sqrt{-g} \nabla_{\mu} (\xi^{\mu}L_{\lambda})
\notag \\
=&\lim_{r_{\infty} \rightarrow \infty}
\bigg[-\int_{\Sigma_{f,r_{\infty}}} \mathrm{d}^d x \sqrt{\sigma}\tau_{\mu} \xi^{\mu} L_{\lambda}
+\int_{\Sigma_{i,r_{\infty}}} \mathrm{d}^d x \sqrt{\sigma} \tau_{\mu} \xi^{\mu} L_{\lambda}
+\int_{\Gamma_{r_{\infty}}} \mathrm{d}^d x \sqrt{-\gamma} n_{\mu} \xi^{\mu} L_{\lambda} \bigg] \notag \\
=&\alpha_{\lambda;\xi}|_{\Sigma_f}-\alpha_{\lambda;\xi}|_{\Sigma_i}
\end{align}
Here, $\alpha_{\lambda;\xi}$ denotes
\begin{equation}\label{alphaf}
\alpha_{\lambda;\xi}=
-\int_{\Sigma_{f}} \mathrm{d}^d x \sqrt{\sigma} \tau_{\mu} \xi^{\mu} L_{\lambda}.
\end{equation}
The final expression of (\ref{difftoSf}) only contains terms supported on the initial Cauchy surface $\Sigma_i$ and the final Cauchy surface $\Sigma_f$.
In deriving (\ref{difftoSf}), we have used the covariance of $L_{\lambda}$ (\ref{Llambdaf}) as
\begin{equation}
 X_{\xi} \cdot \delta L_{\lambda}=\xi^{\mu} \nabla_{\mu} L_{\lambda}.
\end{equation}
And we have used (\ref{vartaulasy}), (\ref{sqrtsigma}), (\ref{varnlasy}), (\ref{sqrtgamma}), (\ref{varxi}), (\ref{Lasyf}).

For the diffeomorphism $X_{\xi}$ (\ref{eq:standard-transformation}), we consider a kind of relevant quantities $Q_{\lambda;\xi}$ as
\begin{equation}\label{Qf}
Q_{\lambda;\xi}=X_{\xi} \cdot \theta_{\lambda}-\alpha_{\lambda;\xi}.
\end{equation}
And we now derive an expression of $Q_{\lambda;\xi}$ (\ref{Qf}) in terms of the stress energy tensor $T_{\lambda;\mu\nu}$ (\ref{Tf}).
Specifically, by acting the diffeomorphisms $X_{\xi}$ (\ref{eq:standard-transformation}) to the variation of the action (\ref{vardeltaSf}), we get
\begin{align}\label{Stranf}
&X_{\xi} \cdot \delta S_{\lambda} \notag \\
=&\int_{M} \mathrm{d}^{d+1}x \sqrt{-g} E_{\lambda} \xi^{\mu} \nabla_{\mu} \phi
+\lim_{r_{\infty} \rightarrow \infty} \int_{M_{r_{\infty}}} \mathrm{d}^{d+1} x \sqrt{-g}
T_{\lambda;}^{\phantom{\lambda;}\mu\nu} \nabla_{\mu} \xi_{\nu}
+X_{\xi} \cdot \theta_{\lambda}|_{\Sigma_f}-X_{\xi} \cdot \theta_{\lambda}|_{\Sigma_i}
\notag \\
=&\int_{M} \mathrm{d}^{d+1} x \sqrt{-g}
E_{\lambda} \xi^{\mu} \nabla_{\mu} \phi
+\lim_{r_{\infty} \rightarrow \infty}
\int_{M_{r_{\infty}}} \mathrm{d}^{d+1} x \sqrt{-g}
\Big( -\nabla_{\mu} T_{\lambda;}^{\phantom{\lambda;}\mu\nu} \xi_{\nu}
+\nabla_{\mu} (T_{\lambda;}^{\phantom{\lambda;}\mu\nu} \xi_{\nu}) \Big) \notag \\
&+X_{\xi} \cdot \theta_{\lambda}|_{\Sigma_f}-X_{\xi} \cdot \theta_{\lambda}|_{\Sigma_i} \notag \\
=&\int_{M} \mathrm{d}^{d+1} x \sqrt{-g} E_{\lambda} \xi^{\mu} \nabla_{\mu}\phi
+\lim_{r_{\infty} \rightarrow \infty}
\bigg[\int_{M_{r_{\infty}}} \mathrm{d}^{d+1} x \sqrt{-g} (-1)\nabla_{\mu}T_{\lambda;}^{\phantom{\lambda;}\mu\nu} \xi_{\nu} \notag \\
&-\int_{\Sigma_{f,r_{\infty}}} \mathrm{d}^d x \sqrt{\sigma} \tau_{\mu} \xi_{\nu} T_{\lambda;}^{\phantom{\lambda;}\mu\nu}
+\int_{\Sigma_{i,r_{\infty}}} \mathrm{d}^d x \sqrt{\sigma} \tau_{\mu} \xi_{\nu} T_{\lambda;}^{\phantom{\lambda;}\mu\nu}
+\int_{\Gamma_{r_{\infty}}} \mathrm{d}^d x \sqrt{-\gamma} n_{\mu} \xi_{\nu} T_{\lambda;}^{\phantom{\lambda;}\mu\nu} \bigg] \notag \\
&+X_{\xi} \cdot \theta_{\lambda}|_{\Sigma_f}-X_{\xi} \cdot \theta_{\lambda}|_{\Sigma_i} \notag \\
=&\int_{M} \mathrm{d}^{d+1} x \sqrt{-g} E_{\lambda} \xi^{\mu} \nabla_{\mu}\phi
-\int_{M} \mathrm{d}^{d+1} x \sqrt{-g} \nabla_{\mu}T_{\lambda;}^{\phantom{\lambda;}\mu\nu} \xi_{\nu} \notag \\
&+\Big(X_{\xi} \cdot \theta_{\lambda}|_{\Sigma_f}-\int_{\Sigma_f} \mathrm{d}^d x \sqrt{\sigma} \tau^{\mu} \xi^{\nu} T_{\lambda;\mu\nu} \Big)
-\Big(X_{\xi} \cdot \theta_{\lambda}|_{\Sigma_i}-\int_{\Sigma_i} \mathrm{d}^d x \sqrt{\sigma} \tau^{\mu} \xi^{\nu} T_{\lambda;\mu\nu} \Big).
\end{align}
Here, we have used (\ref{asymetric}), (\ref{gsqrtasy}), (\ref{vartaulasy}), (\ref{sqrtsigma}), (\ref{varnlasy}), (\ref{sqrtgamma}), (\ref{varxi}), (\ref{Tasy}).
And we have used
\begin{align}
&\nabla_{\mu}T_{\lambda;}^{\phantom{\lambda;}\mu r}=o(r^{-d+1}) \notag \\
&\nabla_{\mu}T_{\lambda;}^{\phantom{\lambda;}\mu A}=o(r^{-d-2}),
\end{align}
which can be verified with (\ref{connectionasy}), (\ref{Tasy}).
By comparing between (\ref{difftoSf}) and (\ref{Stranf}), and by taking use of (\ref{Qf}), we get
\begin{align}\label{idf}
0=&\int_{M} \mathrm{d}^{d+1} x \sqrt{-g} E_{\lambda} \xi^{\mu} \nabla_{\mu}\phi
-\int_{M} \mathrm{d}^{d+1} x \sqrt{-g} \nabla_{\mu}T^{\mu\nu} \xi_{\nu} \notag \\
&+\Big(Q_{\lambda;\xi}|_{\Sigma_f}-\int_{\Sigma_f} \mathrm{d}^d x \sqrt{\sigma} \tau^{\mu} \xi^{\nu} T_{\lambda;\mu\nu} \Big)
-\Big(Q_{\lambda;\xi}|_{\Sigma_i}-\int_{\Sigma_i} \mathrm{d}^d x \sqrt{\sigma} \tau^{\mu} \xi^{\nu} T_{\lambda;\mu\nu} \Big),
\end{align}
which is an equation on the extended set of configurations.
By evaluating the equation (\ref{idf}) on the extended pre-phase space $\widetilde{\cal{P}}^e$, and by setting the diffeomorphism parameters $\xi^{\mu}$ arbitrarily subject to the asymptotic behaviors (\ref{varxi}), we get
\begin{equation}
\nabla_{\mu} T_{\lambda;}^{\phantom{\lambda;}\mu\nu} \big|_{\widetilde{\cal{P}}^e}=0,
\end{equation}
and
\begin{equation}\label{QTf0}
Q_{\lambda;\xi}|_{\widetilde{\cal{P}}^e}=\int_{\Sigma} \mathrm{d}^d x \sqrt{\sigma} \tau^{\mu} \xi^{\nu} T_{\lambda;\mu\nu}
\Big|_{\widetilde{\cal{P}}^e},
\end{equation}
where (\ref{QTf0}) is the desired expression.

We now introduce the metric variation approach for the system discussed in subsection \ref{subsec:minimal-standard-quantization}.
Here, we only need to specify the family of systems of the model (\ref{eq:standard-finite-action}) to the system defined on global AdS$_{d+1}$ spacetime (\ref{eq:global-ads-metric}), which satisfies the asymptotic boundary conditions of the background metric (\ref{asymetric}).
Specifically, we set the metric to global AdS$_{d+1}$ spacetime.
And we set the diffeomorphism parameters to the Killing fields of global AdS$_{d+1}$ spacetime.
Under this setup, we have the following correspondence:
\begin{itemize}
\item The specified system is exactly the one discussed in subsection \ref{subsec:minimal-standard-quantization}. Here, the statement can be shown with the following two facts. First, the set of configurations of the specified system is the same as the one of the system in subsection \ref{subsec:minimal-standard-quantization}, which can be shown by comparing the asymptotic boundary conditions (\ref{eq:minimal-standard-off-shell}), (\ref{eq:standard-off-shell}).
    Second, the pullback of the action $S_{\lambda}$ (\ref{eq:standard-finite-action}) from the extended set of configurations to the set of configurations of the specified system is exactly the action $S$ (\ref{eq:minimal-standard-action}), which can be shown with (\ref{Riccis}).
\item The intersection between the extended pre-phase space $\widetilde{\cal{P}}^e$ and the set of configurations of the specified system is the corresponding pre-phase space of the specified system $\widetilde{\cal{P}}$.
\item The pullback of the one-form $\theta_{\lambda}$ (\ref{eq:standard-symplectic-potential}) from the extended set of configurations to the set of configurations of the specified system is the corresponding symplectic potential $\theta$ (\ref{eq:thetafast}), which is independent of $\lambda$.
\item The diffeomorphisms $X_{\xi}$ (\ref{eq:standard-transformation}) are tangent to the set of configurations of the specified system. And the restrictions of the diffeomorphisms $X_{\xi}$ (\ref{eq:standard-transformation}) to the set of configurations of the specified system are the corresponding Killing symmetries of the specified system
    \begin{equation}
    X_{\xi}=\int \mathrm{d}^{d+1} x {\cal{L}}_{\xi} \phi(x) \frac{\delta}{\delta \phi(x)}.
    \end{equation}
\item The pullback of $\alpha_{\lambda;\xi}$ (\ref{alphaf}) from the extended set of configurations to the set of configurations of the specified system are the corresponding $\alpha_{\xi}$ (\ref{eq:minimal-standard-alpha}), which are independent of $\lambda$.
\item The pullback of $Q_{\lambda;\xi}$ (\ref{Qf}) from the extended set of configurations to the set of configurations of the specified system are the corresponding Noether charges $Q_{\xi}$ (\ref{eq:minimal-standard-charge}), which are independent of $\lambda$.
\item The pullback of the equation (\ref{QTf0}) from the extended pre-phase space $\widetilde{\cal{P}}^e$ to the pre-phase space of the specified system $\widetilde{\cal{P}}$ is
\begin{equation}\label{QTf}
Q_{\xi} |_{\widetilde{\cal{P}}}=\int_{\Sigma} \mathrm{d}^d x \sqrt{\sigma} \tau^{\mu} \xi^{\nu} T_{\lambda;\mu\nu} \Big|_{\widetilde{\cal{P}}}.
\end{equation}
Here, by taking use of (\ref{Riccit}), (\ref{Riccis}), we simplify $T_{\lambda;\mu\nu}$ (\ref{Tf}) to
\begin{equation}
T_{\lambda;\mu\nu}=
\nabla_{\mu}\phi \nabla_{\nu}\phi-\frac{1}{2} g_{\mu\nu} g^{\rho\sigma} \nabla_{\rho}\phi \nabla_{\sigma} \phi
-\frac{1}{2} \Delta(\Delta-d) g_{\mu\nu} \phi^2 \notag \\
+2\lambda \Big( \nabla_{\mu} \nabla_{\nu} \phi^2-g_{\mu\nu} \nabla^2\phi^2+dg_{\mu\nu}\phi^2 \Big).
\end{equation}
And, for the expression of the Noether charge (\ref{QTf}), although the integrand depends on $\lambda$ explicitly, the complete expression is independent of $\lambda$.
\end{itemize}
We refer to the expression (\ref{QTf}) as the metric variation approach to computing the Noether charges $Q_{\xi}$ associated with the Killing symmetries of the free scalar field in global AdS$_{d+1}$ spacetime.

We can see that the expression computed from the metric variation approach (\ref{QTf}) agrees with the expression computed from the Noether's theorem (\ref{eq:Qtrf}).

\subsubsection{The case $\frac{d}{2}-1<\Delta<\frac{d}{2}$}\label{subsec:curvature-alternative-quantization}

We now consider the case $\frac{d}{2}-1<\Delta<\frac{d}{2}$.

We first introduce the model.
Specifically, we adopt the asymptotic boundary conditions
\begin{equation}
 \phi = r^{-\Delta} \psi(X) + o(r^{-\frac{d}{2}}),
    \label{eq:alternative-off-shell}
\end{equation}
for the dynamical field $\phi$, where we allow $\psi$ varies under the variational principle.
We adopt the asymptotic boundary conditions (\ref{asymetric}) for the background metric $g_{\mu\nu}$.
And we represent the action as
\begin{equation}
S_{\lambda}=
\lim_{r_{\infty} \rightarrow \infty}
\bigg[
\int_{M_{r_\infty}} \mathrm{d}^{d+1}x \sqrt{-g} L_{\lambda}
+\int_{\Gamma_{r_\infty}} \mathrm{d}^d x \sqrt{-\gamma} l_{\lambda}
\bigg],
\label{eq:alternative-finite-action}
\end{equation}
with the Lagrangian density $L_{\lambda}$, $l_{\lambda}$ being
\begin{align}\label{Ll}
L_{\lambda}=&-\frac{1}{2} g^{\mu\nu} \nabla_\mu \phi \nabla_\nu \phi -\frac{1}{2} \Delta (\Delta-d) \phi^2
+\lambda \big(R+d(d+1) \big) \phi^2 \notag \\
l_{\lambda}=& -\frac{\Delta}{2} \phi^2+2\lambda(K-d) \phi^2,
\end{align}
and with $\lambda$ being an arbitrary constant.
Here, the action $S_{\lambda}$ (\ref{eq:alternative-finite-action}) under the asymptotic boundary conditions (\ref{asymetric}), (\ref{eq:alternative-off-shell}) is finite, which can be shown with
\begin{align}\label{asyLl}
&\sqrt{-g}L_{\lambda}=
\frac{\partial}{\partial r} \bigg[ \sqrt{-\hat{\gamma}} \Delta
\Big(\frac{1}{2} r^{-2\Delta+d}\psi^2+r^{-\Delta+d} \psi \big(\phi-r^{-\Delta}\psi \big) \Big) \bigg]+o(r^{-1}) \notag \\
&\sqrt{-\gamma} l_{\lambda}=-\sqrt{-\hat{\gamma}} \Delta
\Big(\frac{1}{2} r^{-2\Delta+d} \psi^2+r^{-\Delta+d} \psi \big(\phi-r^{-\Delta}\psi \big) \Big)+o(r^0).
\end{align}
The asymptotic behaviors (\ref{asyLl}) can be verified with (\ref{gsqrtasy}), (\ref{sqrtgamma}), and
\begin{align}\label{asyLl1}
L_{\lambda}=&-\frac{1}{2} \Delta(2\Delta-d) r^{-2\Delta} \psi^2
+\Delta r^{-\Delta+1} \psi \partial_r\big(\phi-r^{-\Delta}\psi \big)
-\Delta(\Delta-d) r^{-\Delta} \psi \big(\phi-r^{-\Delta}\psi \big)+o(r^{-d}) \notag \\
l_{\lambda}=&-\frac{\Delta}{2} r^{-2\Delta}\psi^2
-\Delta r^{-\Delta} \psi \big(\phi-r^{-\Delta}\psi \big)+o(r^{-d}),
\end{align}
which in turn can be verified with (\ref{ginvasy}), (\ref{Riccisvar}), (\ref{asyK}), (\ref{eq:alternative-off-shell}).
The boundary term
\begin{equation}\label{vanishingterm}
\int_{\Gamma_{r_{\infty}}} \mathrm{d}^d x \sqrt{-\gamma} 2\lambda(K-d)\phi^2
\end{equation}
in the action $S_{\lambda}$ (\ref{eq:alternative-finite-action}) actually vanishes under the $r_{\infty} \rightarrow \infty$ limit, which can be shown with (\ref{sqrtgamma}), (\ref{asyK}), (\ref{eq:alternative-off-shell}).
And the boundary term (\ref{vanishingterm}) is included in the action $S_{\lambda}$ (\ref{eq:alternative-finite-action}) for the convenience of the discussion below.

We view the model (\ref{eq:alternative-finite-action}) as representing a family of systems defined on different background metrics $g_{\mu\nu}$.
From this viewpoint, we introduce the notion of the extended set of configurations: the set whose elements are the configurations that specify both the dynamical field $\phi$ and the background metric $g_{\mu\nu}$, that satisfy their asymptotic boundary conditions (\ref{asymetric}), (\ref{eq:alternative-off-shell}).
And we then view the action $S_{\lambda}$ (\ref{eq:alternative-finite-action}) as a function on the extended set of configurations.

We now introduce more relevant structures from this viewpoint.

We first take a variation of the action $S_{\lambda}$ (\ref{eq:alternative-finite-action}) on the extended set of configurations.
Specifically, we have
\begin{align}\label{dSs}
\delta S_{\lambda}=&
\lim_{r_{\infty} \rightarrow \infty}
\bigg[\int_{M_{r_{\infty}}} \mathrm{d}^{d+1} x \sqrt{-g}
\Big(E_{\lambda}\delta\phi+\frac{1}{2} T_{\lambda;}^{\phantom{\lambda;}\mu\nu} \delta g_{\mu\nu}
-\nabla_{\mu} \Theta_{\lambda;}^{\phantom{\lambda;}\mu} \Big)
+\int_{\Gamma_{r_{\infty}}} \mathrm{d}^d x
\delta \big(\sqrt{-\gamma}l_{\lambda} \big) \bigg] \notag \\
=&\lim_{r_{\infty} \rightarrow \infty}
\bigg[\int_{M_{r_{\infty}}} \mathrm{d}^{d+1} x \sqrt{-g}
 \Big(E_{\lambda} \delta\phi+\frac{1}{2}T_{\lambda;}^{\phantom{\lambda;}\mu\nu}\delta g_{\mu\nu} \Big)
+\int_{\Gamma_{r_{\infty}}} \mathrm{d}^d x
\Big(-\sqrt{-\gamma} n_{\mu} \Theta_{\lambda;}^{\phantom{\lambda;}\mu}+\delta \big(\sqrt{-\gamma} l_{\lambda} \big) \Big) \notag \\
&+\int_{\Sigma_{f,r_{\infty}}} \mathrm{d}^d x \sqrt{\sigma} \tau_{\mu} \Theta_{\lambda;}^{\phantom{\lambda;}\mu}
-\int_{\Sigma_{i,r_{\infty}}} \mathrm{d}^d x \sqrt{\sigma} \tau_{\mu} \Theta_{\lambda;}^{\phantom{\lambda;}\mu} \bigg] \notag \\
=&\lim_{r_{\infty} \rightarrow \infty}
\bigg[\int_{M_{r_{\infty}}} \mathrm{d}^{d+1} x \sqrt{-g}
 \Big(E_{\lambda} \delta\phi+\frac{1}{2}T_{\lambda;}^{\phantom{\lambda;}\mu\nu}\delta g_{\mu\nu} \Big)
+\int_{\Gamma_{r_{\infty}}} \mathrm{d}^d x \sqrt{-\gamma}
\Big(F_{\lambda} \delta \phi+\frac{1}{2} t_{\lambda;}^{\phantom{\lambda;}\mu\nu} \delta g_{\mu\nu}
-\widetilde{D}_{\mu}C_{\lambda;}^{\phantom{\lambda;}\mu} \Big) \notag \\
&+\int_{\Sigma_{f,r_{\infty}}} \mathrm{d}^d x \sqrt{\sigma} \tau_{\mu} \Theta_{\lambda;}^{\phantom{\lambda;}\mu}
-\int_{\Sigma_{i,r_{\infty}}} \mathrm{d}^d x \sqrt{\sigma} \tau_{\mu} \Theta_{\lambda;}^{\phantom{\lambda;}\mu} \bigg] \notag \\
=&\lim_{r_{\infty} \rightarrow \infty}
\bigg[\int_{M_{r_{\infty}}} \mathrm{d}^{d+1} x \sqrt{-g}
 \Big(E_{\lambda} \delta\phi+\frac{1}{2}T_{\lambda;}^{\phantom{\lambda;}\mu\nu}\delta g_{\mu\nu} \Big)
+\int_{\Gamma_{r_{\infty}}} \mathrm{d}^d x \sqrt{-\gamma}
\Big(F_{\lambda} \delta \phi+\frac{1}{2} t_{\lambda;}^{\phantom{\lambda;}\mu\nu} \delta g_{\mu\nu} \Big) \notag \\
&+\int_{\Sigma_{f,r_{\infty}}} \mathrm{d}^d x \sqrt{\sigma} \tau_{\mu} \Theta_{\lambda;}^{\phantom{\lambda;}\mu}
+\int_{\partial\Sigma_{f,r_{\infty}}} \mathrm{d}^{d-1} x \sqrt{h} \tilde{\tau}_{\mu}C_{\lambda;}^{\phantom{\lambda;}\mu}
-\int_{\Sigma_{i,r_{\infty}}} \mathrm{d}^d x \sqrt{\sigma} \tau_{\mu} \Theta_{\lambda;}^{\phantom{\lambda;}\mu}
-\int_{\partial\Sigma_{i,r_{\infty}}} \mathrm{d}^{d-1} x \sqrt{h} \tilde{\tau}_{\mu}C_{\lambda;}^{\phantom{\lambda;}\mu}  \bigg] \notag \\
=&\lim_{r_{\infty} \rightarrow \infty}
\Big(\int_{M_{r_{\infty}}} \mathrm{d}^{d+1} x \sqrt{-g} E_{\lambda}\delta\phi
+\int_{\Gamma_{r_{\infty}}} \mathrm{d}^d x \sqrt{-\gamma} F_{\lambda} \delta\phi \Big) \notag \\
&+\lim_{r_{\infty} \rightarrow \infty}
\Big(\int_{M_{r_{\infty}}} \mathrm{d}^{d+1} x \sqrt{-g} \frac{1}{2} T_{\lambda;}^{\phantom{\lambda;}\mu\nu} \delta g_{\mu\nu}
+\int_{\Gamma_{r_{\infty}}} \mathrm{d}^d x \sqrt{-\gamma} \frac{1}{2} t_{\lambda;}^{\phantom{\lambda;}\mu\nu} \delta g_{\mu\nu} \Big) \notag \\
&+\theta_{\lambda}|_{\Sigma_f}-\theta_{\lambda} |_{\Sigma_i}.
\end{align}
Here, $E_{\lambda}$, $F_{\lambda}$, $T_{\lambda;}^{\phantom{\lambda;}\mu\nu}$, $t_{\lambda;}^{\phantom{\lambda;}\mu\nu}$, $\Theta_{\lambda;}^{\phantom{\lambda;}\mu}$, $C_{\lambda;}^{\phantom{\lambda;}\mu}$, $\theta_{\lambda}$ denote
\begin{align}\label{EF}
E_{\lambda}=&\nabla^2\phi-\Delta(\Delta-d)\phi+2\lambda\big(R+d(d+1)\big)\phi \notag \\
F_{\lambda}=&-n^\mu \nabla_\mu \phi - \Delta \phi + 4 \lambda (K-d) \phi,
\end{align}
and
\begin{align}\label{Tt}
T_{\lambda;}^{\phantom{\lambda;}\mu\nu}=&
\nabla^{\mu}\phi \nabla^{\nu}\phi-\frac{1}{2}g^{\mu\nu} g^{\rho\sigma} \nabla_{\rho}\phi \nabla_{\sigma}\phi
-\frac{1}{2} \Delta(\Delta-d)g^{\mu\nu} \phi^2 \notag \\
&+2\lambda \Big( \nabla^{\mu} \nabla^{\nu}\phi^2-g^{\mu\nu} \nabla^2\phi^2
+\big(-R^{\mu\nu}+\frac{1}{2}R g^{\mu\nu}+\frac{1}{2}d(d+1)g^{\mu\nu} \big) \phi^2 \Big) \notag \\
t_{\lambda;}^{\phantom{\lambda;}\mu\nu}
=&-\frac{\Delta}{2} \gamma^{\mu\nu} \phi^2
+ 2 \lambda \Big(\gamma^{\mu\nu} n^\rho \nabla_\rho \phi^2 +
\big(- K^{\mu\nu} + K \gamma^{\mu\nu} - d \gamma^{\mu\nu}\big) \phi^2 \Big),
\end{align}
and
\begin{align}\label{ThetaC}
\Theta_{\lambda;}^{\phantom{\lambda;}\mu}=&
\nabla^{\mu} \phi \delta \phi
+\lambda \Big(-g^{\mu\nu} \nabla^{\rho} \delta g_{\nu\rho} \phi^2 + \nabla^{\mu}(g^{\nu\rho} \delta g_{\nu\rho})\phi^2
+g^{\mu\nu} \delta g_{\nu\rho} \nabla^{\rho} \phi^2
- g^{\nu\rho} \delta g_{\nu\rho} \nabla^{\mu}\phi^2 \Big) \notag \\
C_{\lambda;}^{\phantom{\lambda;}\mu}=&\lambda \gamma^{\mu\nu} n^{\rho} \delta g_{\nu\rho} \phi^2,
\end{align}
and
\begin{equation}\label{thetalambdas}
\theta_{\lambda}=
\lim_{r_{\infty} \rightarrow \infty}
\Big( \int_{\Sigma_{r_{\infty}}} \mathrm{d}^d x \sqrt{\sigma} \tau_{\mu} \Theta_{\lambda;}^{\phantom{\lambda;}\mu}
+\int_{\partial \Sigma_{r_{\infty}}} \mathrm{d}^{d-1} x \sqrt{h} \tilde{\tau}_{\mu} C_{\lambda;}^{\phantom{\lambda;}\mu} \Big).
\end{equation}
In the final expression of (\ref{dSs}), the two combinations of the terms on $M_{r_{\infty}}$ and the terms on $\Gamma_{r_{\infty}}$ converge respectively under the $r_{\infty}\rightarrow \infty$ limit.
The expression of $\theta_{\lambda}$ (\ref{thetalambdas}) converges under the $r_{\infty} \rightarrow \infty$ limit.
In deriving (\ref{dSs}), we have used (\ref{deltaR}), and
\begin{align}
n_{\mu} \Theta_{\lambda;}^{\phantom{\lambda;}\mu}=&
n^{\mu} \nabla_{\mu} \phi \delta\phi
+\lambda \bigg[ K^{\mu\nu} \delta g_{\mu\nu} \phi^2+n^{\mu} \nabla_{\mu}\big(\gamma^{\nu\rho} \delta g_{\nu\rho} \big) \phi^2 \notag \\
&+2n^{\mu} \nabla_{\mu} n^{\nu} \gamma_{\nu}^{\phantom{\nu}\rho} n^{\sigma} \delta g_{\rho\sigma} \phi^2
-\widetilde{D}_{\mu} \big(\gamma^{\mu\nu} n^{\rho} \delta g_{\nu\rho} \big) \phi^2
-Kn^{\mu}n^{\nu} \delta g_{\mu\nu} \phi^2 \notag \\
&-\gamma^{\mu\nu} \delta g_{\mu\nu} n^{\rho} \nabla_{\rho} \phi^2
+n^{\mu} \delta g_{\mu\nu} \gamma^{\nu\rho} \widetilde{D}_{\rho}\phi^2 \bigg],
\end{align}
and
\begin{equation}
\delta K=\frac{1}{2} n^{\mu} \nabla_{\mu} \big(\gamma^{\nu\rho} \delta g_{\nu\rho}\big)
+n^{\mu} \nabla_{\mu} n^{\nu} \gamma_{\nu}^{\phantom{\nu}\rho} n^{\sigma} \delta g_{\rho\sigma}
-\widetilde{D}_{\mu} \big(\gamma^{\mu\nu} n^{\rho} \delta g_{\nu\rho} \big)-\frac{1}{2}Kn^{\mu}n^{\nu} \delta g_{\mu\nu}.
\end{equation}
We have used
\begin{align}
\sqrt{-g} E_{\lambda} \delta\phi=&
\frac{\partial}{\partial r}
\bigg[\sqrt{-\hat{\gamma}}
\Big(r^{-\Delta+d+1} \partial_r \big(\phi-r^{-\Delta}\psi \big) \delta\psi
+\Delta r^{-\Delta+d} \big(\phi-r^{-\Delta}\psi \big) \delta \psi \Big) \bigg]+o(r^{-1}) \notag \\
\sqrt{-\gamma} F_{\lambda} \delta \phi=&
\sqrt{-\hat{\gamma}} \Big(-r^{-\Delta+d+1} \partial_r \big(\phi-r^{-\Delta}\psi \big) \delta \psi
-\Delta r^{-\Delta+d} \big(\phi-r^{-\Delta} \psi \big) \delta \psi \Big) +o(r^0) \notag \\
\sqrt{-g} \frac{1}{2} T_{\lambda;}^{\phantom{\lambda;}\mu\nu} \delta g_{\mu\nu}=&
\frac{\partial}{\partial r}
\bigg[\sqrt{-\hat{\gamma}} \Big(\frac{1}{4} \big(\Delta+4\lambda(2\Delta+1) \big) r^{-2\Delta+d} \psi^2
-2\lambda r^{-\Delta+d+1} \psi \partial_r \big(\phi-r^{-\Delta}\psi \big) \notag \\
&+\frac{1}{2} \big(\Delta+4\lambda(\Delta+1) \big) r^{-\Delta+d} \psi \big(\phi-r^{-\Delta} \psi \big) \Big)
\hat{\gamma}^{AB} \delta \hat{\gamma}_{AB} \bigg] +o(r^{-1})
 \notag \\
\sqrt{-\gamma} \frac{1}{2} t_{\lambda;}^{\phantom{\lambda;}\mu\nu} \delta g_{\mu\nu}=&
\sqrt{-\hat{\gamma}}
\Big(-\frac{1}{4} \big(\Delta+4\lambda(2\Delta+1) \big) r^{-2\Delta+d} \psi^2
+2\lambda r^{-\Delta+d+1} \psi \partial_r \big(\phi-r^{-\Delta}\psi \big) \notag \\
&-\frac{1}{2} \big(\Delta+4\lambda(\Delta+1)\big) r^{-\Delta+d} \psi \big(\phi-r^{-\Delta}\psi \big)
\Big) \hat{\gamma}^{AB} \delta \hat{\gamma}_{AB}+o(r^0)
\notag \\
\sqrt{\sigma} \tau_{\mu} \Theta_{\lambda;}^{\phantom{\lambda;}\mu}=&{\cal{O}}(r^{-2\Delta+d-3}) \notag \\
\sqrt{h} \tilde{\tau}_{\mu} C_{\lambda;}^{\phantom{\lambda;}\mu}=&{\cal{O}}(r^{-2\Delta+d-2}).
\end{align}
which can be verified with (\ref{gsqrtasy}), (\ref{vartaulasy}), (\ref{sqrtsigma}), (\ref{sqrtgamma}), (\ref{asytautildel}), (\ref{sqrth}), (\ref{dg}), (\ref{eq:alternative-off-shell}), and
\begin{equation}\label{asyE}
E_{\lambda}=r^2 \partial_r^2\big(\phi-r^{-\Delta}\psi\big)
+(d+1)r\partial_r\big(\phi-r^{-\Delta}\psi\big)-\Delta(\Delta-d) \big(\phi-r^{-\Delta}\psi \big)+{\cal{O}}(r^{-\Delta-2}),
\end{equation}
and
\begin{equation}\label{asyF}
F_{\lambda}=- r \partial_r \big(\phi - r^{-\Delta} \psi \big) - \Delta \big(\phi - r^{-\Delta} \psi\big) +\mathcal{O}(r^{-\Delta-2}),
\end{equation}
and
\begin{align}\label{asyT}
T_{\lambda;}^{\phantom{\lambda;}rr}=&
\frac{d}{2} \big(\Delta+4\lambda(2\Delta+1)\big) r^{-2\Delta+2} \psi^2
-(\Delta+4\lambda d) r^{-\Delta+3} \psi \partial_r\big(\phi-r^{-\Delta} \psi \big) \notag \\
&+\big(-\Delta(\Delta-d)+4\lambda d(\Delta+1) \big) r^{-\Delta+2} \psi \big(\phi-r^{-\Delta}\psi \big)
+o(r^{-d+2}) \notag \\
T_{\lambda;}^{\phantom{\lambda;}rA}=&
-\big(\Delta+4\lambda(2\Delta+1) \big) r^{-2\Delta-1} \psi \hat{D}^A \psi
-\frac{d}{2} \big(\Delta+4\lambda(2\Delta+1) \big) r^{-2\Delta} \hat{\gamma}^{AB} g_{rB} \psi^2 \notag \\
&+4\lambda r^{-\Delta} \psi \hat{D}^A \partial_r \big(\phi-r^{-\Delta}\psi \big)
+(1+4\lambda) r^{-\Delta} \hat{D}^A \psi \partial_r \big(\phi-r^{-\Delta}\psi \big)  \notag \\
&-\big(\Delta+4\lambda(\Delta+1) \big) r^{-\Delta-1} \psi \hat{D}^A \big(\phi-r^{-\Delta}\psi \big)
-4\lambda (\Delta+1) r^{-\Delta-1} \hat{D}^A \psi  \big(\phi-r^{-\Delta}\psi \big) \notag \\
&+(\Delta+4\lambda d) r^{-\Delta+1} \hat{\gamma}^{AB} g_{rB} \psi \partial_r \big(\phi-r^{-\Delta} \psi \big) \notag \\
&+\big(\Delta(\Delta-d)-4\lambda d(\Delta+1) \big)r^{-\Delta} \hat{\gamma}^{AB} g_{rB}  \psi \big(\phi-r^{-\Delta} \psi \big)
+o(r^{-d-1})
 \notag \\
T_{\lambda;}^{\phantom{\lambda;}AB}=&\Big(
-\frac{1}{2} (2\Delta-d) \big(\Delta+4\lambda(2\Delta+1)\big)
r^{-2\Delta-2} \psi^2 \notag \\
&-4\lambda r^{-\Delta} \psi \partial_r^2 \big(\phi-r^{-\Delta}\psi \big)
+\big(\Delta+4\lambda(2\Delta-d) \big) r^{-\Delta-1}\psi \partial_r \big(\phi-r^{-\Delta} \psi \big) \notag \\
&-(\Delta-d) \big(\Delta+4\lambda(\Delta+1) \big) r^{-\Delta-2} \psi \big(\phi-r^{-\Delta}\psi \big) \Big) \hat{\gamma}^{AB}
+o(r^{-d-2}),
\end{align}
and
\begin{align}\label{asyt}
t_{\lambda;}^{\phantom{\lambda;}rr}=&0 \notag \\
t_{\lambda;}^{\phantom{\lambda;}rA}=&0 \notag \\
t_{\lambda;}^{\phantom{\lambda;}AB}=&
\Big(-\frac{1}{2}\big(\Delta + 4 \lambda (2\Delta+1) \big) r^{-2\Delta-2} \psi^2
+4\lambda r^{-\Delta-1} \psi \partial_r \big(\phi-r^{-\Delta}\psi \big) \notag \\
&-\big(\Delta+4\lambda(\Delta+1) \big) r^{-\Delta-2} \psi \big(\phi-r^{-\Delta}\psi \big) \Big) \hat{\gamma}^{AB}
+o(r^{-d-2}),
\end{align}
and
\begin{align}\label{asyTheta}
\Theta_{\lambda;}^{\phantom{\lambda;}r}=&
r^{-2\Delta+1} \Big(-\Delta \psi \delta \psi+\lambda(2\Delta+1)\psi^2 \hat{\gamma}^{AB} \delta \hat{\gamma}_{AB} \Big) \notag \\
&+r^{-\Delta+2}\partial_r \big(\phi-r^{-\Delta}\psi \big) \delta \psi
-\Delta r^{-\Delta+1} \psi \delta \big(\phi-r^{-\Delta} \psi \big) \notag \\
&+2\lambda \Big(-r^{-\Delta+2} \psi \partial_r \big(\phi-r^{-\Delta}\psi \big)
+(\Delta+1) r^{-\Delta+1} \psi \big(\phi-r^{-\Delta} \psi \big) \Big) \hat{\gamma}^{AB} \delta \hat{\gamma}_{AB}
+o(r^{-d+1}) \notag \\
\Theta_{\lambda;}^{\phantom{\lambda;}A}=&{\cal{O}}(r^{-2\Delta-2}),
\end{align}
and
\begin{align}\label{asyC}
C_{\lambda;}^{\phantom{\lambda;}r}=&0 \notag \\
C_{\lambda;}^{\phantom{\lambda;}A}=&{\cal{O}}(r^{-2\Delta-2}).
\end{align}
And the asymptotic behaviors (\ref{asyE}), (\ref{asyF}), (\ref{asyT}), (\ref{asyt}), (\ref{asyTheta}), (\ref{asyC}) can be verified with
(\ref{ginvasy}), (\ref{connectionasy}), (\ref{Riccitvar}), (\ref{Riccisvar}), (\ref{varnasy}), (\ref{gammauasy}), (\ref{Kuasy}), (\ref{asyK}), (\ref{dg}), (\ref{dgtrace}), (\ref{dgd}), (\ref{eq:alternative-off-shell}), (\ref{EF}), (\ref{Tt}), (\ref{ThetaC}).

From the variation of the action (\ref{dSs}), we read out the equations of motion
\begin{equation}\label{equsvar}
E_{\lambda}|_{\widetilde{\cal{P}}^e} = 0.
\end{equation}
We read out the stronger asymptotic boundary conditions
\begin{equation}
\phi |_{\widetilde{P}^e}=\big(r^{-\Delta} \psi(X) + o(r^{\Delta-d}) \big) \big|_{\widetilde{\cal{P}}^e},
    \label{eq:alternative-pre-phase-space}
\end{equation}
which are viewed as the equations of motion conjugate to the variations of the asymptotic behaviors of the field $\phi$, and which ensures
\begin{equation}
\lim_{r_\infty\to\infty} \int_{\Gamma_{r_\infty}} \mathrm{d}^d x \sqrt{-\gamma} F_{\lambda} \delta \phi \Big|_{\widetilde{P}^e} = 0.
 \label{eq:alternative-radial-variation}
\end{equation}
In (\ref{equsvar}), (\ref{eq:alternative-pre-phase-space}), $\widetilde{\cal{P}}^e$ denotes the subset of the extended set of configurations, in which the configurations satisfy the equations of motion (\ref{equsvar}) and the stronger asymptotic boundary conditions (\ref{eq:alternative-pre-phase-space}), and which we refer to as the extended pre-phase space. And $|_{\widetilde{\cal{P}}^e}$ denotes taking a pullback from the extended set of configurations to the extended pre-phase space $\widetilde{\cal{P}}^e$.
From the variation of the action (\ref{dSs}), we also read out the expressions of the bulk stress energy tensor $T_{\lambda;}^{\phantom{\lambda;}\mu\nu}$ and the boundary stress energy tensor $t_{\lambda;}^{\phantom{\lambda;}\mu\nu}$ as (\ref{Tt}).
And we read out the expression of the one-form $\theta_{\lambda}$ as (\ref{thetalambdas}).

We now introduce diffeomorphisms. Specifically, we represent the diffeomorphisms as
\begin{equation}
X_\xi = \int_M \mathrm{d}^{d+1}x
\Big( {\cal{L}}_{\xi} \phi (x) \frac{\delta}{\delta \phi (x)}
+{\cal{L}}_{\xi} g_{\mu\nu}(x) \frac{\delta}{\delta g_{\mu\nu}(x)} \Big).
    \label{eq:alternative-transformation}
\end{equation}
Here, the diffeomorphism parameters $\xi^{\mu}$ can be any functions that satisfy the asymptotic behaviors (\ref{varxi}).
And the diffeomorphisms $X_{\xi}$ (\ref{eq:alternative-transformation}) are vector fields on the extended set of configurations.
For the diffeomorphisms $X_{\xi}$ (\ref{eq:alternative-transformation}), we have already shown that they preserve the asymptotic boundary conditions (\ref{asymetric}) for the background metric $g_{\mu\nu}$ in (\ref{asydiff}).
And we can also show that they preserve the asymptotic boundary conditions (\ref{eq:alternative-off-shell}) for the dynamical field $\phi$ as
\begin{equation}
X_\xi \cdot \delta \phi = r^{-\Delta} \big(\zeta^A \partial_A \psi -\Delta \eta \psi \big) + o(r^{-\frac{d}{2}}).
    \label{eq:alternative-asymptotic-transformation}
\end{equation}

We now act the diffeomorphisms $X_{\xi}$ (\ref{eq:alternative-transformation}) to the action $S_{\lambda}$ (\ref{eq:alternative-finite-action}). Specifically, we have
\begin{align}\label{XSs}
&X_\xi \cdot \delta S_{\lambda} \notag \\
=&\lim_{r_{\infty} \rightarrow \infty}
\bigg[\int_{M_{r_{\infty}}} \mathrm{d}^{d+1} x \sqrt{-g}
\nabla_{\mu} (\xi^{\mu}L_{\lambda})
+\int_{\Gamma_{r_{\infty}}} \mathrm{d}^d x X_{\xi} \cdot \delta \big(\sqrt{-\gamma}l_{\lambda} \big) \bigg]
\notag \\
=&\lim_{r_{\infty} \rightarrow \infty}
\bigg[-\int_{\Sigma_{f,r_{\infty}}} \mathrm{d}^d x \sqrt{\sigma} \tau_{\mu} \xi^{\mu} L_{\lambda}
+\int_{\Sigma_{i,r_{\infty}}} \mathrm{d}^d x \sqrt{\sigma} \tau_{\mu} \xi^{\mu} L_{\lambda}
+\int_{\Gamma_{r_{\infty}}}\mathrm{d}^d x
\Big(\sqrt{-\gamma} n_{\mu} \xi^{\mu} L_{\lambda}+X_{\xi} \cdot \delta \big(\sqrt{-\gamma} l_{\lambda} \big) \Big) \bigg]
\notag \\
=&\lim_{r_{\infty} \rightarrow \infty}
\bigg[-\int_{\Sigma_{f,r_{\infty}}} \mathrm{d}^d x \sqrt{\sigma} \tau_{\mu} \xi^{\mu} L_{\lambda}
+\int_{\Sigma_{i,r_{\infty}}} \mathrm{d}^d x \sqrt{\sigma} \tau_{\mu} \xi^{\mu} L_{\lambda}
+\int_{\Gamma_{r_{\infty}}}\mathrm{d}^d x \sqrt{-\gamma}
\Big(-\widetilde{D}_{\mu} \mu_{\lambda;\xi;}^{\phantom{\lambda;\xi;}\mu}+n_{\mu} \xi^{\mu} \nu_{\lambda;\xi} \Big) \bigg] \notag \\
=&\lim_{r_{\infty} \rightarrow \infty}
\bigg[-\int_{\Sigma_{f,r_{\infty}}} \mathrm{d}^d x \sqrt{\sigma} \tau_{\mu} \xi^{\mu} L_{\lambda}
+\int_{\Sigma_{i,r_{\infty}}} \mathrm{d}^d x \sqrt{\sigma} \tau_{\mu} \xi^{\mu} L_{\lambda} \notag \\
&+\int_{\partial\Sigma_{f,r_{\infty}}} \mathrm{d}^{d-1} x \sqrt{h} \tilde{\tau}_{\mu} \mu_{\lambda;\xi;}^{\phantom{\lambda;\xi;}\mu}
-\int_{\partial\Sigma_{i,r_{\infty}}} \mathrm{d}^{d-1} x \sqrt{h} \tilde{\tau}_{\mu} \mu_{\lambda;\xi;}^{\phantom{\lambda;\xi;}\mu}
+\int_{\Gamma_{r_{\infty}}} \mathrm{d}^d x \sqrt{-\gamma} n_{\mu} \xi^{\mu} \nu_{\lambda;\xi} \bigg] \notag \\
=&\alpha_{\lambda;\xi}|_{\Sigma_f}-\alpha_{\lambda;\xi} |_{\Sigma_i}.
\end{align}
Here, $\mu_{\lambda;\xi;}^{\phantom{\lambda;\xi;}\mu}$, $\nu_{\lambda;\xi}$, $\alpha_{\lambda;\xi}$ denote
\begin{equation}\label{mu}
\mu_{\lambda;\xi;}^{\phantom{\lambda;\xi;}\mu}=
\frac{\Delta}{2} \gamma^{\mu}_{\phantom{\mu}\nu} \xi^{\nu} \phi^2
+2\lambda\Big(-(K-d) \gamma^{\mu}_{\phantom{\mu} \nu} \xi^{\nu} \phi^2
+\widetilde{D}^{\mu}(n_{\nu} \xi^{\nu}) \phi^2-n_{\nu}\xi^{\nu} \widetilde{D}^{\mu}\phi^2 \Big),
\end{equation}
and
\begin{align}\label{nu}
\nu_{\lambda;\xi}=&
-\frac{1}{2} \gamma^{\mu\nu} \widetilde{D}_{\mu}\phi \widetilde{D}_{\nu}\phi
-\frac{1}{2} \big(n^{\mu} \nabla_{\mu}\phi+\Delta\phi \big)^2
-\frac{\Delta}{2}(K-d)\phi^2  \notag \\
&+\lambda \Big[ \big(\widetilde{R}-K_{\mu\nu}K^{\mu\nu}+K^2-2dK+d(d+1) \big) \phi^2
+2(K-d) n^{\mu} \nabla_{\mu}\phi^2-2\widetilde{D}^2\phi^2 \Big],
\end{align}
and
\begin{align}
\alpha_{\lambda;\xi}=
\lim_{r_\infty\to\infty} \Big(-\int_{\Sigma_{r_\infty}} \mathrm{d}^d x \sqrt{\sigma} \tau_{\mu} \xi^{\mu}L_{\lambda}
+\int_{\partial \Sigma_{r_{\infty}}} \mathrm{d}^{d-1}x \sqrt{h} \tilde{\tau}_{\mu} \mu_{\lambda;\xi;}^{\phantom{\lambda;\xi;}\mu} \Big).
    \label{eq:alternative-alpha}
\end{align}
The expression of $\alpha_{\lambda;\xi}$ (\ref{eq:alternative-alpha}) converges under the $r_{\infty} \rightarrow \infty$ limit.
The final expression of (\ref{XSs}) only contains terms supported on the initial Cauchy surface $\Sigma_i$ and the final Cauchy surface $\Sigma_f$.
In deriving (\ref{XSs}), we have used
\begin{align}
\gamma_{\mu}^{\phantom{\mu}\rho} \gamma_{\nu}^{\phantom{\nu}\sigma} X_{\xi} \cdot \delta \gamma_{\rho\sigma}=&
\widetilde{D}_{\mu} ( \gamma_{\nu\rho} \xi^{\rho} )
+\widetilde{D}_{\nu} ( \gamma_{\mu\rho} \xi^{\rho} )
+2K_{\mu\nu} n_{\rho}\xi^{\rho} \notag \\
\gamma_{\mu}^{\phantom{\mu} \rho} \gamma_{\nu}^{\phantom{\nu}\sigma} X_{\xi} \cdot \delta K_{\rho\sigma}
=& \gamma^{\rho}_{\phantom{\rho} \sigma} \xi^{\sigma} \widetilde{D}_{\rho} K_{\mu\nu}
+K_{\rho\nu} \widetilde{D}_{\mu} ( \gamma^{\rho}_{\phantom{\rho} \sigma} \xi^{\sigma} )
+K_{\mu\rho} \widetilde{D}_{\nu} ( \gamma^{\rho}_{\phantom{\rho}\sigma} \xi^{\sigma} ) \notag \\
&-\widetilde{D}_{\mu} \widetilde{D}_{\nu} (n_{\rho}\xi^{\rho})
+K_{\mu\rho} K_{\nu}^{\phantom{\nu}\rho} n_{\sigma} \xi^{\sigma}
-\gamma_{\mu}^{\phantom{\mu} \alpha} n^{\beta} \gamma_{\nu}^{\phantom{\nu}\gamma} n^{\delta} R_{\alpha\beta\gamma\delta}
n_{\rho} \xi^{\rho},
\end{align}
and
\begin{align}
\gamma_{\mu}^{\phantom{\mu} \alpha} \gamma_{\nu}^{\phantom{\nu}\beta}
\gamma_{\rho}^{\phantom{\rho} \gamma} \gamma_{\sigma}^{\phantom{\sigma} \delta}
R_{\alpha\beta\gamma\delta}=& \widetilde{R}_{\mu\nu\rho\sigma}-K_{\mu\rho} K_{\nu\sigma}+K_{\mu\sigma} K_{\nu\rho} \notag \\
\gamma_{\mu}^{\phantom{\mu} \alpha} \gamma_{\nu}^{\phantom{\nu} \beta}
\gamma_{\rho}^{\phantom{\rho} \gamma} n^{\delta} R_{\alpha\beta\gamma\delta}=&
\widetilde{D}_{\mu} K_{\nu\rho}-\widetilde{D}_{\nu} K_{\mu\rho}
\notag \\
\gamma_{\mu}^{\phantom{\mu} \alpha} n^{\beta}
\gamma_{\nu}^{\phantom{\nu} \gamma} n^{\delta} R_{\alpha\beta\gamma\delta}=&
-\gamma_{\mu}^{\phantom{\mu}\rho} \gamma_{\nu}^{\phantom{\nu}\sigma} n^{\lambda} \nabla_{\lambda} K_{\rho\sigma}
-K_{\mu\rho} K_{\nu}^{\phantom{\nu}\rho}-\frac{1}{\widetilde{N}} \widetilde{D}_{\mu} \widetilde{D}_{\nu} \widetilde{N},
\end{align}
with $\widetilde{N}$ defined as
\begin{equation}
n_{\mu}=\widetilde{N}\partial_{\mu} r.
\end{equation}
We have used
\begin{align}
-\sqrt{\sigma} \tau_{\mu} \xi^{\mu} L_{\lambda}=&
\frac{\partial}{\partial r}
\bigg[\sqrt{\bar{h}} \hat{\tau}_{A} \zeta^A \Big(-\frac{\Delta}{2} r^{-2\Delta+d} \psi^2
-\Delta r^{-\Delta+d} \psi \partial_r \big(\phi-r^{-\Delta}\psi \big) \Big) \bigg]+o(r^{-1})
\notag \\
\sqrt{h} \tilde{\tau}_{\mu} \mu_{\lambda;\xi;}^{\phantom{\lambda;\xi;}\mu}=&
\sqrt{\bar{h}} \hat{\tau}_{A} \zeta^A \Big(\frac{\Delta}{2} r^{-2\Delta+d} \psi^2
+\Delta r^{-\Delta+d} \psi \partial_r \big(\phi-r^{-\Delta}\psi \big) \Big)+o(r^0),
\end{align}
and
\begin{equation}
\sqrt{-\gamma} n_{\mu} \xi^{\mu} \nu_{\lambda;\xi}=o(r^0),
\end{equation}
which can be verified with (\ref{vartaulasy}), (\ref{sqrtsigma}), (\ref{varnlasy}), (\ref{sqrtgamma}), (\ref{asytautildel}), (\ref{sqrth}), (\ref{varxi}), (\ref{asyLl1}), and
\begin{align}\label{muasy}
\mu_{\lambda;\xi;}^{\phantom{\lambda;\xi;}r}=&0 \notag \\
\mu_{\lambda;\xi;}^{\phantom{\lambda;\xi;}A}=&
\Big(\frac{\Delta}{2} r^{-2\Delta} \psi^2+\Delta r^{-\Delta} \psi \big(\phi-r^{-\Delta} \psi \big) \Big) \zeta^A+o(r^{-d}),
\end{align}
and
\begin{equation}\label{nuasy}
\nu_{\lambda;\xi}=o(r^{-d}).
\end{equation}
And the asymptotic behaviors (\ref{muasy}), (\ref{nuasy}) can be verified with (\ref{ginvasy}), (\ref{varnasy}), (\ref{varnlasy}), (\ref{gammaul}), (\ref{gammauasy}), (\ref{gammatilde}), (\ref{Rtilde}), (\ref{Klasy}), (\ref{Kuasy}), (\ref{asyK}), (\ref{varxi}), (\ref{eq:alternative-off-shell}), (\ref{mu}), (\ref{nu}).

For the diffeomorphisms $X_{\xi}$ (\ref{eq:alternative-transformation}), we now consider a kind of relevant quantities
\begin{equation}\label{varQs}
Q_{\lambda;\xi}=X_{\xi} \cdot \theta_{\lambda}-\alpha_{\lambda;\xi}.
\end{equation}
And we now derive an expression of $Q_{\lambda;\xi}$ (\ref{varQs}) in terms of the stress energy tensors $T_{\lambda;\mu\nu}$, $t_{\lambda;\mu\nu}$ (\ref{Tt}).
Specifically, we act the diffeomorphism $X_{\xi}$ (\ref{eq:alternative-transformation}) to the variation of the action (\ref{dSs}) as
\begin{align}\label{XSs2}
&X_{\xi} \cdot \delta S_{\lambda} \notag \\
=&\lim_{r_{\infty} \rightarrow \infty}
\Big(\int_{M_{r_{\infty}}} \mathrm{d}^{d+1} x \sqrt{-g} E_{\lambda} \xi^{\mu}\nabla_{\mu} \phi
+\int_{\Gamma_{r_{\infty}}} \mathrm{d}^d x \sqrt{-\gamma} F_{\lambda} \xi^{\mu} \nabla_{\mu} \phi \Big) \notag \\
&+\lim_{r_{\infty} \rightarrow \infty}
\Big(\int_{M_{r_{\infty}}} \mathrm{d}^{d+1} x \sqrt{-g} T_{\lambda;}^{\phantom{\lambda;}\mu\nu} \nabla_{\mu} \xi_{\nu}
+\int_{\Gamma_{r_{\infty}}} \mathrm{d}^d x \sqrt{-\gamma} t_{\lambda;}^{\phantom{\lambda;}\mu\nu}
\gamma_{\mu}^{\phantom{\mu}\rho} \gamma_{\nu}^{\phantom{\nu}\sigma} \nabla_{\rho} \xi_{\sigma}  \Big) \notag \\
&+X_{\xi} \cdot \theta_{\lambda}|_{\Sigma_f}-X_{\xi} \cdot\theta_{\lambda} |_{\Sigma_i} \notag \\
=&\lim_{r_{\infty} \rightarrow \infty}
\Big(\int_{M_{r_{\infty}}} \mathrm{d}^{d+1} x \sqrt{-g} E_{\lambda} \xi^{\mu}\nabla_{\mu} \phi
+\int_{\Gamma_{r_{\infty}}} \mathrm{d}^d x \sqrt{-\gamma} F_{\lambda} \xi^{\mu} \nabla_{\mu} \phi \Big) \notag \\
&+\lim_{r_{\infty} \rightarrow \infty}
\bigg[\int_{M_{r_{\infty}}} \mathrm{d}^{d+1} x \sqrt{-g}
\Big( \nabla_{\mu} \big(T_{\lambda;}^{\phantom{\lambda;}\mu\nu} \xi_{\nu} \big)
-\nabla_{\mu} T_{\lambda;}^{\phantom{\lambda;}\mu\nu} \xi_{\nu}  \Big) \notag \\
&+\int_{\Gamma_{r_{\infty}}} \mathrm{d}^d x \sqrt{-\gamma}
\Big( \widetilde{D}_{\mu} \big( t_{\lambda;}^{\phantom{\lambda;}\mu\nu} \gamma_{\nu\rho} \xi^{\rho} \big)
-\widetilde{D}_{\mu} t_{\lambda;}^{\phantom{\lambda;}\mu\nu} \gamma_{\nu\rho} \xi^{\rho}
+t_{\lambda;}^{\phantom{\lambda;}\mu\nu} K_{\mu\nu} n_{\rho} \xi^{\rho} \Big) \bigg] \notag \\
&+X_{\xi} \cdot \theta_{\lambda}|_{\Sigma_f}-X_{\xi} \cdot\theta_{\lambda} |_{\Sigma_i} \notag \\
=&\lim_{r_{\infty} \rightarrow \infty}
\Big(\int_{M_{r_{\infty}}} \mathrm{d}^{d+1} x \sqrt{-g} E_{\lambda} \xi^{\mu}\nabla_{\mu} \phi
+\int_{\Gamma_{r_{\infty}}} \mathrm{d}^d x \sqrt{-\gamma} F_{\lambda} \xi^{\mu} \nabla_{\mu} \phi \Big) \notag \\
&+\lim_{r_{\infty} \rightarrow \infty}
\bigg[\int_{M_{r_{\infty}}} \mathrm{d}^{d+1} x \sqrt{-g}
(-1)\nabla_{\mu} T_{\lambda;}^{\phantom{\lambda;}\mu\nu} \xi_{\nu}   \notag \\
&+\int_{\Gamma_{r_{\infty}}} \mathrm{d}^d x \sqrt{-\gamma}
\Big( \big(n_{\mu} T_{\lambda;}^{\phantom{\lambda;}\mu\nu} \gamma_{\nu}^{\phantom{\nu}\rho}
-\widetilde{D}_{\mu} t_{\lambda;}^{\phantom{\lambda;}\mu\rho} \big) \gamma_{\rho\sigma} \xi^{\sigma}
+\big(n_{\mu}n_{\nu}T_{\lambda;}^{\phantom{\lambda;}\mu\nu}+K_{\mu\nu} t_{\lambda;}^{\phantom{\lambda;}\mu\nu} \big) n_{\rho} \xi^{\rho} \Big)
\notag \\
&-\int_{\Sigma_f,r_{\infty}} \mathrm{d}^d x \sqrt{\sigma} \tau_{\mu} \xi_{\nu} T_{\lambda;}^{\phantom{\lambda;}\mu\nu}
+\int_{\Sigma_i,r_{\infty}} \mathrm{d}^d x \sqrt{\sigma} \tau_{\mu} \xi_{\nu} T_{\lambda;}^{\phantom{\lambda;}\mu\nu} \notag \\
&-\int_{\partial \Sigma_{f,r_{\infty}}} \mathrm{d}^{d-1} x \sqrt{h}
\tilde{\tau}_{\mu} \gamma_{\nu\rho} \xi^{\rho} t_{\lambda;}^{\phantom{\lambda;}\mu\nu}
+\int_{\partial \Sigma_{i,r_{\infty}}} \mathrm{d}^{d-1} x \sqrt{h}
\tilde{\tau}_{\mu} \gamma_{\nu\rho} \xi^{\rho} t_{\lambda;}^{\phantom{\lambda;}\mu\nu} \bigg] \notag \\
&+X_{\xi} \cdot \theta_{\lambda}|_{\Sigma_f}-X_{\xi} \cdot\theta_{\lambda} |_{\Sigma_i} \notag \\
=&\lim_{r_{\infty} \rightarrow \infty}
\Big(\int_{M_{r_{\infty}}} \mathrm{d}^{d+1} x \sqrt{-g} E_{\lambda} \xi^{\mu}\nabla_{\mu} \phi
+\int_{\Gamma_{r_{\infty}}} \mathrm{d}^d x \sqrt{-\gamma} F_{\lambda} \xi^{\mu} \nabla_{\mu} \phi \Big) \notag \\
&+\lim_{r_{\infty} \rightarrow \infty}
\bigg[\int_{M_{r_{\infty}}} \mathrm{d}^{d+1} x \sqrt{-g}
(-1)\nabla_{\mu} T_{\lambda;}^{\phantom{\lambda;}\mu\nu} \xi_{\nu}   \notag \\
&+\int_{\Gamma_{r_{\infty}}} \mathrm{d}^d x \sqrt{-\gamma}
\Big( \big(n_{\mu} T_{\lambda;}^{\phantom{\lambda;}\mu\nu} \gamma_{\nu}^{\phantom{\nu}\rho}
-\widetilde{D}_{\mu} t_{\lambda;}^{\phantom{\lambda;}\mu\rho} \big) \gamma_{\rho\sigma} \xi^{\sigma}
+\big(n_{\mu}n_{\nu}T_{\lambda;}^{\phantom{\lambda;}\mu\nu}+K_{\mu\nu} t_{\lambda;}^{\phantom{\lambda;}\mu\nu} \big) n_{\rho} \xi^{\rho} \Big)
\bigg] \notag \\
&+\bigg[X_{\xi} \cdot \theta_{\lambda}|_{\Sigma_f}
-\lim_{r_{\infty} \rightarrow \infty}
\Big(\int_{\Sigma_{f,r_{\infty}}} \mathrm{d}^{d} x \sqrt{\sigma}
\tau^{\mu} \xi^{\nu} T_{\lambda;\mu\nu}
+\int_{\partial \Sigma_{f,r_{\infty}}} \mathrm{d}^{d-1} x \sqrt{h}
\tilde{\tau}^{\mu} \gamma^{\nu}_{\phantom{\nu}\rho} \xi^{\rho} t_{\lambda;\mu\nu} \Big) \bigg] \notag \\
&-\bigg[X_{\xi} \cdot \theta_{\lambda}|_{\Sigma_i}
-\lim_{r_{\infty} \rightarrow \infty}
\Big(\int_{\Sigma_{i,r_{\infty}}} \mathrm{d}^{d} x \sqrt{\sigma}
\tau^{\mu} \xi^{\nu} T_{\lambda;\mu\nu}
+\int_{\partial \Sigma_{i,r_{\infty}}} \mathrm{d}^{d-1} x \sqrt{h}
\tilde{\tau}^{\mu} \gamma^{\nu}_{\phantom{\nu}\rho} \xi^{\rho} t_{\lambda;\mu\nu} \Big) \bigg].
\end{align}
Here, we have used
\begin{align}
&\sqrt{-g} (-1)\nabla_{\mu}T_{\lambda;}^{\phantom{\lambda;}\mu\nu} \xi_{\nu} \notag \\
=&\frac{\partial}{\partial r}
\bigg[\sqrt{-\hat{\gamma}} \big(-\zeta^A \hat{D}_A \psi+\Delta \eta \psi \big)
\Big(r^{-\Delta+d+1} \partial_r \big(\phi-r^{-\Delta} \psi \big)
+\Delta r^{-\Delta+d} \big(\phi-r^{-\Delta} \psi \big) \Big) \bigg]+o(r^{-1}),
\end{align}
and
\begin{align}
&\sqrt{-\gamma} \big(n_{\mu} T_{\lambda;}^{\phantom{\lambda;}\mu\nu} \gamma_{\nu}^{\phantom{\nu}\rho}
-\widetilde{D}_{\mu} t_{\lambda;}^{\phantom{\lambda;}\mu\rho} \big) \gamma_{\rho\sigma} \xi^{\sigma} \notag \\
=&\sqrt{-\hat{\gamma}} \zeta^A \hat{D}_A \psi
\Big(r^{-\Delta+d+1} \partial_r \big(\phi-r^{-\Delta} \psi \big)
+\Delta r^{-\Delta+d} \big(\phi-r^{-\Delta} \psi \big) \Big)+o(r^0),
\end{align}
and
\begin{align}
&\sqrt{-\gamma}
\big(n_{\mu}n_{\nu}T_{\lambda;}^{\phantom{\lambda;}\mu\nu}+K_{\mu\nu} t_{\lambda;}^{\phantom{\lambda;}\mu\nu} \big) n_{\rho} \xi^{\rho}
\notag \\
=&-\sqrt{-\hat{\gamma}} \Delta \eta \psi
\Big(r^{-\Delta+d+1} \partial_r \big(\phi-r^{-\Delta}\psi \big)
+\Delta r^{-\Delta+d} \big(\phi-r^{-\Delta}\psi \big) \Big)+o(r^0),
\end{align}
and
\begin{align}
\sqrt{\sigma} \tau_{\mu} \xi_{\nu} T_{\lambda;}^{\phantom{\lambda;}\mu\nu}=&
\frac{\partial}{\partial r}
\bigg[ \sqrt{\bar{h}} \hat{\tau}_A \zeta^A
\Big(\frac{1}{2} \big(\Delta+4\lambda(2\Delta+1) \big) r^{-2\Delta+d} \psi^2
-4\lambda r^{-\Delta+d+1} \psi \partial_r \big(\phi-r^{-\Delta} \big) \notag \\
&+\big(\Delta+4\lambda(\Delta+1) \big) r^{-\Delta+d} \psi \big( \phi-r^{-\Delta} \psi \big) \Big) \bigg] +o(r^{-1}) \notag \\
\sqrt{h} \tilde{\tau}_{\mu} \gamma_{\nu \rho} \xi^{\rho} t_{\lambda;}^{\phantom{\lambda;}\mu\nu}=&
\sqrt{\bar{h}} \hat{\tau}_{A} \zeta^A
\Big(-\frac{1}{2} \big(\Delta+4\lambda(2\Delta+1) \big) r^{-2\Delta+d} \psi^2
+4\lambda r^{-\Delta+d+1} \psi \partial_r \big(\phi-r^{-\Delta}\psi \big) \notag \\
&-\big(\Delta+4\lambda (\Delta+1) \big) r^{-\Delta+d} \psi \big(\phi-r^{-\Delta} \psi \big) \Big)
+o(r^0),
\end{align}
which can be verified with (\ref{asymetric}), (\ref{gsqrtasy}), (\ref{vartaulasy}), (\ref{sqrtsigma}), (\ref{varnlasy}), (\ref{gammallasy}), (\ref{gammalu}), (\ref{sqrtgamma}), (\ref{gammatilde}), (\ref{Klasy}), (\ref{asytautildel}), (\ref{sqrth}), (\ref{varxi}), (\ref{asyT}), (\ref{asyt}), and
\begin{align}\label{dT}
\nabla_{\mu} T_{\lambda;}^{\phantom{\lambda;}\mu r}=&
-\Delta r^{-\Delta+3} \psi \partial_r^2 \big(\phi-r^{-\Delta}\psi \big)
-\Delta(d+1) r^{-\Delta+2} \psi \partial_r \big(\phi-r^{-\Delta} \psi \big) \notag \\
&+\Delta^2(\Delta-d) r^{-\Delta+1} \psi \big(\phi-r^{-\Delta} \psi \big)+o(r^{-d+1}) \notag \\
\nabla_{\mu} T_{\lambda;}^{\phantom{\lambda;}\mu A}=&
r^{-\Delta} \hat{D}^A \psi \partial_r^2 \big(\phi-r^{-\Delta}\psi \big)
+(d+1) r^{-\Delta-1} \hat{D}^A \psi \partial_r \big(\phi-r^{-\Delta}\psi \big) \notag \\
&-\Delta (\Delta-d) r^{-\Delta-2} \hat{D}^A \psi \big(\phi-r^{-\Delta}\psi \big) \notag \\
&+\Delta r^{-\Delta+1} \hat{\gamma}^{AB} g_{rB} \psi \partial_r^2 \big(\phi-r^{-\Delta} \psi \big)
+\Delta(d+1) r^{-\Delta} \hat{\gamma}^{AB} g_{rB} \psi \partial_r \big(\phi-r^{-\Delta} \psi \big) \notag \\
&-\Delta^2 (\Delta-d) r^{-\Delta-1} \hat{\gamma}^{AB} g_{rB} \psi \big(\phi-r^{-\Delta} \psi \big)+o(r^{-d-2}).
\end{align}
And the asymptotic behaviors (\ref{dT}) can be verified with (\ref{connectionasy}), (\ref{asyT}).
Then, by comparing between (\ref{XSs}) and (\ref{XSs2}), and by taking use of (\ref{varQs}), we get
\begin{align}\label{equs}
0=&\lim_{r_{\infty} \rightarrow \infty}
\Big(\int_{M_{r_{\infty}}} \mathrm{d}^{d+1} x \sqrt{-g} E_{\lambda} \xi^{\mu}\nabla_{\mu} \phi
+\int_{\Gamma_{r_{\infty}}} \mathrm{d}^d x \sqrt{-\gamma} F_{\lambda} \xi^{\mu} \nabla_{\mu} \phi \Big) \notag \\
&+\lim_{r_{\infty} \rightarrow \infty}
\bigg[\int_{M_{r_{\infty}}} \mathrm{d}^{d+1} x \sqrt{-g}
(-1)\nabla_{\mu} T_{\lambda;}^{\phantom{\lambda;}\mu\nu} \xi_{\nu}   \notag \\
&+\int_{\Gamma_{r_{\infty}}} \mathrm{d}^d x \sqrt{-\gamma}
\Big( \big(n_{\mu} T_{\lambda;}^{\phantom{\lambda;}\mu\nu} \gamma_{\nu}^{\phantom{\nu}\rho}
-\widetilde{D}_{\mu} t_{\lambda;}^{\phantom{\lambda;}\mu\rho} \big) \gamma_{\rho\sigma} \xi^{\sigma}
+\big(n_{\mu}n_{\nu}T_{\lambda;}^{\phantom{\lambda;}\mu\nu}+K_{\mu\nu} t_{\lambda;}^{\phantom{\lambda;}\mu\nu} \big) n_{\rho} \xi^{\rho} \Big)
\bigg] \notag \\
&+\bigg[Q_{\lambda;\xi}|_{\Sigma_f}
-\lim_{r_{\infty} \rightarrow \infty}
\Big(\int_{\Sigma_{f,r_{\infty}}} \mathrm{d}^{d} x \sqrt{\sigma}
\tau^{\mu} \xi^{\nu} T_{\lambda;\mu\nu}
+\int_{\partial \Sigma_{f,r_{\infty}}} \mathrm{d}^{d-1} x \sqrt{h}
\tilde{\tau}^{\mu} \gamma^{\nu}_{\phantom{\nu}\rho} \xi^{\rho} t_{\lambda;\mu\nu} \Big) \bigg] \notag \\
&-\bigg[Q_{\lambda;\xi}|_{\Sigma_i}
-\lim_{r_{\infty} \rightarrow \infty}
\Big(\int_{\Sigma_{i,r_{\infty}}} \mathrm{d}^{d} x \sqrt{\sigma}
\tau^{\mu} \xi^{\nu} T_{\lambda;\mu\nu}
+\int_{\partial \Sigma_{i,r_{\infty}}} \mathrm{d}^{d-1} x \sqrt{h}
\tilde{\tau}^{\mu} \gamma^{\nu}_{\phantom{\nu}\rho} \xi^{\rho} t_{\lambda;\mu\nu} \Big) \bigg],
\end{align}
which is an equation on the extended set of configurations.
And, by evaluating the equation (\ref{equs}) on the extended pre-phase space $\widetilde{\cal{P}}^e$, and by setting the diffeomorphism parameters $\xi^{\mu}$ arbitrarily subject to the asymptotic behaviors (\ref{varxi}), we get
\begin{equation}
\nabla_{\mu} T_{\lambda;}^{\phantom{\lambda;}\mu\nu} \big|_{\widetilde{\cal{P}}^e}=0,
\end{equation}
and
\begin{equation}
\big(n_{\mu} T_{\lambda;}^{\phantom{\lambda;}\mu\nu} \gamma_{\nu}^{\phantom{\nu}A}
-\widetilde{D}_{\mu} t_{\lambda;}^{\phantom{\lambda;}\mu A} \big) \big|_{\widetilde{\cal{P}}^e}=o(r^{-d-2}),
\end{equation}
and
\begin{equation}
\big(n_{\mu}n_{\nu}T_{\lambda;}^{\phantom{\lambda;}\mu\nu}+K_{\mu\nu} t_{\lambda;}^{\phantom{\lambda;}\mu\nu} \big)
\big|_{\widetilde{\cal{P}}^e}=o(r^{-d}),
\end{equation}
and
\begin{equation}
Q_{\lambda;\xi}|_{\widetilde{P}^e}
=\lim_{r_\infty\to\infty}
\bigg[\int_{\Sigma_{r_\infty}} \mathrm{d}^d x \sqrt{\sigma} \tau^{\mu} \xi^{\nu} T_{\lambda;\mu\nu} + \int_{\partial\Sigma_{r_\infty}} \mathrm{d}^{d-1}x \sqrt{h} \tilde{\tau}^{\mu} \gamma^{\nu}_{\phantom{\nu}\rho} \xi^{\rho}
t_{\lambda;\mu\nu}
\bigg]
\bigg|_{\widetilde{P}^e},
    \label{eq:alternative-charge}
\end{equation}
where (\ref{eq:alternative-charge}) is the desired expression.

We now introduce the metric variation approach for the system discussed in subsection \ref{subsec:minimal-alternative-quantization}.
Here, we only need to specify the family of systems of the model (\ref{eq:alternative-finite-action}) to the system defined on global AdS$_{d+1}$ spacetime (\ref{eq:global-ads-metric}).
Specifically, we set the background metric to the global AdS$_{d+1}$ spacetime.
And we set the diffeomorphism parameters to the Killing fields of global AdS$_{d+1}$ spacetime.
Under this setup, we have the following correspondence:
\begin{itemize}
\item The specified system is exactly the system discussed in subsection \ref{subsec:minimal-alternative-quantization}.
Here, the statement can be shown with the following two facts:
First, the set of configurations of the specified system is the same as the one of the system in subsection \ref{subsec:minimal-alternative-quantization}, which can be shown by comparing the asymptotic boundary conditions (\ref{eq:minimal-alternative-off-shell}) and (\ref{eq:alternative-off-shell}).
Second, the pullback of the action $S_{\lambda}$ (\ref{eq:alternative-finite-action}) from the extended set of configurations to the set of configurations of the specified system is exactly the action $S$ (\ref{eq:minimal-alternative-finite-action}), which can be shown with (\ref{Riccis}), (\ref{sqrtgamma}), (\ref{asyK}), (\ref{eq:alternative-off-shell}).
\item The intersection between the extended pre-phase space $\widetilde{\cal{P}}^e$ and the set of configurations of the specified system is the corresponding pre-phase space of the specified system $\widetilde{\cal{P}}$.
\item The pullback of the one-form $\theta_{\lambda}$ (\ref{thetalambdas}) from the extended set of configurations to the set of configurations of the specified system is the corresponding symplectic potential $\theta$ (\ref{eq:minimal-alternative-symplectic-potential}), which is independent of $\lambda$.
\item The diffeomorphisms $X_{\xi}$ (\ref{eq:alternative-transformation}) are tangent to the set of configurations of the specified system. And the restrictions of the diffeomorphisms $X_{\xi}$ (\ref{eq:alternative-transformation}) to the set of configurations of the specified system are the corresponding Killing symmetries of the specified system
    \begin{equation}
    X_{\xi}=\int \mathrm{d}^{d+1} x {\cal{L}}_{\xi} \phi(x) \frac{\delta}{\delta\phi(x)}.
    \end{equation}
\item The pullback of $\alpha_{\lambda;\xi}$ (\ref{eq:alternative-alpha}) from the extended set of configurations to the set of configurations of the specified system are the corresponding $\alpha_{\xi}$ (\ref{eq:minimal-alternative-alpha}), which are independent $\lambda$.
\item The pullback of $Q_{\lambda;\xi}$ (\ref{varQs}) from the extended set of configurations to the set of configurations of the specified system are the corresponding Noether charges $Q_{\xi}$ (\ref{eq:minimal-alternative-charge}), which are independent of $\lambda$.
\item The pullback of the equation (\ref{eq:alternative-charge}) from the extended pre-phase space $\widetilde{\cal{P}}^e$ to the pre-phase space of the specified system $\widetilde{\cal{P}}$ is
\begin{align}\label{Qvars}
Q_{\xi}|_{\widetilde{P}}
=& \lim_{r_\infty\to\infty}
\bigg[\int_{\Sigma_{r_\infty}} \mathrm{d}^d x \sqrt{\sigma} \tau^{\mu} \xi^{\nu} T_{\lambda;\mu\nu} + \int_{\partial\Sigma_{r_\infty}} \mathrm{d}^{d-1}x \sqrt{h} \tilde{\tau}^{\mu} \gamma^{\nu}_{\phantom{\nu}\rho} \xi^{\rho}
t_{\lambda;\mu\nu}
\bigg]
\bigg|_{\widetilde{P}} \notag \\
=&\lim_{r_{\infty} \rightarrow \infty}
\bigg[
\int_{\Sigma_{r_{\infty}}} \mathrm{d}^d x \sqrt{\sigma} \tau^{\mu} \xi^{\nu} T_{\lambda;\mu\nu}
+\int_{\partial\Sigma_{r_{\infty}}} \mathrm{d}^{d-1} x \sqrt{h} \tilde{\tau}_{\mu} \gamma^{\mu}_{\phantom{\mu}\nu} \xi^{\nu}
\Big(-\frac{\Delta}{2}\phi^2+2\lambda \big(n^{\rho} \nabla_{\rho}\phi^2-\phi^2 \big) \Big)
\bigg] \bigg|_{\widetilde{\cal{P}}}.
\end{align}
Here, we simplify $T_{\lambda;\mu\nu}$ (\ref{Tt}) to
\begin{equation}
T_{\lambda;\mu\nu}=
\nabla_{\mu}\phi \nabla_{\nu}\phi-\frac{1}{2} g_{\mu\nu} g^{\rho\sigma} \nabla_{\rho}\phi \nabla_{\sigma} \phi
-\frac{1}{2} \Delta(\Delta-d) g_{\mu\nu} \phi^2 \notag \\
+2\lambda \Big( \nabla_{\mu} \nabla_{\nu} \phi^2-g_{\mu\nu} \nabla^2\phi^2+dg_{\mu\nu}\phi^2 \Big).
\end{equation}
In deriving (\ref{Qvars}), we have used (\ref{Riccit}), (\ref{Riccis}), (\ref{gammallasy}), (\ref{gammauasy}), (\ref{Kuasy}), (\ref{asyK}), (\ref{asytautildel}), (\ref{sqrth}), (\ref{eq:alternative-off-shell}), (\ref{Tt}).
And, for the expression of the Noether charges $Q_{\xi}$ (\ref{Qvars}), although the integrands depend on $\lambda$ explicitly, the complete expression is independent of $\lambda$.
\end{itemize}
We refer to the expression (\ref{Qvars}) as the metric variation approach to computing the Noether charges $Q_{\xi}$ associated with the Killing symmetries of the free scalar field in global AdS$_{d+1}$ spacetime.

We now show that the expression computed from the metric variation approach (\ref{Qvars}) agrees with the expressions computed from Noether's theorem (\ref{eq:minimal-alternative-charge}), (\ref{eq:Qtrs}).
Specifically, for the expression (\ref{Qvars}), by setting $\lambda=0$, we reproduce the expression (\ref{eq:minimal-alternative-charge}).
And, by setting $\lambda=\lambda_*=-\frac{\Delta}{4(2\Delta+1)}$, by taking use of (\ref{varnasy}), (\ref{gammaul}), (\ref{asytautildel}), (\ref{sqrth}), (\ref{varxi}), and by taking use of the stronger asymptotic boundary conditions  (\ref{eq:alternative-pre-phase-space}), we reproduce the expression (\ref{eq:Qtrs}).

\subsubsection{The case $\Delta=\frac{d}{2}$}

The treatment for the case $\Delta=\frac{d}{2}$ is almost the same as the case $\frac{d}{2}-1<\Delta<\frac{d}{2}$ in subsection \ref{subsec:curvature-alternative-quantization}.
And the changes are similar as that in subsection \ref{change}.

\section{Conclusions and discussion}\label{sec:discussion}

In this section, we finish with conclusions and discussion.

We now make conclusions.

In this paper, we compute the Noether charges associated with the Killing symmetries of the free scalar field in global AdS$_{d+1}$ spacetime with two approaches: Noether's theorem and the modified metric variation approach.

In the two approaches, we start from the Lagrangian formalism.
Here, by adopting appropriate asymptotic boundary conditions and by including appropriate boundary terms in the action, we ensure that the action is finite off-shell.
Then, following the systematic prescriptions, we compute the Noether charges associated with the Killing symmetries.
Here, we take a systematic treatment of the boundary effects.
And, unlike with the metric variation approach of the previous literature which is reviewed in section \ref{naive}, we don't impose finiteness or conservation as additional requirements.

Following the two approaches, we get the following results:
\begin{itemize}
\item By applying Noether's theorem directly, we compute the Noether charges associated with Killing symmetries as (\ref{eq:minimal-standard-charge}) for fast-falloff asymptotic boundary conditions, and as (\ref{eq:minimal-alternative-charge}) for slow-falloff asymptotic boundary conditions.
    Here, for fast-falloff asymptotic boundary conditions, the expression (\ref{eq:minimal-standard-charge}) is a bulk integral of the Hilbert stress energy tensor.
    And, for slow-falloff asymptotic boundary conditions, the expression (\ref{eq:minimal-alternative-charge}) is a combination of a bulk integral of the Hilbert stress energy tensor and a boundary term.
\item Holding the expressions (\ref{eq:minimal-standard-charge}), (\ref{eq:minimal-alternative-charge}), by taking integration by parts respectively, we rewrite the expressions of the Noether charges as (\ref{eq:Qtrf}) for fast-fall asymptotic boundary conditions, and as (\ref{eq:Qtrs}) for slow-falloff asymptotic boundary conditions.
    Here, both expressions (\ref{eq:Qtrf}), (\ref{eq:Qtrs}) are bulk integrals of the improved stress energy tensor (\ref{eq:curvature-coupling-T-ads}).
    For the expression of fast-falloff asymptotic boundary conditions (\ref{eq:Qtrf}), the coefficient $\lambda$ in the improved stress energy tensor is arbitrary.
    And, for the expression of slow-falloff asymptotic boundary conditions (\ref{eq:Qtrs}), the coefficient $\lambda$ in the improved stress energy tensor is  $\lambda=\lambda_{*}=-\frac{\Delta}{4(2\Delta+1)}$.
\item Holding the expressions (\ref{eq:Qtrf}), (\ref{eq:Qtrs}), by setting the Killing symmetries to the time translation, we reproduce the energy computed from the metric variation approach of the previous literature reviewed in section \ref{naive}.
\item By applying the modified metric variation approach, we again compute the Noether charges associated with Killing symmetries as (\ref{QTf}) for fast-falloff asymptotic boundary conditions, and as (\ref{Qvars}) for slow-falloff asymptotic boundary conditions.
    Here, for both expressions (\ref{QTf}), (\ref{Qvars}), the integrands depend on an arbitrary constant $\lambda$, and the complete expressions are independent of $\lambda$.
    We then manifestly show that the expressions computed from the modified metric variation approaches agree with the expressions computed from Noether's theorem.
    Specifically, for the case of fast-falloff asymptotic boundary conditions, we see that the expression (\ref{QTf}) agrees with (\ref{eq:Qtrf}).
    And, for the case of slow-falloff asymptotic boundary conditions, starting from the expression (\ref{Qvars}), we reproduce (\ref{eq:minimal-alternative-charge}) by setting $\lambda=0$, and we reproduce (\ref{eq:Qtrs}) by setting $\lambda=\lambda_{*}=-\frac{\Delta}{4(2\Delta+1)}$.
\item The expressions of the Noether charges (\ref{eq:minimal-standard-charge}), (\ref{eq:Qtrf}), (\ref{eq:minimal-alternative-charge}), (\ref{eq:Qtrs}), (\ref{QTf}), (\ref{Qvars}) are finite and conserved. Here, the finiteness and conservation arise automatically from our approaches.

\end{itemize}

In the following, we will provide some relevant discussion.

\subsection{Comparing our approaches with the metric variation approach of the previous literature}

We now compare our approaches with the metric variation approach of the previous literature.
And we believe that our approaches have advantages both in principle and in practice.

In principle, we believe that our approaches are more systematic, for that, as we have mentioned, we don't impose finiteness or conservation as additional requirements.

In practice, we believe that our approaches are more general.
For example, we can the study the same problem for the system in a more general background metric.
Here, we set the background metric to be asymptotic AdS spacetime, to have some Killing symmetries, and to not satisfy (\ref{Riccit}), (\ref{Riccis}).
For such a problem, we can study it with Noether's theorem as in section \ref{sec:minimal-coupling-scalar}, or with the modified metric variation approach as in section \ref{sec:curvature-coupling-scalar} with $\lambda$ set to $0$.
But we don't know how to study it with the metric variation approach of the previous literature reviewed in section \ref{naive}, since we cannot rewrite the action $S$ from (\ref{Sbulk}) to (\ref{Slambda}).

\subsection{Generalizations}\label{generalizations}

We now comment on the generalizations to other systems.

We believe that it is doable to generalize the approaches to other systems in asymptotic AdS spacetime.
Here, some of the systems may have non-trivial boundary effects.
For example, we list some possibly doable and interesting generalizations, including,
fermion fields \cite{Henningson:1998cd,Henneaux:1998ch,Amsel:2008iz},
vector fields \cite{Witten:2003ya,Ishibashi:2004wx,Marolf:2006nd},
systems with a logarithmic branch \cite{Witten:2001ua,Ishibashi:2004wx,Henneaux:2004zi,Henneaux:2006hk},
systems with supersymmetry \cite{Hollands:2006zu,Amsel:2008iz,Freedman:2016yue},
systems with boundary interaction \cite{Freedman:2016yue},
\footnote{See Appendix \ref{cubicint} for an application of Noether's theorem to a system with boundary interaction.}
systems that correspond to field theories with multi-trace deformations in AdS/CFT correspondence \cite{Witten:2001ua,Berkooz:2002ug,Sever:2002fk,Hartman:2006dy,Papadimitriou:2007sj},
systems with prescribed boundary source \cite{Petkou:1999fv,deHaro:2000vlm,Skenderis:2002wp,Papadimitriou:2005ii},
\footnote{See Appendix \ref{caAnomaly} for an application of Noether's theorem to a system with prescribed boundary source, which also has a non-zero anomaly term.}
gravity with the standard falloff asymptotic boundary conditions \cite{Noether1,FJW,Hollands:2005wt,Compere:2007az,Ishibashi:2004wx,Henneaux:1985tv,Henneaux:1985ey,Brown:1986nw,Koga:2001vq,Barnich:2001jy,Barnich:2007bf,Barnich:2003qn,Compere:2015knw}
gravity with free asymptotic boundary conditions \cite{Ishibashi:2004wx,Compere:2008us},
gravity coupled to a scalar field \cite{Henneaux:2002wm,Gegenberg:2003jr,Henneaux:2004zi,Henneaux:2006hk,Hertog:2004dr,Hertog:2004rz,Hertog:2004ns,Hertog:2005hm,Amsel:2006uf,Anabalon:2015xvl,Hertog:2006wj,Amsel:2007im,Faulkner:2010fh},
systems in the context of AdS/CMT \cite{Hartnoll:2008vx,Hartnoll:2008kx,Faulkner:2010gj,Cai:2015cya,Baggioli:2021xuv}.

We also propose to apply our approaches to the recently studied systems, for example, $T\bar{T}$ deformed CFT and its holographic dual
\cite{Zamolodchikov:2004ce,Smirnov:2016lqw,Cavaglia:2016oda,Dubovsky:2017cnj,Cardy:2018sdv,Dubovsky:2018bmo,
Kruthoff:2020hsi,Guica:2020uhm,Guica:2022gts,Du:2024bqk,Chen:2025jzb,
McGough:2016lol,Kraus:2018xrn,Hartman:2018tkw,Guica:2019nzm,Caputa:2020lpa,He:2019glx,Kraus:2021cwf,Ebert:2022cle,Kraus:2022mnu,
Jiang:2019epa,He:2025ppz,Guica:2025jkq},
\footnote{See Appendix \ref{TTbard} for an application of Noether's theorem to the $T\bar{T}$ deformed free scalar field.}
systems with higher form symmetries \cite{Gaiotto:2014kfa,Hofman:2017vwr,Lake:2018dqm,Esmaeili:2021szb,Luo:2023ive}.

\subsection{The Noether's theorem like arguments}\label{argument}

We now comment on the arguments used in this paper.

We point out that, in proving Noether's theorem in section \ref{sec:noether-covariant-phase-space}, and in deriving the metric variation approach in section \ref{sec:curvature-coupling-scalar}, we actually use the same manner of arguments, which we call the Noether's theorem like arguments.
In each argument, we compute a same quantity in terms of a transformation in two ways.
We read out an equation from the equivalence of the two computations.
And, by evaluating the equation on-shell, and by setting the free parameters arbitrarily, we read out the final expression of the equation.

We now review and suggest some applications of the Noether's theorem like arguments.

First, we can derive some mathematical identities. For example, we consider the Einstein-Hilbert action
\begin{equation}\label{SEH}
S=\frac{1}{16\pi G} \int_M \mathrm{d}^{d+1} x\sqrt{-g} R +\mbox{boundary terms}.
\end{equation}
By taking a variation of the action (\ref{SEH}), we get
\begin{equation}\label{dSEH}
\delta S= \frac{1}{16\pi G}\int_M \mathrm{d}^{d+1} x \sqrt{-g} \Big(-R^{\mu\nu}+\frac{1}{2} R g^{\mu\nu} \Big) \delta g_{\mu\nu}
+\mbox{boundary terms}.
\end{equation}
We now compute $X_{\xi} \cdot \delta S$ in two ways, where $X_{\xi}$ are the diffeomorphisms
\begin{equation}\label{diffEH} X_{\xi}=\int \mathrm{d}^{d+1} x {\cal{L}}_{\xi} g_{\mu\nu}(x) \frac{\delta}{\delta g_{\mu\nu}(x)}.
\end{equation}
First, by acting the diffeomorphisms (\ref{diffEH}) to the action $S$ (\ref{SEH}), we get
\begin{equation}\label{XSEH1}
X_{\xi} \cdot \delta S=\mbox{boundary terms}.
\end{equation}
Second, by acting the diffeomorphisms (\ref{diffEH}) to the variation of the action (\ref{dSEH}), we get
\begin{equation}\label{XSEH2}
X_{\xi} \cdot \delta S=\frac{1}{16\pi G} \int \mathrm{d}^{d+1} x \sqrt{-g}
\nabla_{\mu} \Big(R^{\mu\nu}-\frac{1}{2} g^{\mu\nu}R \Big) \xi_{\nu}
+\mbox{boundary terms}.
\end{equation}
Then, by comparing the two computations (\ref{XSEH1}) and (\ref{XSEH2}), and by setting the diffeomorphism parameters $\xi^{\mu}$ arbitrarily, we get the following Bianchi identity
\begin{equation}
\nabla_{\mu} \Big(R^{\mu\nu}-\frac{1}{2} g^{\mu\nu}R \Big)=0.
\end{equation}

Second, by taking use the on-shell condition, we can derive some equations that work on-shell.
For example, the Noether's theorem introduced in section \ref{sec:noether-covariant-phase-space} is such an application.

Third, by allowing the transformation acting on background fields, we can derive equations in terms of the follows along the set of configurations of the background fields.
For example, the metric variation approach introduced in section \ref{sec:curvature-coupling-scalar} is such an application.
To be more precise, we take the no boundary system in subsection \ref{noboundary} as a specific example.
There, we have defined $Q_{\xi}$ (\ref{Q}) for general diffeomorphsm parameters.
We have derived the expression of $Q_{\xi}$ (\ref{QTequ}) in terms of the stress energy tensor $T_{\mu\nu}$.
We can also derive the equation
\begin{equation}\label{Qdiff}
Q_{\xi}|_{\Sigma_f,\widetilde{\cal{P}}^e}-Q_{\xi} |_{\Sigma_i,\widetilde{\cal{P}}^e}=
-\int_{M} \mathrm{d}^d x \sqrt{\sigma} T^{\mu\nu} \nabla_{\mu}\xi_{\nu},
\end{equation}
with (\ref{conservation}), (\ref{QTequ}).
For the equations (\ref{QTequ}), (\ref{Qdiff}), we can represent the stress energy tensor $T_{\mu\nu}$ therein as
\begin{equation}
T^{\mu\nu}=\frac{2}{\sqrt{-g}} \frac{\delta S}{\delta g_{\mu\nu}(x)}.
\end{equation}
And we can view the functional derivative $\frac{\delta}{\delta g_{\mu\nu}}$ as a flow along the set of configurations of the background fields.
\footnote{We admit that the statement here is only in an intuitive level. To make the statement more concrete, we need to take a more careful treatment for the effects on the initial and the final Cauchy surfaces.}

Fourth, we suggest to also allow the transformation acting on the boundary conditions.
For this case, we may generalize the approach to systems whose boundary conditions break the bulk symmetry, for example,
systems with prescribed boundary source \cite{deHaro:2000vlm,Skenderis:2002wp},
scalar field in AdS spacetime with Robin boundary conditions \cite{Witten:2001ua,Berkooz:2002ug,Ishibashi:2004wx},
systems with finite cutoff
\cite{Marolf:2012dr,Andrade:2015gja,Andrade:2015fna,McGough:2016lol,Kraus:2018xrn,Hartman:2018tkw,Kraus:2021cwf,Ebert:2022cle,Kraus:2022mnu}.

\subsection{The Lagrangian formalism}

We emphasize a feature of our approaches, that is, we start from the Lagrangian formalism, in which the action is finite off-shell, and in which the variational principle works well.
We view this as a significant difference of our approaches from the covariant phase space formalism \cite{Lee:1990nz,Wald:1993nt,Iyer:1994ys,Wald:1999wa}, the Barnich-Brandt-Compere approach \cite{Barnich:2001jy,Barnich:2007bf}, the Regge-Teitelboim approach \cite{Regge:1974zd,Henneaux:1985tv,Henneaux:1985ey,Brown:1986nw}.

\appendix

\section{A system with a non-zero anomaly term}\label{sec:anomaly}

In this appendix, we provide a system with a non-zero anomaly term: a point particle in one dimensional space under a time dependent external force.
\footnote{We thank Hong Lv for pointing out this model for us.}

We first introduce the model. Specifically, we represent the Lagrangian as
\begin{equation}\label{Lextforce}
L=\frac{1}{2}m \Big(\frac{\mathrm{d}}{\mathrm{d}t} x(t) \Big)^2+f(t)x(t).
\end{equation}
Here, $x(t)$ is the dynamical variable. And $f(t)$ is the background source.

We now apply the covariant phase space formalism to the model (\ref{Lextforce}).
Following the prescription, we first take a variation of the Lagrangian $L$ (\ref{Lextforce}) as
\begin{equation}\label{deltaLextforce}
\delta L=(-m\ddot{x}+f) \delta x +\frac{d}{dt} (m\dot{x} \delta x).
\end{equation}
From the variation of the Lagrangian (\ref{deltaLextforce}), we read out the equations of motion
\begin{equation}\label{eomextforce}
m\ddot{x}|_{\widetilde{\cal{P}}}=f.
\end{equation}
And we read out the symplectic potential
\begin{equation}\label{thetaextforce}
\theta=m \dot{x} \delta x.
\end{equation}
Then, we define the pre-phase space $\widetilde{\cal{P}}$ as the set of solutions.
By taking an exterior derivative of the symplectic potential $\theta$ (\ref{thetaextforce}) on the set of configurations, we define the symplectic form
\begin{equation}\label{omegaextforce}
\omega=m \delta_1 \dot{x} \delta_2 x-m\delta_1x \delta_2 \dot{x}
\end{equation}
By taking a pullback of the symplectic form (\ref{omegaextforce}) from the set of configurations to the pre-phase space $\widetilde{\cal{P}}$, we get the symplectic form on the pre-phase space $\omega|_{\widetilde{\cal{P}}}$.
And we can show that the symplectic form $\omega|_{\widetilde{\cal{P}}}$ is conserved.
So far, we have reformulated the model to a Hamiltonian system, which is specified by the pre-phase space $\widetilde{\cal{P}}$ and the symplectic form $\omega|_{\widetilde{\cal{P}}}$.

We now apply Noether's theorem to the model.
Specifically, we consider the translation
\begin{equation}\label{shiftsym}
X=\int dt \frac{\delta}{\delta x(t)}.
\end{equation}
To show that the translation $X$ (\ref{shiftsym}) is a symmetry in the sense of Noether's theorem, we act the translation $X$ (\ref{shiftsym}) to the Lagrangian $L$ (\ref{Lextforce}) as
\begin{equation}\label{xL}
X\cdot \delta L=f,
\end{equation}
where, as we mentioned, $f$ is a configuration independent background field.
From (\ref{xL}), we show that the translation $X$ (\ref{shiftsym}) is indeed a symmetry in the sense of Noether's theorem with a non-zero anomaly term. And we read out the corresponding $\alpha$, $\beta$ as
\begin{align}
&\alpha=0 \label{extalpha} \\
&\beta=f \label{extbeta},
\end{align}
where $\beta$ (\ref{extbeta}) is the non-zero anomaly term.
Then, by applying $X$ (\ref{shiftsym}), $\theta$ (\ref{thetaextforce}), $\alpha$ (\ref{extalpha}) to (\ref{eq:noether-mechanical-charge}), we compute the corresponding Noether charge as
\begin{equation}\label{Qextforce}
Q|_{\widetilde{\cal{P}}}=\big(X \cdot \delta \theta-\alpha \big) \big|_{\widetilde{\cal{P}}}=m\dot{x} |_{\widetilde{\cal{P}}}.
\end{equation}

We now perform three cross checks in terms of Noether's theorem.
First, we show that the time derivative of the Noether charge $Q|_{\widetilde{\cal{P}}}$ (\ref{Qextforce}) equals to the configuration independent anomaly term $\beta$ (\ref{extbeta}) as
\begin{equation}
\frac{\mathrm{d}}{\mathrm{d}t} Q \Big|_{\widetilde{\cal{P}}}=m \ddot{x} |_{\widetilde{\cal{P}}}=f.
\end{equation}
Second, we point out that the symmetry $X$ (\ref{shiftsym}) maps solutions to solutions, that is, given a solution $x(t)$ of the equations of motion (\ref{eomextforce}), the configuration $x(t)+c$ is also a solution of the equations of motion (\ref{eomextforce}).
Third, we show that the Noether charge $Q|_{\widetilde{\cal{P}}}$ (\ref{Qextforce}) is the Hamiltonian generator of the symmetry $X$ (\ref{shiftsym}) as
\begin{equation}\label{Hequextforce}
X \cdot \omega |_{\widetilde{\cal{P}}}=-m \delta \dot{x} |_{\widetilde{\cal{P}}}=-\delta Q |_{\widetilde{\cal{P}}}.
\end{equation}

\section{Killing symmetries}\label{sec:expKfield}

We list the Killing fields of global AdS$_{d+1}$ spacetime as
\begin{align}
{\cal{T}}=&\frac{\partial}{\partial t} \notag  \\
{\cal{M}}^{IJ}=&(n^I\bar{D}^an^J-n^J\bar{D}^an^I)\frac{\partial}{\partial \Omega^a} \notag  \\
{\cal{P}}^I=&e^{i t}\Big( i \frac{r}{\sqrt{1+r^2}}n^I \frac{\partial}{\partial t}
+\sqrt{1+r^2}n^I\frac{\partial}{\partial r}+\frac{\sqrt{1+r^2}}{r}\bar{D}^a n^I \frac{\partial}{\partial \Omega^a} \Big) \notag \\
{\cal{K}}^I=&e^{-i t}\Big( -i\frac{r}{\sqrt{1+r^2}}n^I \frac{\partial}{\partial t}
+\sqrt{1+r^2}n^I\frac{\partial}{\partial r}+\frac{\sqrt{1+r^2}}{r}\bar{D}^an^I \frac{\partial}{\partial \Omega^a} \Big).
\end{align}
Here, $I$, $J$ take values as $I,J=1,...,d$. $n^I$ are the coordinates of the $d$ dimensional embedding space for the unit sphere $S^{d-1}$, which are viewed as scalar functions of $S^{d-1}$.

\section{Some applications of Noether's theorem to other systems}

In this appendix, we provide some applications of Noether's theorem to other systems.

\subsection{A system with boundary interaction}\label{cubicint}

We now apply Noether's theorem to a system with boundary interaction.

We first introduce the model.
Specifically, we consider a scalar field in global $\mathrm{AdS}_4$ spacetime with $\Delta=1$, with $m^2 = - 2$, and with a cubic boundary interaction.
In more detail, we adopt the asymptotic boundary conditions
\begin{equation}\label{asbint}
    \phi = r^{-1} \psi(X) + o(r^{-\frac{3}{2} }).
\end{equation}
Here, $X=(t,\Omega^a)$ denotes the boundary coordinates. And we allow $\psi$ varies under the variational principle.
We then represent the action as
\begin{equation}\label{Scubic}
S= \lim_{r_\infty \to \infty}
\bigg[\int_{M_{r_\infty}} \mathrm{d}^4 x \sqrt{-g}
\Big(-\frac{1}{2} g^{\mu \nu} \nabla_\mu \phi \nabla_\nu \phi + \phi^2 \Big)
+\int_{\Gamma_{r_\infty}} \mathrm{d}^3 x \sqrt{-\gamma} \Big(-\frac{1}{2} \phi^2 -\frac{\kappa}{6} \phi^3 \Big) \bigg].
\end{equation}
Here, the action S (\ref{Scubic}) under the asymptotic boundary conditions (\ref{asbint}) is finite.
And the model is a truncation of the one discussed in \cite{Freedman:2016yue}.

We now apply the covariant phase space formalism to the model.
Following the prescription, we first take a variation of the action $S$ (\ref{Scubic}) as
\begin{align}\label{dScubic}
\delta S=& \lim_{r_\infty \to \infty}
\bigg[ \int_{M_{r_\infty}} \mathrm{d}^4 x \sqrt{-g} \big(\nabla^2 \phi + 2 \phi \big) \delta \phi
-\int_{\Gamma_{r_\infty}} \mathrm{d}^3 x \sqrt{-\gamma} \Big(n^\mu \nabla_\mu \phi + \phi+\frac{\kappa}{2} \phi^2 \Big) \delta \phi \bigg]
\notag \\
&+ \int_{\Sigma_f} \mathrm{d}^3 x \sqrt{\sigma} \tau^\mu \nabla_\mu \phi \delta \phi
- \int_{\Sigma_i} \mathrm{d}^3 x \sqrt{\sigma} \tau^\mu \nabla_\mu \phi \delta \phi.
\end{align}
From the variation of the action (\ref{dScubic}), we read out the equations of motion
\begin{equation}\label{equtri}
\big(\nabla^2 \phi + 2 \phi \big) \big|_{\widetilde{\cal{P}}} = 0.
\end{equation}
We read out the stronger asymptotic boundary conditions
\begin{equation}\label{strongbdtri}
\phi |_{\widetilde{\cal{P}}} =\Big( r^{-1} \psi + \frac{\kappa}{2} r^{-2} \psi^2 + o(r^{-2}) \Big) \Big|_{\widetilde{\cal{P}}},
\end{equation}
which are viewed as the equations of motion conjugate to the variation of the asymptotic behaviors of the field $\phi$, and which ensure that the terms on $\Gamma_{r_{\infty}}$ in the variation of the action (\ref{dScubic}) vanish on-shell under the $r_{\infty} \rightarrow \infty$ limit.
And we read out the symplectic potential
\begin{equation}\label{thetatri}
\theta=\int_{\Sigma} \mathrm{d}^3 x \sqrt{\sigma} \tau^{\mu} \nabla_{\mu} \phi \delta \phi.
\end{equation}
Then, we define the pre-phase space $\widetilde{\cal{P}}$ as the set of solutions which satisfy (\ref{equtri}), (\ref{strongbdtri}).
By taking an exterior derivative of the symplectc potential $\theta$ (\ref{thetatri}) on the set of configurations, we define the symplectic form
\begin{equation}\label{symformtri}
\omega=\int_{\Sigma} \mathrm{d}^3 x \sqrt{\sigma} \big(\tau^{\mu} \nabla_{\mu} \delta_1\phi \delta_2 \phi
-\delta_1\phi \tau^{\mu} \nabla_{\mu} \delta_2\phi \big).
\end{equation}
By taking a pullback of the symplectic form $\omega$ (\ref{symformtri}) from the set of configurations to the pre-phase space $\widetilde{\cal{P}}$, we get the symplectic form on the pre-phase space $\omega|_{\widetilde{\cal{P}}}$.
And, with (\ref{equtri}), (\ref{strongbdtri}), (\ref{symformtri}), we can show that the symplectic form $\omega|_{\widetilde{\cal{P}}}$ is conserved. So far, we have reformulated the model to a Hamiltonian system, which is specified by the pre-phase space $\widetilde{\cal{P}}$ and the symplectic form $\omega|_{\widetilde{\cal{P}}}$.

We now introduce the Killing symmetries. Specifically, we represent the Killing symmetries as
\begin{equation}\label{Xtri}
X_\xi = \int_M \mathrm{d}^4 x \xi^{\mu} \nabla_{\mu} \phi(x) \frac{\delta}{\delta \phi(x)}.
\end{equation}
Here, $\xi^{\mu}$ are the Killing fields of global AdS$_4$ spacetime.
And, for the application below, we specify that the Killing fields $\xi^{\mu}$ satisfy the Killing equations
\begin{equation}
\nabla_{\mu} \xi_{\nu}+\nabla_{\nu}\xi_{\mu}=0,
\end{equation}
and the following asymptotic behaviors
\begin{align}\label{symtri}
& \xi^A = \zeta^A (X) + \mathcal{O}(r^{-2}) \notag \\
&\xi^r = -\frac{r}{3} \hat{D}_A \zeta^A (X) + \mathcal{O}(r^{-1}),
\end{align}
with $A=(t,a)$ collectively denoting the boundary coordinate components.

We now show that the Killing symmetries $X_{\xi}$ (\ref{Xtri}) are indeed symmetries in the sense of Noether's theorem.
First, we show that the Killing symmetries $X_{\xi}$ (\ref{Xtri}) preserve the asymptotic boundary conditions (\ref{asbint}) as
\begin{equation}
X_{\xi} \cdot \delta\phi=
r^{-1} \big(\zeta^A \hat{D}_A \psi+\frac{1}{3} \hat{D}_A \zeta^A \psi \big)+o(r^{-\frac{3}{2}}).
\end{equation}
Second, we show that acting the Killing symmetries $X_{\xi}$ (\ref{Xtri}) to the action $S$ (\ref{Scubic}) produces only terms supported on the initial Cauchy surface $\Sigma_i$ and the final Cauchy surface $\Sigma_f$ as
\begin{equation}
    X_\xi \cdot \delta S= \alpha_{\xi}|_{\Sigma_f} - \alpha_{\xi}|_{\Sigma_i},
\end{equation}
where
\begin{align}\label{alphatri}
\alpha_{\xi}=\lim_{r_\infty \to \infty}
\bigg[\int_{\Sigma_{r_\infty}} \mathrm{d}^3 x \sqrt{\sigma} \tau_\rho \xi^\rho
\Big(\frac{1}{2} g^{\mu \nu} \nabla_\mu \phi \nabla_\nu \phi - \phi^2 \Big)
+\int_{\partial \Sigma_{r_\infty}} \mathrm{d}^2 x \sqrt{h} \tilde{\tau}_\mu \gamma^\mu{}_\nu \xi^\nu
\Big(\frac{1}{2} \phi^2+\frac{\kappa}{6} \phi^3 \Big) \bigg].
\end{align}

We now compute the Noether charges.
Specifically, by applying $X_{\xi}$ (\ref{Xtri}), $\theta$ (\ref{thetatri}), $\alpha_{\xi}$ (\ref{alphatri}) to (\ref{eq:noether-field-charge}), we compute the Noether charges as
\begin{equation}\label{Qtri}
Q_\xi |_{\widetilde{\cal{P}}}
=\lim_{r_\infty \to \infty} \bigg[\int_{\Sigma_{r_\infty}} \mathrm{d}^3 x \sqrt{\sigma} \tau^\mu \xi^\nu T_{0; \mu \nu}
\big|_{d=3,\Delta = 1}
-\int_{\partial \Sigma_{r_\infty}} \mathrm{d}^2 x \sqrt{h} \tilde{\tau}_\mu \gamma^\mu{}_\nu \xi^\nu
\Big(\frac{1}{2}\phi^2+\frac{\kappa}{6} \phi^3 \Big) \bigg] \bigg|_{\widetilde{\cal{P}}},
\end{equation}
where $T_{\lambda;\mu\nu}$ is introduced in (\ref{eq:curvature-coupling-T-ads}).

We can perform three cross checks in terms of the Noether's theorem.
First, we can show that the Noether charges $Q_{\xi}|_{\widetilde{\cal{P}}}$ (\ref{Qtri}) are conserved as
\begin{equation}
Q_{\xi}|_{\Sigma_f,\widetilde{\cal{P}}}-Q_{\xi}|_{\Sigma_i,\widetilde{\cal{P}}}=0.
\end{equation}
Second, we can show that the Killing symmetries $X_{\xi}$ (\ref{Xtri}) preserve the stronger asymptotic boundary conditions (\ref{strongbdtri}) as
\begin{equation}
X_{\xi} \cdot \delta\phi |_{\widetilde{\cal{P}}}
=\Big[r^{-1} X_{\xi} \cdot \delta \psi +\kappa r^{-2} \psi X_{\xi} \cdot \delta \psi+o(r^{-2}) \Big]\Big|_{\widetilde{\cal{P}}},
\end{equation}
where
\begin{equation}
X_{\xi} \cdot \delta \psi=\zeta^A \hat{D}_A \psi+\frac{1}{3} \hat{D}_A \zeta^A \psi.
\end{equation}
Third, we can show that the Noether charges $Q_{\xi}|_{\widetilde{\cal{P}}}$ (\ref{Qtri}) are the Hamiltonian generators of the Killing symmetries $X_{\xi}$ (\ref{Xtri}) as
\begin{equation}
X_{\xi} \cdot \omega |_{\widetilde{\cal{P}}}=-\delta Q_{\xi}|_{\widetilde{\cal{P}}}.
\end{equation}

We now show that the Noether charges (\ref{Qtri}) can be reexpressed as an integral of the improved stress energy tensor, similar as the free scalar field discussed in subsection \ref{subsec:minimal-alternative-quantization}.
Specifically, we reexpress the Noether charges $Q_{\xi}$ (\ref{Qtri}) as
\begin{align}
Q_{\xi} |_{\widetilde{\cal{P}}}
=& \lim_{r_\infty \to \infty} \bigg[
\int_{\Sigma_{r_\infty}} \mathrm{d}^3 x \sqrt{\sigma} \tau^\mu \xi^\nu T_{\lambda_\ast; \mu \nu}|_{d=3,\Delta = 1}
+\frac{1}{6} \int_{\Sigma_{r_\infty}} \mathrm{d}^3 x \sqrt{\sigma} \tau^\mu \xi^\nu
\big(\nabla_\mu \nabla_\nu \phi^2 - g_{\mu \nu} \nabla^2 \phi^2 + 3 g_{\mu \nu} \phi^2 \big) \notag \\
&-\int_{\partial \Sigma_{r_\infty}} \mathrm{d}^2 x \sqrt{h} \tilde{\tau}_\mu \gamma^\mu{}_\nu \xi^\nu
\Big(\frac{1}{2} \phi^2 +\frac{\kappa}{6}\phi^3 \Big) \bigg] \bigg|_{\widetilde{\cal{P}}}
\notag \\
=&\lim_{r_{\infty} \rightarrow \infty}
\bigg[\int_{\Sigma_{r_\infty}} \mathrm{d}^3 x \sqrt{\sigma} \tau^\mu \xi^\nu T_{\lambda_\ast; \mu \nu}|_{d=3,\Delta = 1}
\notag \\
&+\int_{\Sigma_{r_{\infty}}} \mathrm{d}^3 x \sqrt{\sigma}
\tau_{\nu} \nabla_{\mu} \Big(\frac{1}{6} \big(\xi^{\mu} \nabla^{\nu}\phi^2-\xi^{\nu}\nabla^{\mu}\phi^2 \big)
+\frac{1}{12} \big(\nabla^{\mu} \xi^{\nu}-\nabla^{\nu}\xi^{\mu} \big) \phi^2 \Big) \notag \\
&-\int_{\partial \Sigma_{r_\infty}} \mathrm{d}^2 x \sqrt{h} \tilde{\tau}_\mu \gamma^\mu{}_\nu \xi^\nu
\Big(\frac{1}{2} \phi^2 +\frac{\kappa}{6}\phi^3 \Big) \bigg] \bigg|_{\widetilde{\cal{P}}}
\notag \\
=&\lim_{r_{\infty} \rightarrow \infty}
\Bigg[\int_{\Sigma_{r_\infty}} \mathrm{d}^3 x \sqrt{\sigma} \tau^\mu \xi^\nu T_{\lambda_\ast; \mu \nu}|_{d=3,\Delta = 1}
\notag \\
&+\int_{\partial\Sigma_{r_{\infty}}} \mathrm{d}^2x \sqrt{h}
\bigg[ \tilde{n}_{\rho} \sigma^{\rho}_{\phantom{\rho}\mu} \tau_{\nu}
\Big(\frac{1}{6} \big(\xi^{\mu} \nabla^{\nu}\phi^2-\xi^{\nu}\nabla^{\mu}\phi^2 \big)
+\frac{1}{12} \big(\nabla^{\mu} \xi^{\nu}-\nabla^{\nu}\xi^{\mu} \big) \phi^2 \Big) \notag \\
&-\tilde{\tau}_{\mu} \gamma^{\mu}_{\phantom{\mu}\nu} \xi^{\nu} \Big(\frac{1}{2}\phi^2+\frac{\kappa}{6}\phi^3 \Big) \bigg]
\Bigg] \Bigg|_{\widetilde{\cal{P}}}
\notag \\
=&\bigg[\int_\Sigma \mathrm{d}^3 x \sqrt{\sigma} \tau^\mu \xi^\nu T_{\lambda_\ast; \mu \nu}|_{d=3,\Delta = 1} \bigg] \bigg|_{\widetilde{\cal{P}}},
\end{align}
where
\begin{equation}
\lambda_{*}=-\frac{\Delta}{4(2\Delta+1)} \bigg|_{\Delta=1}=-\frac{1}{12} .
\end{equation}

\subsection{A system with prescribed boundary source}\label{caAnomaly}

We now apply Noether's theorem to a system with prescribed boundary source. 
See \cite{Petkou:1999fv,deHaro:2000vlm,Skenderis:2002wp,Papadimitriou:2005ii} for the original work.

We first introduce the model.
Specifically, we consider the free scalar field in global AdS$_{d+1}$ spacetime, with $\Delta=\frac{d}{2}+1$, with $m^2=-\frac{d^2}{4}+1$, and with prescribed boundary source.
In more detail, we adopt the asymptotic boundary conditions
\begin{equation}
    \phi = r^{-(\frac{d}{2} - 1)} \psi(X) + o(r^{-\frac{d}{2}}). \label{caFalloff}
\end{equation}
Here, we treat $\psi$ as a background field, that is, we fix $\psi$ under the variational principle
\begin{equation}
\delta \psi=0.
\end{equation}
We then represent the action as
\begin{align}
S=&\lim_{r_{\infty} \rightarrow \infty}
\bigg[\int_{M_{r_\infty}} \mathrm{d}^{d + 1} x \sqrt{-g}
\Big(-\frac{1}{2} g^{\mu \nu} \nabla_\mu \phi \nabla_\nu \phi + \frac{d^2-4}{8} \phi^2 \Big)
-\int_{\Gamma_{r_{\infty}}} \mathrm{d}^d x \sqrt{-\gamma} \frac{d-2}{4}  \phi^2 \notag \\
&+\log r_{\infty} \int_{\Gamma} \mathrm{d}^d x \sqrt{-\hat{\gamma}}
\Big(\frac{1}{2}\hat{\gamma}^{AB} \hat{D}_A \psi \hat{D}_B \psi + \frac{(d-2)^2}{8} \psi^2 \Big) \bigg]. \label{caAction}
\end{align}
Here, $\Gamma$ is the part of the conformal boundary of the spacetime sandwiched between the initial Cauchy surface $\Sigma_i$ and the final Cauchy surface $\Sigma_f$. And the action $S$ (\ref{caAction}) under the asymptotic boundary conditions (\ref{caFalloff}) is finite.

We now apply the covariant phase space formalism to the model.
Following the prescription, we first take a variation of the action $S$ (\ref{caAction}) as
\begin{align}\label{dSca}
\delta S =&\lim_{r_{\infty} \rightarrow \infty}
\bigg[\int_{M_{r_\infty}} \mathrm{d}^{d + 1} x \sqrt{-g} \Big( \nabla^2\phi+\frac{d^2-4}{4} \phi \Big) \delta \phi
- \int_{\Gamma_{r_\infty}} \mathrm{d}^d x \sqrt{-\gamma} \Big(n^\mu \nabla_\mu \phi + \frac{d - 2}{2} \phi \Big) \delta \phi
\notag \\
&+\int_{\Sigma_{f,r_{\infty}}} \mathrm{d}^d x \sqrt{\sigma} \tau^{\mu} \nabla_{\mu} \phi \delta \phi
-\int_{\Sigma_{i,r_{\infty}}} \mathrm{d}^d x \sqrt{\sigma} \tau^{\mu} \nabla_{\mu} \phi \delta \phi \bigg] \notag \\
=&\int_{M} \mathrm{d}^{d+1} x \sqrt{-g} \Big(\nabla^2\phi+\frac{d^2-4}{4}\phi \Big) \delta\phi
+\int_{\Sigma_f} \mathrm{d}^d x \sqrt{\sigma} \tau^{\mu} \nabla_{\mu} \phi \delta\phi
-\int_{\Sigma_i} \mathrm{d}^d x \sqrt{\sigma} \tau^{\mu} \nabla_{\mu} \phi \delta \phi.
\end{align}
From the variation of the action (\ref{dSca}), we read out the equations of motion
\begin{equation}
\Big(\nabla^2\phi+\frac{d^2-4}{4} \phi \Big) \Big|_{\widetilde{\cal{P}}}=0.
\end{equation}
We read out the symplectic potential
\begin{equation}
\theta = \int_{\Sigma} \mathrm{d}^d x \sqrt{\sigma} \tau^\mu \nabla_\mu \phi \delta \phi. \label{caTheta}
\end{equation}
Then, we define the pre-phase space $\widetilde{\cal{P}}$ as the set of solutions.
By taking an exterior derivative of the symplectic potential $\theta$ (\ref{caTheta}) on the set of configurations, we define the symplectic form
\begin{equation}\label{casympotential}
\omega=\int_{\Sigma} \mathrm{d}^d x \sqrt{\sigma} \big(\tau^{\mu} \nabla_{\mu} \delta_1\phi \delta_2\phi
-\delta_1\phi \tau^{\mu} \nabla_{\mu} \delta\phi_2 \big).
\end{equation}
By taking a pullback of the symplectic form $\omega$ (\ref{casympotential}) from the set of configurations to the pre-phase space $\widetilde{\cal{P}}$, we get the symplectic form on the pre-phase space $\omega|_{\widetilde{\cal{P}}}$.
And we can show that the symplectic form $\omega|_{\widetilde{\cal{P}}}$ is conserved.

We now introduce the symmetries.
Specifically, we consider the Killing symmetries
\begin{equation}\label{casymmetry}
X_{\xi}=\int \mathrm{d}^{d+1} x \xi^{\mu} \nabla_{\mu}\phi(x) \frac{\delta}{\delta \phi(x)}
\end{equation}
that keep the boundary source $\psi$ fixed.
\footnote{Note that such symmetries $X_{\xi}$ (\ref{casymmetry}) only exist for specific choices of the boundary source $\psi$ that satisfies (\ref{symsource}).}
For the application below, we specify that the Killing fields $\xi^{\mu}$ satisfy the Killing equations
\begin{equation}\label{coKequ}
\nabla_{\mu} \xi_{\nu}+\nabla_{\nu} \xi_{\mu}=0,
\end{equation}
and the asymptotic behaviors
\footnote{The asymptotic behaviors (\ref{cosymasy}) can be verified with the expressions of the Killing fields collected in Appendix \ref{sec:expKfield}, or can be solved with the following components of the Killing equations (\ref{coKequ})
\begin{align}
&n^{\mu} n^{\nu} \big(\nabla_{\mu}\xi_{\nu}+\nabla_{\nu}\xi_{\mu} \big)=0 \notag \\
&\gamma_{\alpha}^{\phantom{\alpha}\mu} n^{\nu} \big(\nabla_{\mu} \xi_{\nu}+\nabla_{\nu} \xi_{\mu} \big)=0,
\end{align}
and the leading order asymptotic behaviors of the Killing fields
\begin{align}
& \xi^A = \zeta^A (t,\Omega) + \mathcal{O}(r^{-2}) \notag \\
&\xi^r = - r\cdot \frac{1}{d} \hat{D}_A \zeta^A (t,\Omega) + \mathcal{O}(r^{-1}).
\end{align}
}
\begin{align}\label{cosymasy}
&\xi^A= \zeta^A-\frac{1}{2d r^2} \hat{D}^A \hat{D}_B \zeta^B+{\cal{O}}(r^{-4}) \notag \\
&\xi^r = - \frac{r}{d} \hat{D}_A\zeta^A-\frac{1}{2dr} \hat{D}_A \zeta^A + \mathcal{O}(r^{-3}).
\end{align}
And we specify that $\zeta^A$ in (\ref{cosymasy}) satisfy
\begin{equation}\label{cacomsym}
\hat{D}_A \big(\hat{\gamma}_{BC} \zeta^C \big)+
\hat{D}_B \big(\hat{\gamma}_{AC} \zeta^C \big)
-\frac{2}{d} \hat{\gamma}_{AB} \hat{D}_C \zeta^C = 0,
\end{equation}
and
\begin{equation}\label{symsource}
\zeta^A \hat{D}_A \psi + \frac{d - 2}{2 d} \hat{D}_A \zeta^A \psi = 0.
\end{equation}

We now show that the Killing symmetries $X_{\xi}$ (\ref{casymmetry}) are indeed symmetries in the sense of Noether's theorem.
Specifically, we act the Killing symmetries $X_{\xi}$ (\ref{casymmetry}) to the action $S$ (\ref{caAction}) as
\begin{align}\label{symtransS}
&X_{\xi} \cdot \delta S \notag \\
=&
\lim_{r_{\infty} \rightarrow \infty}
\Bigg\{
\int_{M_{r_{\infty}}} \mathrm{d}^{d+1}x \sqrt{-g} \nabla_{\rho}
\bigg[\xi^{\rho} \Big(-\frac{1}{2} g^{\mu\nu} \nabla_{\mu} \phi \nabla_{\nu} \phi
+\frac{d^2-4}{8} \phi^2 \Big) \bigg]
-\int_{\Gamma_{r_{\infty}}} \mathrm{d}^d x \sqrt{-\gamma} \frac{d-2}{4} \xi^{\mu} \nabla_{\mu} \phi^2 \notag \\
&+\log r_{\infty} \int_{\Gamma} \mathrm{d}^d x \sqrt{-\hat{\gamma}}
\bigg[\hat{\gamma}^{AB} \hat{D}_A \psi \hat{D}_B \Big( \zeta^C \hat{D}_C \psi+\frac{d-2}{2d} \hat{D}_C \zeta^C \psi \Big)
+\frac{(d-2)^2}{4} \psi \Big(\zeta^A \hat{D}_A \psi+\frac{d-2}{2d} \hat{D}_A \zeta^A \psi \Big) \bigg]  \Bigg\} \notag \\
=&\lim_{r_{\infty} \rightarrow \infty}
\Bigg\{\int_{\Sigma_{f,r_{\infty}}} \mathrm{d}^d x \sqrt{\sigma}
\tau_{\rho} \xi^{\rho} \Big(\frac{1}{2} g^{\mu\nu} \nabla_{\mu} \phi \nabla_{\nu} \phi-\frac{d^2-4}{8} \phi^2 \Big)
+\int_{\partial\Sigma_{f,r_{\infty}}} \mathrm{d}^{d-1} x \sqrt{h}
\frac{d-2}{4} \tilde{\tau}_{\mu} \gamma^{\mu}_{\phantom{\mu}\nu} \xi^{\nu} \phi^2 \notag \\
&-\int_{\Sigma_{i,r_{\infty}}} \mathrm{d}^d x \sqrt{\sigma} \tau_{\rho} \xi^{\rho}
\Big(\frac{1}{2} g^{\mu\nu} \nabla_{\mu} \phi \nabla_{\nu}\phi-\frac{d^2-4}{8} \phi^2 \Big)
-\int_{\partial\Sigma_{i,r_{\infty}}} \mathrm{d}^{d-1} x \sqrt{h}
\frac{d-2}{4} \tilde{\tau}_{\mu} \gamma^{\mu}_{\phantom{\mu}\nu} \xi^{\nu} \phi^2 \notag \\
&+\int_{\Gamma_{r_{\infty}}} \mathrm{d}^d x \sqrt{-\gamma}
\bigg[n_{\rho} \xi^{\rho} \Big(-\frac{1}{2} g^{\mu\nu} \nabla_{\mu}\phi \nabla_{\nu} \phi
-\frac{(d-2)^2}{8} \phi^2-\frac{d-2}{4} n^{\mu} \nabla_{\mu} \phi^2 \Big) \notag \\
&+\frac{d-2}{4} \big(\widetilde{D}_{\mu} (\gamma^{\mu}_{\phantom{\mu}\nu} \xi^{\nu})+dn_{\mu} \xi^{\mu} \big) \phi^2 \bigg] \notag \\
&+\log r_{\infty} \int_{\Gamma} \mathrm{d}^d x \sqrt{-\hat{\gamma}}
\bigg[ \hat{D}_A \Big(\frac{1}{2} \zeta^A \hat{\gamma}^{BC} \hat{D}_B \psi \hat{D}_C \psi
+\frac{(d-2)^2}{8} \zeta^A \psi^2 +\frac{d-2}{4d} \hat{D}^A \hat{D}_B \zeta^B \psi^2 \Big) \notag \\
&+\frac{1}{2} \Big(\hat{D}_A (\hat{\gamma}_{BC} \zeta^C)+\hat{D}_B(\hat{\gamma}_{AC} \zeta^C)-\frac{2}{d} \hat{\gamma}_{AB} \hat{D}_C\zeta^C \Big)
\hat{D}^A \psi \hat{D}^B \psi
-\frac{d-2}{4d} \Big( \hat{D}^2 \hat{D}_A \zeta^A+(d-2) \hat{D}_A \zeta^A \Big) \psi^2 \bigg] \Bigg\} \notag \\
=&\lim_{r_{\infty} \rightarrow \infty}
\bigg[\int_{\Sigma_{f,r_{\infty}}} \mathrm{d}^d x \sqrt{\sigma}
\tau_{\rho} \xi^{\rho} \Big(\frac{1}{2} g^{\mu\nu} \nabla_{\mu} \phi \nabla_{\nu} \phi-\frac{d^2-4}{8} \phi^2 \Big)
+\int_{\partial\Sigma_{f,r_{\infty}}} \mathrm{d}^{d-1} x \sqrt{h}
\frac{d-2}{4} \tilde{\tau}_{\mu} \gamma^{\mu}_{\phantom{\mu}\nu} \xi^{\nu} \phi^2 \notag \\
&-\log r_{r_{\infty}} \int_{\partial\Sigma_f} \mathrm{d}^{d-1} x \sqrt{\bar{h}}
\hat{\tau}_A \Big(\frac{1}{2} \zeta^A \hat{\gamma}^{BC} \hat{D}_B \psi \hat{D}_C \psi
+\frac{(d-2)^2}{8} \zeta^A \psi^2 +\frac{d-2}{4d} \hat{D}^A \hat{D}_B \zeta^B \psi^2 \Big) \bigg] \notag \\
&-\lim_{r_{\infty} \rightarrow \infty}
\bigg[\int_{\Sigma_{i,r_{\infty}}} \mathrm{d}^d x \sqrt{\sigma}
\tau_{\rho} \xi^{\rho} \Big(\frac{1}{2} g^{\mu\nu} \nabla_{\mu} \phi \nabla_{\nu} \phi-\frac{d^2-4}{8} \phi^2 \Big)
+\int_{\partial\Sigma_{i,r_{\infty}}} \mathrm{d}^{d-1} x \sqrt{h}
\frac{d-2}{4} \tilde{\tau}_{\mu} \gamma^{\mu}_{\phantom{\mu}\nu} \xi^{\nu} \phi^2 \notag \\
&-\log r_{\infty} \int_{\partial\Sigma_i} \mathrm{d}^{d-1} x \sqrt{\bar{h}}
\hat{\tau}_A \Big(\frac{1}{2} \zeta^A \hat{\gamma}^{BC} \hat{D}_B \psi \hat{D}_C \psi
+\frac{(d-2)^2}{8} \zeta^A \psi^2 +\frac{d-2}{4d} \hat{D}^A \hat{D}_B \zeta^B \psi^2 \Big) \bigg] \notag \\
&+\int_{\Gamma} \mathrm{d}^d x \sqrt{-\hat{\gamma}}
\hat{D}_C \zeta^C \Big(\frac{1}{2d} \hat{\gamma}^{AB} \hat{D}_A \psi \hat{D}_B \psi
+\frac{(d-2)^2}{8d} \psi^2 \Big) \notag \\
=&\alpha_{\xi}|_{\Sigma_f}-\alpha_{\xi}|_{\Sigma_i}+\beta_{\xi}|_{M}.
\end{align}
Here, $\alpha_{\xi}$, $\beta_{\xi}$ are denoted as
\begin{align}\label{caalpha}
\alpha_{\xi}=&\lim_{r_{\infty} \rightarrow \infty}
\bigg[\int_{\Sigma_{r_{\infty}}} \mathrm{d}^d x \sqrt{\sigma}
\tau_{\rho} \xi^{\rho} \Big(\frac{1}{2} g^{\mu\nu} \nabla_{\mu} \phi \nabla_{\nu} \phi-\frac{d^2-4}{8} \phi^2 \Big)
+\int_{\partial\Sigma_{r_{\infty}}} \mathrm{d}^{d-1} x \sqrt{h}
\frac{d-2}{4} \tilde{\tau}_{\mu} \gamma^{\mu}_{\phantom{\mu}\nu} \xi^{\nu} \phi^2 \notag \\
&-\log r_{r_{\infty}} \int_{\partial\Sigma} \mathrm{d}^{d-1} x \sqrt{\bar{h}}
\hat{\tau}_A \Big(\frac{1}{2} \zeta^A \hat{\gamma}^{BC} \hat{D}_B \psi \hat{D}_C \psi
+\frac{(d-2)^2}{8} \zeta^A \psi^2 +\frac{d-2}{4d} \hat{D}^A \hat{D}_B \zeta^B \psi^2 \Big) \bigg],
\end{align}
and
\begin{equation}\label{cabeta}
\beta_{\xi}=\int_{\Gamma} \mathrm{d}^d x \sqrt{-\hat{\gamma}}
\hat{D}_C \zeta^C \Big(\frac{1}{2d} \hat{\gamma}^{AB} \hat{D}_A \psi \hat{D}_B \psi
+\frac{(d-2)^2}{8d} \psi^2 \Big) .
\end{equation}
$\beta_{\xi}$ is configuration independent.
In deriving (\ref{symtransS}), we have used (\ref{connectionhat}), (\ref{connectiontilde}), (\ref{cacomsym}), (\ref{symsource}).
And we have used
\begin{equation}
\hat{D}^2 \hat{D}_A \zeta^A+(d-2) \hat{D}_A \zeta^A=0,
\end{equation}
which can be verified as
\begin{align}
0=&\hat{D}^A \hat{D}^B \big(\hat{D}_A \zeta_B+\hat{D}_B \zeta_A-\frac{2}{d} \hat{\gamma}_{AB} \hat{D}_C \zeta^C \big) \notag \\
=&\frac{2(d-1)}{d} \hat{D}^2 \hat{D}_A \zeta^A+\frac{2}{d} \hat{R} \hat{D}_A \zeta^A+\hat{D}_A \hat{R} \zeta^A
+\hat{R}^{AB} \big(\hat{D}_A \zeta_B+\hat{D}_B \zeta_A-\frac{2}{d} \hat{\gamma}_{AB} \hat{D}_C \zeta^C \big) \notag \\
=& \frac{2(d-1)}{d} \hat{D}^2 \hat{D}_A \zeta^A+\frac{2(d-1)(d-2)}{d} \hat{D}_A \zeta^A.
\end{align}
From (\ref{symtransS}), we show that the symmetries $X_{\xi}$ (\ref{casymmetry}) are indeed symmetries in the sense of Noether's theorem with the anomaly term $\beta_{\xi}$ (\ref{cabeta}).
\footnote{
The anomaly term $\beta_{\xi}$ (\ref{cabeta}) is relevant to the matter conformal anomaly discussed in \cite{Petkou:1999fv,deHaro:2000vlm,Skenderis:2002wp,Papadimitriou:2005ii}.
Specifically, by introducing total derivative terms and by taking integration by parts in (\ref{symtransS}), we can reorganize $\alpha_{\xi}$, $\beta_{\xi}$ to $\widetilde{\alpha}_{\xi}$, $\widetilde{\beta}_{\xi}$ as
\begin{align}\label{alphabetatilde}
\widetilde{\alpha}_{\xi}=&\alpha_{\xi}
+\int_{\Sigma} \mathrm{d}^{d-1} x \sqrt{\bar{h}}
\hat{\tau}_A \Big(\frac{1}{2d} \hat{D}_B \zeta^B \psi \hat{D}^A\psi
-\frac{1}{4d} \hat{D}^A \hat{D}_B \zeta^B \psi^2
-\lambda \zeta^A \psi^2\Big) \notag \\
\widetilde{\beta}_{\xi}=&\beta_{\xi}
+\int_{\Gamma}\mathrm{d}^d x \sqrt{-\hat{\gamma}}
\hat{D}_A \Big(-\frac{1}{2d} \hat{D}_B \zeta^B \psi \hat{D}^A \psi
+\frac{1}{4d} \hat{D}^A \hat{D}_B \zeta^B \psi^2 +\lambda \zeta^A \psi^2 \Big) \notag \\
=&\int_\Gamma \mathrm{d}^d x \sqrt{-\hat{\gamma}} \hat{D}_A \zeta^A
\Big(-\frac{1}{2d} \psi \hat{D}^2 \psi+ \frac{(d - 2)(d-4)+16\lambda}{8d} \psi^2 \Big),
\end{align}
where $\lambda$ is an arbitrary constant.
In the expression $\widetilde{\beta}_{\xi}$ (\ref{alphabetatilde}), the term proportional to $\psi \hat{D}^2 \psi$ has the same structure as the matter conformal anomaly for the case of Poincare AdS$_{d+1}$ spacetime \cite{Petkou:1999fv,deHaro:2000vlm,Skenderis:2002wp,Papadimitriou:2005ii}.
And the remaining term may compensate for the possibly difference of the expressions of the matter conformal anomaly between the case of global AdS$_{d+1}$ spacetime and the case of Poincare AdS$_{d+1}$ spacetime.
Here, we take the matter conformal anomaly as the one derived from Weyl transformation \cite{Petkou:1999fv,deHaro:2000vlm,Skenderis:2002wp,Papadimitriou:2005ii}.}

We now compute the Noether charges.
Specifically, by applying $X_{\xi}$ (\ref{casymmetry}), $\theta$ (\ref{caTheta}), $\alpha_{\xi}$ (\ref{caalpha}) to (\ref{eq:noether-field-charge}), we compute the Noether charges as
\begin{align}\label{caQ}
Q_{\xi}|_{\widetilde{\cal{P}}}=&
\big(X_{\xi} \cdot \theta-\alpha_{\xi}\big) \big|_{\widetilde{\cal{P}}} \notag \\
=&\lim_{r_{\infty}\rightarrow \infty}
\bigg[
\int_{\Sigma_{r_{\infty}}} \mathrm{d}^d x \sqrt{\sigma} \tau^{\mu} \xi^{\nu} T_{0;\mu\nu}|_{\Delta=\frac{d}{2}+1}
-\int_{\partial\Sigma_{r_{\infty}}} \mathrm{d}^{d-1} x \sqrt{h} \frac{d-2}{4} \tilde{\tau}_{\mu} \gamma^{\mu}_{\phantom{\mu}\nu} \xi^{\nu} \phi^2 \notag \\
&+\log r_{\infty} \int_{\partial\Sigma} \mathrm{d}^{d-1} x \sqrt{\bar{h}}
\hat{\tau}_A \Big(\frac{1}{2} \zeta^A \hat{\gamma}^{BC} \hat{D}_B \psi \hat{D}_C \psi
+\frac{(d-2)^2}{8} \zeta^A \psi^2 +\frac{d-2}{4d} \hat{D}^A \hat{D}_B \zeta^B \psi^2 \Big) \bigg] \bigg|_{\widetilde{\cal{P}}}.
\end{align}

We now perform two cross checks in terms of the Noether's theorem.
First, we show that the Noether charges $Q_{\xi}$ (\ref{caQ}) are conserved up to the configuration independent anomaly term $\beta_{\xi}$ as
\begin{align}
&Q_{\xi}|_{\Sigma_f,\widetilde{\cal{P}}}-Q_{\xi}|_{\Sigma_i,\widetilde{\cal{P}}} \notag \\
=&\lim_{r_{\infty}\rightarrow \infty}
\bigg[
-\int_{M_{r_{\infty}}} \mathrm{d}^{d+1} x \sqrt{-g}
\nabla^{\mu} \big( \xi^{\nu} T_{0;\mu\nu} |_{\Delta=\frac{d}{2}+1} \big)
+\int_{\Gamma_{r_{\infty}}} \mathrm{d}^d x \sqrt{-\gamma}
\Big(n^{\mu} \xi^{\nu} T_{0;\mu\nu} |_{\Delta=\frac{d}{2}+1}
+\frac{d-2}{4} \widetilde{D}_{\mu} \big(\gamma^{\mu}_{\phantom{\mu}\nu} \xi^{\nu} \phi^2 \big) \Big) \notag \\
&-\log r_{\infty} \int_{\Gamma} \mathrm{d}^d x \sqrt{-\hat{\gamma}}
\hat{D}_A \Big(\frac{1}{2} \zeta^A \hat{\gamma}^{BC} \hat{D}_B \psi \hat{D}_C \psi
+\frac{(d-2)^2}{8} \zeta^A \psi^2 +\frac{d-2}{4d} \hat{D}^A \hat{D}_B \zeta^B \psi^2 \Big) \bigg] \bigg|_{\widetilde{\cal{P}}} \notag \\
=&\lim_{r_{\infty} \rightarrow \infty}
\Bigg\{
\int_{\Gamma_{r_{\infty}}} \mathrm{d}^d x \sqrt{-\gamma}
\bigg[n_{\rho} \xi^{\rho} \Big((n^{\mu} \nabla_{\mu}\phi)^2-\frac{1}{2} g^{\mu\nu} \nabla_{\mu}\phi \nabla_{\nu}\phi
-\frac{(d-2)^2}{8} \phi^2 \Big) \notag \\
&+\Big(n^{\mu}\nabla_{\mu}\phi+\frac{d-2}{2}\phi \Big) \gamma^{\nu}_{\phantom{\nu}\rho} \xi^{\rho} \widetilde{D}_{\nu} \phi
+\frac{d-2}{4} \Big( \widetilde{D}_{\mu} (\gamma^{\mu}_{\phantom{\mu}\nu} \xi^{\nu})+dn_{\mu}\xi^{\mu} \Big) \phi^2 \bigg] \notag \\
&-\log r_{\infty} \int_{\Gamma} \mathrm{d}^d x \sqrt{-\hat{\gamma}}
\bigg[\hat{\gamma}^{AB} \hat{D}_A \Big(\zeta^C \hat{D}_C \psi+\frac{d-2}{2d} \hat{D}_C \zeta^C \psi \Big) \hat{D}_B \psi
+\frac{(d-2)^2}{4} \Big(\zeta^A \hat{D}_A\psi+\frac{d-2}{2d} \hat{D}_A \zeta^A \psi \Big) \psi \notag \\
&-\frac{1}{2} \Big(\hat{D}_A \big(\hat{\gamma}_{BC} \zeta^C \big)+\hat{D}_B \big(\hat{\gamma}_{AC} \zeta^C \big)
-\frac{2}{d} \hat{\gamma}_{AB} \hat{D}_C \zeta^C \Big) \hat{D}^A \psi \hat{D}^B \psi
+\frac{d-2}{4d} \Big(\hat{D}^2 \hat{D}_A \zeta^A+(d-2) \hat{D}_A \zeta^A \Big) \psi^2 \bigg] \Bigg\} \Bigg|_{\widetilde{\cal{P}}} \notag \\
=&\int_{\Gamma} \mathrm{d}^d x \sqrt{-\hat{\gamma}} \hat{D}_C \zeta^C
\Big(\frac{1}{2d} \hat{\gamma}^{AB} \hat{D}_A \psi \hat{D}_B \psi
+\frac{(d-2)^2}{8d} \psi^2 \Big) \notag \\
=&\beta_{\xi} |_{M}.
\end{align}
Second, we show that the Noether charges $Q_{\xi}$ (\ref{caQ}) are the Hamiltonian generators of the symmetries $X_{\xi}$ (\ref{casymmetry}) as
\begin{align}
&X_{\xi} \cdot \omega|_{\widetilde{\cal{P}}} \notag \\
=&\lim_{r_{\infty} \rightarrow \infty}
\bigg[\int_{\Sigma_{r_{\infty}}} \mathrm{d}^d x \sqrt{\sigma} (-1)\tau^{\mu} \xi^{\nu} \delta T_{0;\mu\nu}
|_{\Delta=\frac{d}{2}+1}
+\int_{\partial\Sigma_{r_{\infty}}} \mathrm{d}^{d-1}x \sqrt{h}
\tilde{n}_{\rho} \gamma^{\rho}_{\phantom{\rho}\mu} \tau_{\nu}
\big(\xi^{\mu} \nabla^{\nu} \phi \delta \phi-\xi^{\nu} \nabla^{\mu} \phi \delta\phi \big) \bigg] \bigg|_{\widetilde{\cal{P}}} \notag \\
=&\lim_{r_{\infty} \rightarrow \infty}
\bigg[\int_{\Sigma_{r_{\infty}}} \mathrm{d}^d x \sqrt{\sigma} (-1)\tau^{\mu} \xi^{\nu} \delta T_{0;\mu\nu}
|_{\Delta=\frac{d}{2}+1}
+\int_{\partial \Sigma_{r_{\infty}}} \mathrm{d}^{d-1}x \sqrt{h} \frac{d-2}{2}
\tilde{\tau}_{\mu} \gamma^{\mu}_{\phantom{\mu}\nu} \xi^{\nu} \phi \delta \phi \bigg] \bigg|_{\widetilde{\cal{P}}} \notag \\
=&-\delta Q_{\xi} |_{\widetilde{\cal{P}}}.
\end{align}

\subsection{The $T\bar{T}$ deformed free massless scalar field}\label{TTbard}

We now apply Noether's theorem to the $T\bar{T}$ deformed free massless scalar field.
See \cite{Cavaglia:2016oda} for the original work.

We now introduce the model. Specifically, we introduce the coordinate system $(t,x)$, with $t\in (-\infty,\infty)$, $x\sim x+2\pi$.
We represent the action as
\begin{equation}\label{STTbar}
S=\int_{t_i}^{t_f} dt \int_0^{2\pi} dx \frac{1-D}{2\lambda},
\end{equation}
with
\begin{equation}
D=\sqrt{1-2\lambda \big((\partial_t\phi)^2-(\partial_x\phi)^2 \big)}
=\sqrt{1-8\lambda \partial_u\phi \partial_v\phi }.
\end{equation}
Here, we have introduced the $(u,v)$ coordinate system as
\begin{align}
&u=t-x \notag \\
&v=t+x,
\end{align}
and
\begin{align}
&\partial_u=\frac{1}{2} \partial_t-\frac{1}{2} \partial_x \notag \\
&\partial_v=\frac{1}{2} \partial_t+\frac{1}{2} \partial_x.
\end{align}

We now apply the covariant phase space formalism to the model.
Following the prescription, we first take a variation of the action $S$ (\ref{STTbar}) as
\begin{align}\label{deltaSTTbar}
\delta S=&\int_{t_i}^{t_f} dt \int_0^{2\pi} dx (-2)
\bigg(\partial_{u} \Big(\frac{\partial_v\phi}{D}\Big)+\partial_v\Big(\frac{\partial_u\phi}{D} \Big) \bigg) \delta\phi \notag \\
&+\int_0^{2\pi} dx \frac{\partial_u\phi+\partial_v\phi}{D} \delta \phi \Big|_{t=t_f}
-\int_0^{2\pi} dx \frac{\partial_u\phi+\partial_v\phi}{D} \delta \phi \Big|_{t=t_i} .
\end{align}
From the variation of the action (\ref{deltaSTTbar}), we read out the equations of motion
\begin{equation}
\bigg(\partial_{u} \Big(\frac{\partial_v\phi}{D}\Big)+\partial_v\Big(\frac{\partial_u\phi}{D} \Big) \bigg) \bigg|_{\widetilde{\cal{P}}}=0,
\end{equation}
or equivalently as
\begin{equation}
\Big(\big(1-4\lambda \partial_u\phi \partial_v\phi \big) \partial_u\partial_v\phi
+2\lambda (\partial_v\phi)^2 \partial_u^2\phi +2\lambda (\partial_u\phi)^2 \partial_v^2\phi\Big) \Big|_{\widetilde{\cal{P}}} =0.
\end{equation}
And we read out the symplectic potential
\begin{equation}\label{thetaTTbar}
\theta=\int_0^{2\pi} dx \frac{\partial_u\phi+\partial_v\phi}{D} \delta \phi .
\end{equation}
Then, we define the pre-phase space $\widetilde{\cal{P}}$ as the set of solutions.
By taking an exterior derivative of the symplectic potential $\theta$ (\ref{thetaTTbar}) on the set of configurations, we define the symplectic form as
\begin{equation}\label{symTTbar}
\omega=\int_0^{2\pi} dx
\bigg[\delta_1 \Big(\frac{\partial_u\phi+\partial_v\phi}{D}\Big) \delta_2\phi
-\delta_1\phi \delta_2 \Big(\frac{\partial_u\phi+\partial_v\phi}{D} \Big) \bigg].
\end{equation}
By taking a pullback of the symplectic form $\omega$ (\ref{symTTbar}) from the set of configurations to the pre-phase space $\widetilde{\cal{P}}$, we get the symplectic form on the pre-phase space $\omega|_{\widetilde{\cal{P}}}$.
And we can show that the symplectic form $\omega|_{\widetilde{\cal{P}}}$ is conserved as
\begin{align}
\frac{d}{dt} \omega \Big|_{\widetilde{\cal{P}}}
=&\int_0^{2\pi} dx \Bigg\{
\big(\partial_t+\partial_x \big)  \bigg[ \delta_1 \Big(\frac{\partial_u\phi}{D}\Big) \delta_2 \phi \bigg]
+\big(\partial_t-\partial_x\big) \bigg[ \delta_1 \Big(\frac{\partial_v \phi}{D} \Big) \delta_2 \phi \bigg] \notag \\
&-\big(\partial_t+\partial_x \big) \bigg[ \delta_1\phi \delta_2 \Big(\frac{\partial_u\phi}{D} \Big) \bigg]
-\big(\partial_t-\partial_x \big) \bigg[ \delta_1 \phi \delta_2 \Big(\frac{\partial_v \phi}{D} \Big) \bigg]
\Bigg\} \Bigg|_{\widetilde{\cal{P}}}
\notag \\
=&\int_0^{2\pi} dx
\Bigg\{2\partial_v \bigg[ \delta_1 \Big(\frac{\partial_u\phi}{D}\Big) \delta_2 \phi \bigg]
+2\partial_u \bigg[ \delta_1 \Big(\frac{\partial_v \phi}{D} \Big) \delta_2 \phi \bigg]
-2\partial_v \bigg[ \delta_1\phi \delta_2 \Big(\frac{\partial_u\phi}{D} \Big) \bigg]
-2\partial_u \bigg[ \delta_1 \phi \delta_2 \Big(\frac{\partial_v \phi}{D} \Big) \bigg]
\Bigg\} \Bigg|_{\widetilde{\cal{P}}} \notag \\
=&\Bigg\{
2\delta_1 \bigg[ \partial_v \Big(\frac{\partial_u\phi}{D} \Big)+\partial_u \Big(\frac{\partial_v\phi}{D}\Big) \bigg] \delta_2\phi
-2\delta_1\phi \delta_2 \bigg[\partial_v \Big(\frac{\partial_u\phi}{D}\Big)+\partial_u\Big(\frac{\partial_v\phi}{D}\Big) \bigg] \notag \\
&-\frac{2}{D^2} \delta_1 D \delta_2 \big(\partial_u\phi \partial_v\phi \big)
+\frac{2}{D^2} \delta_1 \big(\partial_u\phi \partial_v\phi \big) \delta_2 D \Bigg\} \Bigg|_{\widetilde{\cal{P}}} \notag \\
=&0.
\end{align}
So far, we have reformulated the model to a Hamiltonian system, which is specified by the pre-phase space $\widetilde{\cal{P}}$ and the symplectic form $\omega|_{\widetilde{\cal{P}}}$.

We now introduce the symmetries of the model. Specifically, we represent the symmetries as
\begin{align}\label{Xuv}
&X_{u,n}=\int dt \int_{0}^{2\pi} dx K_{u,n}(t,x) \frac{\delta}{\delta\phi(t,x)} \notag \\
&X_{v,n}=\int dt \int_{0}^{2\pi} dx K_{v,n}(t,x) \frac{\delta}{\delta\phi(t,x)},
\end{align}
with
\begin{align}
&K_{u,n}=\frac{1+(n-1)D}{2} \Big(\frac{2\partial_{u}\phi}{1+D} \Big)^{n-1} \notag \\
&K_{v,n}=\frac{1+(n-1)D}{2} \Big(\frac{2\partial_{v}\phi}{1+D} \Big)^{n-1},
\end{align}
for $n=1,2,3,...$.

We now show that the symmetries $X_{u/v,n}$ (\ref{Xuv}) are indeed symmetries in the sense of Noether's theorem. Specifically, we act the symmetries $X_{u/v,n}$ (\ref{Xuv}) to the action $S$ (\ref{STTbar}) as
\begin{align}\label{XuS}
&X_{u,n} \cdot \delta S \notag \\
=&\int_{t_i}^{t_f} dt \int_0^{2\pi} dx
\frac{2}{D} \big(\partial_v\phi \partial_u K_{u,n}+\partial_u\phi \partial_vK_{u,n} \big) \notag \\
=&\int_{t_i}^{t_f} dt \int_0^{2\pi} dx
\Bigg[\partial_u \bigg(n \partial_v \phi \Big(\frac{2\partial_{u} \phi}{1+D} \Big)^{n-1} \bigg)
+\partial_v \bigg((n-2) \partial_u\phi \Big(\frac{2\partial_u \phi}{1+D} \Big)^{n-1} \bigg) \Bigg] \notag \\
=&\int_0^{2\pi} dx
\frac{(n-2) \partial_u\phi+n \partial_v \phi}{2} \Big(\frac{2\partial_{u} \phi}{1+D} \Big)^{n-1} \bigg|_{t=t_f}
-\int_0^{2\pi} dx
\frac{(n-2) \partial_u\phi+n \partial_v \phi}{2} \Big(\frac{2\partial_{u} \phi}{1+D} \Big)^{n-1} \bigg|_{t=t_i} ,
\end{align}
and
\begin{align}\label{XvS}
&X_{v,n} \cdot \delta S \notag \\
=&\int_{t_i}^{t_f} dt \int_0^{2\pi} dx \frac{2}{D} \big(\partial_v \phi \partial_u K_{v,n}+\partial_u\phi \partial_v K_{v,n} \big)
\notag \\
=&\int_{t_i}^{t_f} dt \int_0^{2\pi} dx
\Bigg[\partial_u \bigg( (n-2)\partial_v\phi \Big(\frac{2\partial_v\phi}{1+D}\Big)^{n-1} \bigg)
+\partial_v \bigg(n\partial_u\phi \Big(\frac{2\partial_v\phi}{1+D}\Big)^{n-1} \bigg) \Bigg] \notag \\
=&\int_0^{2\pi} dx
\frac{n \partial_u\phi+(n-2)\partial_v\phi}{2} \Big(\frac{2\partial_v\phi}{1+D} \Big)^{n-1} \bigg|_{t=t_f}
-\int_0^{2\pi} dx
\frac{n \partial_u\phi+(n-2)\partial_v\phi}{2} \Big(\frac{2\partial_v\phi}{1+D} \Big)^{n-1} \bigg|_{t=t_i} .
\end{align}
From (\ref{XuS}), (\ref{XvS}), we show that the symmetries (\ref{Xuv}) are indeed symmetries in the sense of Noether's theorem.
And we also read out the corresponding $\alpha_{u,n}$, $\alpha_{v,n}$ as
\begin{align}\label{alphauv}
&\alpha_{u,n}=\int_0^{2\pi} dx
\frac{(n-2) \partial_u\phi+n \partial_v \phi}{2} \Big(\frac{2\partial_{u} \phi}{1+D} \Big)^{n-1} \notag \\
&\alpha_{v,n}=\int_0^{2\pi} dx
\frac{n \partial_u\phi+(n-2)\partial_v\phi}{2} \Big(\frac{2\partial_v\phi}{1+D} \Big)^{n-1}.
\end{align}

We now compute the Noether charges. Specifically, by applying $X_{u/v,n}$ (\ref{Xuv}), $\theta$ (\ref{thetaTTbar}), $\alpha_{u/v,n}$ (\ref{alphauv}) to (\ref{eq:noether-field-charge}), we compute the Noether charges as
\begin{align}\label{QTTbar}
&Q_{u,n}|_{\widetilde{\cal{P}}}=\int_0^{2\pi} dx \frac{(1+D)\partial_u\phi+(1-D)\partial_v\phi}{2D}
\Big(\frac{2\partial_u\phi}{1+D}\Big)^{n-1} \bigg|_{\widetilde{\cal{P}}} \notag \\
&Q_{v,n}|_{\widetilde{\cal{P}}}=\int_0^{2\pi} dx
\frac{(1-D)\partial_u\phi+(1+D)\partial_v\phi}{2D}
\Big(\frac{2\partial_v\phi}{1+D}\Big)^{n-1} \bigg|_{\widetilde{\cal{P}}}.
\end{align}

We now perform three cross checks in terms of Noether's theorem.
First, we show that the Noether charges $Q_{u/v,n}|_{\widetilde{\cal{P}}}$ (\ref{QTTbar}) are conserved as
\begin{align}\label{conserveu}
\frac{d}{dt}Q_{u,n} \Big|_{\widetilde{\cal{P}}}=&
\int_0^{2\pi} dx \Bigg\{
\big(\partial_t+\partial_x \big)
\bigg[\frac{(1+D)\partial_u \phi}{2D} \Big(\frac{2\partial_u\phi}{1+D}\Big)^{n-1} \bigg]
+\big(\partial_t-\partial_x\big)
\bigg[\frac{(1-D)\partial_v \phi}{2D} \Big(\frac{2\partial_u\phi}{1+D} \Big)^{n-1} \bigg] \Bigg\} \Bigg|_{\widetilde{\cal{P}}}
\notag \\
=&
\int_0^{2\pi} dx \Bigg\{
\partial_v \bigg[\frac{(1+D)\partial_u\phi}{D} \Big(\frac{2\partial_u \phi}{1+D}\Big)^{n-1} \bigg]
+\partial_u \bigg[\frac{(1-D)\partial_v\phi}{D} \Big(\frac{2\partial_u \phi}{1+D} \Big)^{n-1} \bigg] \Bigg\}
\Bigg|_{\widetilde{\cal{P}}}\notag \\
=&\int_0^{2\pi} dx \bigg[\partial_u \Big(\frac{\partial_v\phi}{D} \Big)+\partial_v \Big(\frac{\partial_u\phi}{D} \Big) \bigg]
\big(1+(n-1)D) \Big(\frac{2\partial_u\phi}{1+D} \Big)^{n-1} \bigg|_{\widetilde{\cal{P}}} \notag \\
=&0,
\end{align}
and
\begin{align}\label{conservev}
\frac{d}{dt} Q_{v,n} \Big|_{\widetilde{\cal{P}}}=&
\int_0^{2\pi} dx \Bigg\{
\big(\partial_t+\partial_x\big) \bigg[\frac{(1-D)\partial_u\phi}{2D} \Big(\frac{2\partial_v\phi}{1+D} \Big)^{n-1} \bigg]
+\big(\partial_t-\partial_x\big) \bigg[\frac{(1+D)\partial_v\phi}{2D} \Big(\frac{2\partial_v\phi}{1+D} \Big)^{n-1} \bigg] \Bigg\}
\Bigg|_{\widetilde{\cal{P}}} \notag \\
=&\int_0^{2\pi} dx \Bigg\{
\partial_v \bigg[\frac{(1-D)\partial_u\phi}{D} \Big(\frac{2\partial_v\phi}{1+D}\Big)^{n-1} \bigg]
+\partial_u \bigg[\frac{(1+D)\partial_v\phi}{D} \Big(\frac{2\partial_v\phi}{1+D} \Big)^{n-1} \bigg] \Bigg\} \Bigg|_{\widetilde{\cal{P}}} \notag \\
=&\int_0^{2\pi} dx
\bigg[\partial_u \Big(\frac{\partial_v\phi}{D}\Big)+\partial_v \Big(\frac{\partial_u\phi}{D} \Big) \bigg]
\big(1+(n-1)D \big) \Big(\frac{2\partial_v\phi}{1+D} \Big)^{n-1} \bigg|_{\widetilde{\cal{P}}} \notag \\
=&0.
\end{align}
Second, we show that the symmetries $X_{u/v,n}$ (\ref{Xuv}) map solutions to solutions as
\begin{align}\label{mapu}
&X_{u,n} \cdot \delta \bigg[\partial_u \Big(\frac{\partial_v\phi}{D} \Big)+\partial_v \Big(\frac{\partial_u\phi}{D} \Big) \bigg]
\bigg|_{\widetilde{\cal{P}}} \notag \\
=&\Bigg\{
\partial_u \Bigg[\frac{1}{2} n(n-1) \Big(\frac{2\partial_u\phi}{1+D}\Big)^{n-2}
\bigg[\partial_{u} \Big(\frac{\partial_v\phi}{D}\Big)+\partial_v\Big(\frac{\partial_u\phi}{D}\Big) \bigg] \Bigg] \notag \\
&+\partial_v \Bigg[\lambda(n-1)(n-2) \Big(\frac{2\partial_u \phi}{1+D} \Big)^n
\bigg[\partial_u \Big(\frac{\partial_v \phi}{D} \Big)+\partial_v \Big(\frac{\partial_u\phi}{D} \Big) \bigg] \Bigg] \Bigg\}
\Bigg|_{\widetilde{\cal{P}}} \notag \\
=&0,
\end{align}
and
\begin{align}\label{mapv}
&X_{v,n} \cdot \delta \bigg[\partial_u \Big(\frac{\partial_v\phi}{D} \Big)+\partial_v \Big(\frac{\partial_u\phi}{D} \Big) \bigg]
\bigg|_{\widetilde{\cal{P}}} \notag \\
=&\Bigg\{ \partial_u \Bigg[ \lambda (n-1)(n-2) \Big(\frac{2\partial_v\phi}{1+D}\Big)^n
\bigg[ \partial_u \Big(\frac{\partial_v\phi}{D}\Big)+\partial_v \Big(\frac{\partial_u\phi}{D}\Big) \bigg] \Bigg] \notag \\
&+\partial_v \Bigg[\frac{1}{2}n(n-1) \Big(\frac{2\partial_v\phi}{1+D} \Big)^{n-2}
\bigg[ \partial_u \Big(\frac{\partial_v\phi}{D}\Big)+\partial_v \Big(\frac{\partial_u\phi}{D} \Big) \bigg] \Bigg] \Bigg\}
\Bigg|_{\widetilde{\cal{P}}} \notag \\
=&0.
\end{align}
Third, we show that the Noether charges $Q_{u/v,n}|_{\widetilde{\cal{P}}}$ (\ref{QTTbar}) are the Hamiltonian generators of the symmetries $X_{u/v,n}$ (\ref{Xuv}) as
\begin{align}\label{Hu}
&X_{u,n} \cdot \omega \big|_{\widetilde{\cal{P}}} \notag \\
=&\int_0^{2\pi} dx
\Bigg\{ \bigg[X_{u,n} \cdot \delta \Big(\frac{\partial_u\phi+\partial_v\phi}{D} \Big) \bigg] \delta \phi
-\big(X_{u,n} \cdot \delta \phi \big) \delta \Big(\frac{\partial_u\phi+\partial_v\phi}{D} \Big) \Bigg\} \Bigg|_{\widetilde{\cal{P}}} \notag \\
=&
\int_0^{2\pi} dx
\Bigg\{-\delta \bigg[\frac{(1+D)\partial_u\phi+(1-D)\partial_v\phi}{2D}
\Big(\frac{2\partial_u\phi}{1+D} \Big)^{n-1} \bigg] \notag \\
+&\bigg[\frac{1}{2}n(n-1) \Big(\frac{2\partial_u \phi}{1+D} \Big)^{n-2}
+\lambda(n-1)(n-2) \Big(\frac{2\partial_u\phi}{1+D} \Big)^n \bigg]
\bigg[\partial_u \Big(\frac{\partial_v\phi}{D}\Big)+\partial_v \Big(\frac{\partial_u\phi}{D} \Big) \bigg] \delta\phi \notag \\
&+\big(\partial_u-\partial_v\big) \bigg[\frac{n-1+D}{2D} \Big(\frac{2\partial_u\phi}{1+D} \Big)^{n-1} \delta \phi \bigg]
\Bigg\} \Bigg|_{\widetilde{\cal{P}}} \notag \\
=&-\delta Q_{u,n} |_{\widetilde{\cal{P}}},
\end{align}
and
\begin{align}\label{Hv}
&X_{v,n} \cdot \omega \big|_{\widetilde{\cal{P}}} \notag \\
=&\int_0^{2\pi} dx
\Bigg\{ \bigg[X_{v,n} \cdot \delta \Big(\frac{\partial_u\phi+\partial_v\phi}{D} \Big) \bigg] \delta \phi
-\big(X_{v,n} \cdot \delta \phi \big) \delta \Big(\frac{\partial_u\phi+\partial_v\phi}{D} \Big) \Bigg\} \Bigg|_{\widetilde{\cal{P}}} \notag \\
=&
\int_0^{2\pi} dx
\Bigg\{-\delta \bigg[\frac{(1-D)\partial_u\phi+(1+D)\partial_v\phi}{2D}
\Big(\frac{2\partial_v\phi}{1+D} \Big)^{n-1} \bigg] \notag \\
+&\bigg[\frac{1}{2}n(n-1) \Big(\frac{2\partial_v \phi}{1+D} \Big)^{n-2}
+\lambda(n-1)(n-2) \Big(\frac{2\partial_v \phi}{1+D} \Big)^n \bigg]
\bigg[\partial_u \Big(\frac{\partial_v\phi}{D}\Big)+\partial_v \Big(\frac{\partial_u\phi}{D} \Big) \bigg] \delta\phi \notag \\
&+\big(-\partial_u+\partial_v\big) \bigg[\frac{n-1+D}{2D} \Big(\frac{2\partial_v\phi}{1+D} \Big)^{n-1} \delta \phi \bigg]
\Bigg\} \Bigg|_{\widetilde{\cal{P}}} \notag \\
=&-\delta Q_{v,n} |_{\widetilde{\cal{P}}}.
\end{align}
Here, the derivations (\ref{conserveu}), (\ref{conservev}), (\ref{mapu}), (\ref{mapv}), (\ref{Hu}), (\ref{Hv}) can be verified directly with Mathematica. While, in constructing the algebraic structures, we actually follow the line of argument as that in subsection \ref{subsec:noether-finite-dimensional}.

\acknowledgments

We thank for the discussion with Zi-qian Hu, Wenxin Lai, Li Li, Di-rong Su, Qiang Wen, Jianfei Xu. This work is supported by the National Natural Science Foundation of China (NSFC) Project No.12447101 and No.12575079.

\bibliographystyle{JHEP}
\bibliography{biblio}

@book{classicalmechanics,
  author = {Goldstein, Herbert and Poole, Charles and Safko, John},
  year   = {2001},
  month  = {06},
  pages  = {},
  title  = {Classical Mechanics (3rd Edition)},
  isbn   = {0201657023}
}

@book{Peskin:1995ev,
  author    = {Peskin, Michael E. and Schroeder, Daniel V.},
  title     = {{An Introduction to quantum field theory}},
  doi       = {10.1201/9780429503559},
  isbn      = {978-0-201-50397-5, 978-0-429-50355-9, 978-0-429-49417-8},
  publisher = {Addison-Wesley},
  address   = {Reading, USA},
  year      = {1995}
}

@article{DeHaro:2021gdv,
  author        = {De Haro, Sebastian},
  title         = {{Noether's Theorems and Energy in General Relativity}},
  eprint        = {2103.17160},
  archiveprefix = {arXiv},
  primaryclass  = {physics.hist-ph},
  month         = {3},
  year          = {2021}
}

@phdthesis{Compere:2007az,
  author        = {Compere, Geoffrey},
  title         = {{Symmetries and conservation laws in Lagrangian gauge theories with applications to the mechanics of black holes and to gravity in three dimensions}},
  eprint        = {0708.3153},
  archiveprefix = {arXiv},
  primaryclass  = {hep-th},
  school        = {Brussels U.},
  year          = {2007}
}

@inbook{Marolf:2012vvz,
    author = "Marolf, Donald and Kelly, William and Fischetti, Sebastian",
    editor = "Ashtekar, Abhay and Petkov, Vesselin",
    title = "{Conserved Charges in Asymptotically (Locally) AdS Spacetimes}",
    booktitle = "{Springer Handbook of Spacetime}",
    eprint = "1211.6347",
    archivePrefix = "arXiv",
    primaryClass = "gr-qc",
    doi = "10.1007/978-3-642-41992-8_19",
    pages = "381--407",
    year = "2014"
}

@article{Harlow:2019yfa,
  author        = {Harlow, Daniel and Wu, Jie-qiang},
  title         = {{Covariant phase space with boundaries}},
  eprint        = {1906.08616},
  archiveprefix = {arXiv},
  primaryclass  = {hep-th},
  doi           = {10.1007/JHEP10(2020)146},
  journal       = {JHEP},
  volume        = {10},
  pages         = {146},
  year          = {2020}
}

@unpublished{Noether1,
  author = {Feng, Zhe and Gao, Zi-en and Wang, Xiao-shuai and Wu, Jie-qiang and Zhang, Hongbao},
  title  = {{Applying Noether's theorem to the pure AdS$_3$ gravity}},
  note   = {To appear}
}

@unpublished{FJW,
  author = {Feng, Z. and Jia, W. and Wu, J.-q.},
  title  = {{A Noether-Theorem Formulation of the Holographic Gravitational Anomaly}},
  note   = {To appear}
}

@article{Breitenlohner:1982jf,
  author       = {Breitenlohner, Peter and Freedman, Daniel Z.},
  title        = {{Stability in Gauged Extended Supergravity}},
  reportnumber = {Print-82-0500 (MIT)},
  doi          = {10.1016/0003-4916(82)90116-6},
  journal      = {Annals Phys.},
  volume       = {144},
  pages        = {249},
  year         = {1982}
}

@article{Breitenlohner:1982bm,
  author       = {Breitenlohner, Peter and Freedman, Daniel Z.},
  title        = {{Positive Energy in anti-De Sitter Backgrounds and Gauged Extended Supergravity}},
  reportnumber = {PRINT-82-0420 (MIT)},
  doi          = {10.1016/0370-2693(82)90643-8},
  journal      = {Phys. Lett. B},
  volume       = {115},
  pages        = {197--201},
  year         = {1982}
}

@article{Mezincescu:1984ev,
    author = "Mezincescu, L. and Townsend, P. K.",
    title = "{Stability at a Local Maximum in Higher Dimensional Anti-de Sitter Space and Applications to Supergravity}",
    reportNumber = "UTTG-8-84",
    doi = "10.1016/0003-4916(85)90150-2",
    journal = "Annals Phys.",
    volume = "160",
    pages = "406",
    year = "1985"
}

@article{Minces:2001zy,
  author        = {Minces, Pablo and Rivelles, Victor O.},
  title         = {{Energy and the AdS / CFT correspondence}},
  eprint        = {hep-th/0110189},
  archiveprefix = {arXiv},
  doi           = {10.1088/1126-6708/2001/12/010},
  journal       = {JHEP},
  volume        = {12},
  pages         = {010},
  year          = {2001}
}

@article{Balasubramanian:1998sn,
    author = "Balasubramanian, Vijay and Kraus, Per and Lawrence, Albion E.",
    title = "{Bulk versus boundary dynamics in anti-de Sitter space-time}",
    eprint = "hep-th/9805171",
    archivePrefix = "arXiv",
    reportNumber = "HUTP-98-A028, CALT-68-2171",
    doi = "10.1103/PhysRevD.59.046003",
    journal = "Phys. Rev. D",
    volume = "59",
    pages = "046003",
    year = "1999"
}

@article{Klebanov:1999tb,
  author        = {Klebanov, Igor R. and Witten, Edward},
  title         = {{AdS / CFT correspondence and symmetry breaking}},
  eprint        = {hep-th/9905104},
  archiveprefix = {arXiv},
  reportnumber  = {PUPT-1863, IASSNS-HEP-99-49},
  doi           = {10.1016/S0550-3213(99)00387-9},
  journal       = {Nucl. Phys. B},
  volume        = {556},
  pages         = {89--114},
  year          = {1999}
}

@article{Witten:2001ua,
  author        = {Witten, Edward},
  title         = {{Multitrace operators, boundary conditions, and AdS / CFT correspondence}},
  eprint        = {hep-th/0112258},
  archiveprefix = {arXiv},
  month         = {12},
  year          = {2001}
}

@article{Berkooz:2002ug,
  author        = {Berkooz, Micha and Sever, Amit and Shomer, Assaf},
  title         = {{'Double trace' deformations, boundary conditions and space-time singularities}},
  eprint        = {hep-th/0112264},
  archiveprefix = {arXiv},
  reportnumber  = {RI-12-01, WIS-01-02-DPP},
  doi           = {10.1088/1126-6708/2002/05/034},
  journal       = {JHEP},
  volume        = {05},
  pages         = {034},
  year          = {2002}
}

@article{Sever:2002fk,
    author = "Sever, Amit and Shomer, Assaf",
    title = "{A Note on multitrace deformations and AdS/CFT}",
    eprint = "hep-th/0203168",
    archivePrefix = "arXiv",
    doi = "10.1088/1126-6708/2002/07/027",
    journal = "JHEP",
    volume = "07",
    pages = "027",
    year = "2002"
}

@article{Callan:1970ze,
  author  = {Callan, Jr., Curtis G. and Coleman, Sidney R. and Jackiw, Roman},
  title   = {{A New improved energy - momentum tensor}},
  doi     = {10.1016/0003-4916(70)90394-5},
  journal = {Annals Phys.},
  volume  = {59},
  pages   = {42--73},
  year    = {1970}
}

@article{Lee:1990nz,
  author  = {Lee, J. and Wald, Robert M.},
  title   = {{Local symmetries and constraints}},
  doi     = {10.1063/1.528801},
  journal = {J. Math. Phys.},
  volume  = {31},
  pages   = {725--743},
  year    = {1990}
}

@article{Wald:1993nt,
  author        = {Wald, Robert M.},
  title         = {{Black hole entropy is the Noether charge}},
  eprint        = {gr-qc/9307038},
  archiveprefix = {arXiv},
  reportnumber  = {EFI-93-42},
  doi           = {10.1103/PhysRevD.48.R3427},
  journal       = {Phys. Rev. D},
  volume        = {48},
  number        = {8},
  pages         = {R3427--R3431},
  year          = {1993}
}

@article{Iyer:1994ys,
  author        = {Iyer, Vivek and Wald, Robert M.},
  title         = {{Some properties of Noether charge and a proposal for dynamical black hole entropy}},
  eprint        = {gr-qc/9403028},
  archiveprefix = {arXiv},
  doi           = {10.1103/PhysRevD.50.846},
  journal       = {Phys. Rev. D},
  volume        = {50},
  pages         = {846--864},
  year          = {1994}
}

@article{Wald:1999wa,
    author = "Wald, Robert M. and Zoupas, Andreas",
    title = "{A General definition of 'conserved quantities' in general relativity and other theories of gravity}",
    eprint = "gr-qc/9911095",
    archivePrefix = "arXiv",
    doi = "10.1103/PhysRevD.61.084027",
    journal = "Phys. Rev. D",
    volume = "61",
    pages = "084027",
    year = "2000"
}

@article{Barnich:2001jy,
    author = "Barnich, Glenn and Brandt, Friedemann",
    title = "{Covariant theory of asymptotic symmetries, conservation laws and central charges}",
    eprint = "hep-th/0111246",
    archivePrefix = "arXiv",
    reportNumber = "ULB-TH-01-19, MPI-MIS-94-2001",
    doi = "10.1016/S0550-3213(02)00251-1",
    journal = "Nucl. Phys. B",
    volume = "633",
    pages = "3--82",
    year = "2002"
}

@article{Barnich:2007bf,
    author = "Barnich, Glenn and Compere, Geoffrey",
    title = "{Surface charge algebra in gauge theories and thermodynamic integrability}",
    eprint = "0708.2378",
    archivePrefix = "arXiv",
    primaryClass = "gr-qc",
    reportNumber = "ULB-TH-06-30",
    doi = "10.1063/1.2889721",
    journal = "J. Math. Phys.",
    volume = "49",
    pages = "042901",
    year = "2008"
}

@article{Regge:1974zd,
    author = "Regge, Tullio and Teitelboim, Claudio",
    title = "{Role of Surface Integrals in the Hamiltonian Formulation of General Relativity}",
    reportNumber = "Print-74-0988 (IAS,PRINCETON)",
    doi = "10.1016/0003-4916(74)90404-7",
    journal = "Annals Phys.",
    volume = "88",
    pages = "286",
    year = "1974"
}

@article{Henneaux:1985tv,
    author = "Henneaux, M. and Teitelboim, C.",
    title = "{Asymptotically anti-De Sitter Spaces}",
    doi = "10.1007/BF01205790",
    journal = "Commun. Math. Phys.",
    volume = "98",
    pages = "391--424",
    year = "1985"
}

@inproceedings{Henneaux:1985ey,
    author = "Henneaux, M.",
    title = "{ASYMPTOTICALLY ANTI-DE SITTER UNIVERSES IN D = 3, 4 AND HIGHER DIMENSIONS}",
    booktitle = "{4th Marcel Grossmann Meeting on the Recent Developments of General Relativity}",
    year = "1985"
}

@article{Brown:1986nw,
    author = "Brown, J. David and Henneaux, M.",
    title = "{Central Charges in the Canonical Realization of Asymptotic Symmetries: An Example from Three-Dimensional Gravity}",
    doi = "10.1007/BF01211590",
    journal = "Commun. Math. Phys.",
    volume = "104",
    pages = "207--226",
    year = "1986"
}

@article{Henneaux:2004zi,
  author        = {Henneaux, Marc and Martinez, Cristian and Troncoso, Ricardo and Zanelli, Jorge},
  title         = {{Asymptotically anti-de Sitter spacetimes and scalar fields with a logarithmic branch}},
  eprint        = {hep-th/0404236},
  archiveprefix = {arXiv},
  reportnumber  = {CECS-PHY-04-08, ULB-TH-04-15},
  doi           = {10.1103/PhysRevD.70.044034},
  journal       = {Phys. Rev. D},
  volume        = {70},
  pages         = {044034},
  year          = {2004}
}

@article{Hollands:2005ya,
    author = "Hollands, Stefan and Ishibashi, Akihiro and Marolf, Donald",
    title = "{Counter-term charges generate bulk symmetries}",
    eprint = "hep-th/0503105",
    archivePrefix = "arXiv",
    doi = "10.1103/PhysRevD.72.104025",
    journal = "Phys. Rev. D",
    volume = "72",
    pages = "104025",
    year = "2005"
}

@article{Papadimitriou:2005ii,
  author        = {Papadimitriou, Ioannis and Skenderis, Kostas},
  title         = {{Thermodynamics of asymptotically locally AdS spacetimes}},
  eprint        = {hep-th/0505190},
  archiveprefix = {arXiv},
  reportnumber  = {ITFA-2005-18},
  doi           = {10.1088/1126-6708/2005/08/004},
  journal       = {JHEP},
  volume        = {08},
  pages         = {004},
  year          = {2005}
}

@article{Henningson:1998cd,
    author = "Henningson, Mans and Sfetsos, Konstadinos",
    title = "{Spinors and the AdS / CFT correspondence}",
    eprint = "hep-th/9803251",
    archivePrefix = "arXiv",
    reportNumber = "CERN-TH-98-078",
    doi = "10.1016/S0370-2693(98)00559-0",
    journal = "Phys. Lett. B",
    volume = "431",
    pages = "63--68",
    year = "1998"
}

@inproceedings{Henneaux:1998ch,
    author = "Henneaux, Marc",
    title = "{Boundary terms in the AdS / CFT correspondence for spinor fields}",
    booktitle = "{International Meeting on Mathematical Methods in Modern Theoretical Physics (ISPM 98)}",
    eprint = "hep-th/9902137",
    archivePrefix = "arXiv",
    reportNumber = "ULB-TH-99-03",
    pages = "161--170",
    month = "9",
    year = "1998"
}

@article{Amsel:2008iz,
    author = "Amsel, Aaron J. and Marolf, Donald",
    title = "{Supersymmetric Multi-trace Boundary Conditions in AdS}",
    eprint = "0808.2184",
    archivePrefix = "arXiv",
    primaryClass = "hep-th",
    doi = "10.1088/0264-9381/26/2/025010",
    journal = "Class. Quant. Grav.",
    volume = "26",
    pages = "025010",
    year = "2009"
}

@inproceedings{Witten:2003ya,
    author = "Witten, Edward",
    title = "{SL(2,Z) action on three-dimensional conformal field theories with Abelian symmetry}",
    booktitle = "{From Fields to Strings: Circumnavigating Theoretical Physics: A Conference in Tribute to Ian Kogan}",
    eprint = "hep-th/0307041",
    archivePrefix = "arXiv",
    pages = "1173--1200",
    month = "7",
    year = "2003"
}

@article{Ishibashi:2004wx,
  author        = {Ishibashi, Akihiro and Wald, Robert M.},
  title         = {{Dynamics in nonglobally hyperbolic static space-times. 3. Anti-de Sitter space-time}},
  eprint        = {hep-th/0402184},
  archiveprefix = {arXiv},
  doi           = {10.1088/0264-9381/21/12/012},
  journal       = {Class. Quant. Grav.},
  volume        = {21},
  pages         = {2981--3014},
  year          = {2004}
}

@article{Marolf:2006nd,
    author = "Marolf, Donald and Ross, Simon F.",
    title = "{Boundary Conditions and New Dualities: Vector Fields in AdS/CFT}",
    eprint = "hep-th/0606113",
    archivePrefix = "arXiv",
    reportNumber = "DCPT-06-15",
    doi = "10.1088/1126-6708/2006/11/085",
    journal = "JHEP",
    volume = "11",
    pages = "085",
    year = "2006"
}

@article{Henneaux:2006hk,
  author        = {Henneaux, Marc and Martinez, Cristian and Troncoso, Ricardo and Zanelli, Jorge},
  title         = {{Asymptotic behavior and Hamiltonian analysis of anti-de Sitter gravity coupled to scalar fields}},
  eprint        = {hep-th/0603185},
  archiveprefix = {arXiv},
  reportnumber  = {CECS-PHY-06-04, NSF-KITP-06-20, ULB-TH-06-05},
  doi           = {10.1016/j.aop.2006.05.002},
  journal       = {Annals Phys.},
  volume        = {322},
  pages         = {824--848},
  year          = {2007}
}

@article{Hollands:2006zu,
    author = "Hollands, Stefan and Marolf, Donald",
    title = "{Asymptotic generators of fermionic charges and boundary conditions preserving supersymmetry}",
    eprint = "gr-qc/0611044",
    archivePrefix = "arXiv",
    doi = "10.1088/0264-9381/24/9/010",
    journal = "Class. Quant. Grav.",
    volume = "24",
    pages = "2301--2332",
    year = "2007"
}

@article{Freedman:2016yue,
    author = "Freedman, Daniel Z. and Pilch, Krzysztof and Pufu, Silviu S. and Warner, Nicholas P.",
    title = "{Boundary Terms and Three-Point Functions: An AdS/CFT Puzzle Resolved}",
    eprint = "1611.01888",
    archivePrefix = "arXiv",
    primaryClass = "hep-th",
    reportNumber = "MIT-CTP-4851, PUPT-2510",
    doi = "10.1007/JHEP06(2017)053",
    journal = "JHEP",
    volume = "06",
    pages = "053",
    year = "2017"
}

@article{deHaro:2000vlm,
  author        = {de Haro, Sebastian and Solodukhin, Sergey N. and Skenderis, Kostas},
  title         = {{Holographic reconstruction of space-time and renormalization in the AdS / CFT correspondence}},
  eprint        = {hep-th/0002230},
  archiveprefix = {arXiv},
  reportnumber  = {SPIN-2000-05, ITP-UU-00-03, PUTP-1921},
  doi           = {10.1007/s002200100381},
  journal       = {Commun. Math. Phys.},
  volume        = {217},
  pages         = {595--622},
  year          = {2001}
}

@article{Skenderis:2002wp,
  author        = {Skenderis, Kostas},
  editor        = {de Wit, B. and Vandoren, S.},
  title         = {{Lecture notes on holographic renormalization}},
  eprint        = {hep-th/0209067},
  archiveprefix = {arXiv},
  reportnumber  = {PUTP-2047},
  doi           = {10.1088/0264-9381/19/22/306},
  journal       = {Class. Quant. Grav.},
  volume        = {19},
  pages         = {5849--5876},
  year          = {2002}
}

@article{Barnich:2003qn,
    author = "Barnich, Glenn and Brandt, Friedemann and Claes, Kim",
    editor = "Asorey, M. and Shapiro, I. L.",
    title = "{Asymptotically anti-de Sitter space-times: Symmetries and conservation laws revisited}",
    eprint = "gr-qc/0306112",
    archivePrefix = "arXiv",
    reportNumber = "ULB-TH-03-26, MPI-MIS-51-2003",
    doi = "10.1016/S0920-5632(03)02410-1",
    journal = "Nucl. Phys. B Proc. Suppl.",
    volume = "127",
    pages = "114--117",
    year = "2004"
}

@article{Papadimitriou:2007sj,
  author        = {Papadimitriou, Ioannis},
  title         = {{Multi-Trace Deformations in AdS/CFT: Exploring the Vacuum Structure of the Deformed CFT}},
  eprint        = {hep-th/0703152},
  archiveprefix = {arXiv},
  reportnumber  = {DESY-06-218, ZMP-HH-06-17},
  doi           = {10.1088/1126-6708/2007/05/075},
  journal       = {JHEP},
  volume        = {05},
  pages         = {075},
  year          = {2007}
}

@article{Amsel:2006uf,
  author        = {Amsel, Aaron J. and Marolf, Donald},
  title         = {{Energy Bounds in Designer Gravity}},
  eprint        = {hep-th/0605101},
  archiveprefix = {arXiv},
  doi           = {10.1103/PhysRevD.74.064006},
  journal       = {Phys. Rev. D},
  volume        = {74},
  pages         = {064006},
  year          = {2006},
  note          = {[Erratum: Phys.Rev.D 75, 029901 (2007)]}
}

@article{Hertog:2004dr,
  author        = {Hertog, Thomas and Maeda, Kengo},
  title         = {{Black holes with scalar hair and asymptotics in N = 8 supergravity}},
  eprint        = {hep-th/0404261},
  archiveprefix = {arXiv},
  doi           = {10.1088/1126-6708/2004/07/051},
  journal       = {JHEP},
  volume        = {07},
  pages         = {051},
  year          = {2004}
}

@article{Hertog:2004ns,
  author        = {Hertog, Thomas and Horowitz, Gary T.},
  title         = {{Designer gravity and field theory effective potentials}},
  eprint        = {hep-th/0412169},
  archiveprefix = {arXiv},
  doi           = {10.1103/PhysRevLett.94.221301},
  journal       = {Phys. Rev. Lett.},
  volume        = {94},
  pages         = {221301},
  year          = {2005}
}

@article{Amsel:2007im,
    author = "Amsel, Aaron J. and Hertog, Thomas and Hollands, Stefan and Marolf, Donald",
    title = "{A Tale of two superpotentials: Stability and instability in designer gravity}",
    eprint = "hep-th/0701038",
    archivePrefix = "arXiv",
    doi = "10.1103/PhysRevD.77.049903",
    journal = "Phys. Rev. D",
    volume = "75",
    pages = "084008",
    year = "2007",
    note = "[Erratum: Phys.Rev.D 77, 049903 (2008)]"
}

@article{Compere:2008us,
    author = "Compere, Geoffrey and Marolf, Donald",
    title = "{Setting the boundary free in AdS/CFT}",
    eprint = "0805.1902",
    archivePrefix = "arXiv",
    primaryClass = "hep-th",
    doi = "10.1088/0264-9381/25/19/195014",
    journal = "Class. Quant. Grav.",
    volume = "25",
    pages = "195014",
    year = "2008"
}

@article{Hollands:2005wt,
    author = "Hollands, Stefan and Ishibashi, Akihiro and Marolf, Donald",
    title = "{Comparison between various notions of conserved charges in asymptotically AdS-spacetimes}",
    eprint = "hep-th/0503045",
    archivePrefix = "arXiv",
    doi = "10.1088/0264-9381/22/14/004",
    journal = "Class. Quant. Grav.",
    volume = "22",
    pages = "2881--2920",
    year = "2005"
}

@article{Hertog:2005hm,
    author = "Hertog, Thomas and Hollands, Stefan",
    title = "{Stability in designer gravity}",
    eprint = "hep-th/0508181",
    archivePrefix = "arXiv",
    doi = "10.1088/0264-9381/22/24/007",
    journal = "Class. Quant. Grav.",
    volume = "22",
    pages = "5323--5342",
    year = "2005"
}

@article{Hertog:2004rz,
    author = "Hertog, Thomas and Horowitz, Gary T.",
    title = "{Towards a big crunch dual}",
    eprint = "hep-th/0406134",
    archivePrefix = "arXiv",
    doi = "10.1088/1126-6708/2004/07/073",
    journal = "JHEP",
    volume = "07",
    pages = "073",
    year = "2004"
}

@article{Hertog:2006wj,
    author = "Hertog, Thomas",
    title = "{Violation of Energy Bounds in Designer Gravity}",
    eprint = "hep-th/0607171",
    archivePrefix = "arXiv",
    reportNumber = "CERN-PH-TH-2006-142",
    doi = "10.1088/0264-9381/24/1/008",
    journal = "Class. Quant. Grav.",
    volume = "24",
    pages = "141--154",
    year = "2007"
}

@article{Compere:2015knw,
    author = "Comp{\`e}re, G. and Mao, Pujian and Seraj, A. and Sheikh-Jabbari, M. M.",
    title = "{Symplectic and Killing symmetries of AdS$_{3}$ gravity: holographic vs boundary gravitons}",
    eprint = "1511.06079",
    archivePrefix = "arXiv",
    primaryClass = "hep-th",
    reportNumber = "IPM-P-2015-072",
    doi = "10.1007/JHEP01(2016)080",
    journal = "JHEP",
    volume = "01",
    pages = "080",
    year = "2016"
}

@article{Henneaux:2002wm,
    author = "Henneaux, Marc and Martinez, Cristian and Troncoso, Ricardo and Zanelli, Jorge",
    title = "{Black holes and asymptotics of 2+1 gravity coupled to a scalar field}",
    eprint = "hep-th/0201170",
    archivePrefix = "arXiv",
    reportNumber = "CECS-PHY-01-09, ULB-TH-02-07",
    doi = "10.1103/PhysRevD.65.104007",
    journal = "Phys. Rev. D",
    volume = "65",
    pages = "104007",
    year = "2002"
}

@article{Gegenberg:2003jr,
    author = "Gegenberg, Jack and Martinez, Cristian and Troncoso, Ricardo",
    title = "{A Finite action for three-dimensional gravity with a minimally coupled scalar field}",
    eprint = "hep-th/0301190",
    archivePrefix = "arXiv",
    reportNumber = "UNB-03-01, CECS-PHY-03-01",
    doi = "10.1103/PhysRevD.67.084007",
    journal = "Phys. Rev. D",
    volume = "67",
    pages = "084007",
    year = "2003"
}

@article{Faulkner:2010fh,
    author = "Faulkner, Thomas and Horowitz, Gary T. and Roberts, Matthew M.",
    title = "{New stability results for Einstein scalar gravity}",
    eprint = "1006.2387",
    archivePrefix = "arXiv",
    primaryClass = "hep-th",
    doi = "10.1088/0264-9381/27/20/205007",
    journal = "Class. Quant. Grav.",
    volume = "27",
    pages = "205007",
    year = "2010"
}

@article{Hartnoll:2008vx,
    author = "Hartnoll, Sean A. and Herzog, Christopher P. and Horowitz, Gary T.",
    title = "{Building a Holographic Superconductor}",
    eprint = "0803.3295",
    archivePrefix = "arXiv",
    primaryClass = "hep-th",
    reportNumber = "NSF-KITP-08-38, PUPT-2261",
    doi = "10.1103/PhysRevLett.101.031601",
    journal = "Phys. Rev. Lett.",
    volume = "101",
    pages = "031601",
    year = "2008"
}

@article{Hartnoll:2008kx,
    author = "Hartnoll, Sean A. and Herzog, Christopher P. and Horowitz, Gary T.",
    title = "{Holographic Superconductors}",
    eprint = "0810.1563",
    archivePrefix = "arXiv",
    primaryClass = "hep-th",
    doi = "10.1088/1126-6708/2008/12/015",
    journal = "JHEP",
    volume = "12",
    pages = "015",
    year = "2008"
}

@article{Faulkner:2010gj,
    author = "Faulkner, Thomas and Horowitz, Gary T. and Roberts, Matthew M.",
    title = "{Holographic quantum criticality from multi-trace deformations}",
    eprint = "1008.1581",
    archivePrefix = "arXiv",
    primaryClass = "hep-th",
    doi = "10.1007/JHEP04(2011)051",
    journal = "JHEP",
    volume = "04",
    pages = "051",
    year = "2011"
}

@article{Cai:2015cya,
    author = "Cai, Rong-Gen and Li, Li and Li, Li-Fang and Yang, Run-Qiu",
    title = "{Introduction to Holographic Superconductor Models}",
    eprint = "1502.00437",
    archivePrefix = "arXiv",
    primaryClass = "hep-th",
    reportNumber = "CCTP-2015-06, CCQCN-2015-65",
    doi = "10.1007/s11433-015-5676-5",
    journal = "Sci. China Phys. Mech. Astron.",
    volume = "58",
    number = "6",
    pages = "060401",
    year = "2015"
}

@article{Anabalon:2015xvl,
    author = "Anabalon, Andres and Astefanesei, Dumitru and Choque, David and Martinez, Cristian",
    title = "{Trace Anomaly and Counterterms in Designer Gravity}",
    eprint = "1511.08759",
    archivePrefix = "arXiv",
    primaryClass = "hep-th",
    doi = "10.1007/JHEP03(2016)117",
    journal = "JHEP",
    volume = "03",
    pages = "117",
    year = "2016"
}

@article{Koga:2001vq,
    author = "Koga, Jun-ichirou",
    title = "{Asymptotic symmetries on Killing horizons}",
    eprint = "gr-qc/0107096",
    archivePrefix = "arXiv",
    reportNumber = "WU-AP-132-01",
    doi = "10.1103/PhysRevD.64.124012",
    journal = "Phys. Rev. D",
    volume = "64",
    pages = "124012",
    year = "2001"
}

@article{He:2025ppz,
  author        = {He, Song and Li, Yi and Ouyang, Hao and Sun, Yuan},
  title         = {{$T\overline{T}$ deformation: Introduction and some recent advances}},
  eprint        = {2503.09997},
  archiveprefix = {arXiv},
  primaryclass  = {hep-th},
  doi           = {10.1007/s11433-025-2708-2},
  journal       = {Sci. China Phys. Mech. Astron.},
  volume        = {68},
  number        = {10},
  pages         = {101001},
  year          = {2025}
}

@article{Hartman:2018tkw,
  author        = {Hartman, Thomas and Kruthoff, Jorrit and Shaghoulian, Edgar and Tajdini, Amirhossein},
  title         = {{Holography at finite cutoff with a $T^2$ deformation}},
  eprint        = {1807.11401},
  archiveprefix = {arXiv},
  primaryclass  = {hep-th},
  doi           = {10.1007/JHEP03(2019)004},
  journal       = {JHEP},
  volume        = {03},
  pages         = {004},
  year          = {2019}
}

@article{Dubovsky:2017cnj,
  author        = {Dubovsky, Sergei and Gorbenko, Victor and Mirbabayi, Mehrdad},
  title         = {{Asymptotic fragility, near AdS$_{2}$ holography and $ T\overline{T} $}},
  eprint        = {1706.06604},
  archiveprefix = {arXiv},
  primaryclass  = {hep-th},
  doi           = {10.1007/JHEP09(2017)136},
  journal       = {JHEP},
  volume        = {09},
  pages         = {136},
  year          = {2017}
}

@article{Jiang:2019epa,
  author        = {Jiang, Yunfeng},
  title         = {{A pedagogical review on solvable irrelevant deformations of 2D quantum field theory}},
  eprint        = {1904.13376},
  archiveprefix = {arXiv},
  primaryclass  = {hep-th},
  reportnumber  = {CERN-TH-2019-058},
  doi           = {10.1088/1572-9494/abe4c9},
  journal       = {Commun. Theor. Phys.},
  volume        = {73},
  number        = {5},
  pages         = {057201},
  year          = {2021}
}

@article{Kraus:2021cwf,
  author        = {Kraus, Per and Monten, Ruben and Myers, Richard M.},
  title         = {{3D Gravity in a Box}},
  eprint        = {2103.13398},
  archiveprefix = {arXiv},
  primaryclass  = {hep-th},
  doi           = {10.21468/SciPostPhys.11.3.070},
  journal       = {SciPost Phys.},
  volume        = {11},
  pages         = {070},
  year          = {2021}
}

@article{Guica:2019nzm,
  author        = {Guica, Monica and Monten, Ruben},
  title         = {{$T\bar T$ and the mirage of a bulk cutoff}},
  eprint        = {1906.11251},
  archiveprefix = {arXiv},
  primaryclass  = {hep-th},
  doi           = {10.21468/SciPostPhys.10.2.024},
  journal       = {SciPost Phys.},
  volume        = {10},
  number        = {2},
  pages         = {024},
  year          = {2021}
}

@article{Kraus:2018xrn,
  author        = {Kraus, Per and Liu, Junyu and Marolf, Donald},
  title         = {{Cutoff AdS$_{3}$ versus the $ T\overline{T} $ deformation}},
  eprint        = {1801.02714},
  archiveprefix = {arXiv},
  primaryclass  = {hep-th},
  reportnumber  = {CALT-TH-2018-002},
  doi           = {10.1007/JHEP07(2018)027},
  journal       = {JHEP},
  volume        = {07},
  pages         = {027},
  year          = {2018}
}

@article{McGough:2016lol,
  author        = {McGough, Lauren and Mezei, M{\'a}rk and Verlinde, Herman},
  title         = {{Moving the CFT into the bulk with $ T\overline{T} $}},
  eprint        = {1611.03470},
  archiveprefix = {arXiv},
  primaryclass  = {hep-th},
  doi           = {10.1007/JHEP04(2018)010},
  journal       = {JHEP},
  volume        = {04},
  pages         = {010},
  year          = {2018}
}

@article{Marolf:2012dr,
    author = "Marolf, Donald and Rangamani, Mukund",
    title = "{Causality and the AdS Dirichlet problem}",
    eprint = "1201.1233",
    archivePrefix = "arXiv",
    primaryClass = "hep-th",
    reportNumber = "DCPT-12-01",
    doi = "10.1007/JHEP04(2012)035",
    journal = "JHEP",
    volume = "04",
    pages = "035",
    year = "2012"
}

@article{Andrade:2015gja,
    author = "Andrade, Tomas and Kelly, William R. and Marolf, Donald and Santos, Jorge E.",
    title = "{On the stability of gravity with Dirichlet walls}",
    eprint = "1504.07580",
    archivePrefix = "arXiv",
    primaryClass = "gr-qc",
    doi = "10.1088/0264-9381/32/23/235006",
    journal = "Class. Quant. Grav.",
    volume = "32",
    number = "23",
    pages = "235006",
    year = "2015"
}

@article{Andrade:2015fna,
    author = "Andrade, Tomas and Marolf, Donald",
    title = "{Asymptotic Symmetries from finite boxes}",
    eprint = "1508.02515",
    archivePrefix = "arXiv",
    primaryClass = "gr-qc",
    doi = "10.1088/0264-9381/33/1/015013",
    journal = "Class. Quant. Grav.",
    volume = "33",
    number = "1",
    pages = "015013",
    year = "2016"
}

@article{Hartman:2006dy,
    author = "Hartman, Thomas and Rastelli, Leonardo",
    title = "{Double-trace deformations, mixed boundary conditions and functional determinants in AdS/CFT}",
    eprint = "hep-th/0602106",
    archivePrefix = "arXiv",
    reportNumber = "PUPT-2192, YITP-SB-06-04",
    doi = "10.1088/1126-6708/2008/01/019",
    journal = "JHEP",
    volume = "01",
    pages = "019",
    year = "2008"
}

@article{Minces:2002wp,
    author = "Minces, Pablo",
    title = "{Multitrace operators and the generalized AdS / CFT prescription}",
    eprint = "hep-th/0201172",
    archivePrefix = "arXiv",
    doi = "10.1103/PhysRevD.68.024027",
    journal = "Phys. Rev. D",
    volume = "68",
    pages = "024027",
    year = "2003"
}

@article{Minces:2004zr,
    author = "Minces, Pablo",
    title = "{Bound states in the AdS / CFT correspondence}",
    eprint = "hep-th/0402161",
    archivePrefix = "arXiv",
    doi = "10.1103/PhysRevD.70.025011",
    journal = "Phys. Rev. D",
    volume = "70",
    pages = "025011",
    year = "2004"
}

@article{Saharian:2003dr,
    author = "Saharian, Aram A.",
    title = "{On the energy momentum tensor for a scalar field on manifolds with boundaries}",
    eprint = "hep-th/0308108",
    archivePrefix = "arXiv",
    doi = "10.1103/PhysRevD.69.085005",
    journal = "Phys. Rev. D",
    volume = "69",
    pages = "085005",
    year = "2004"
}

@article{Minces:1999eg,
    author = "Minces, Pablo and Rivelles, Victor O.",
    title = "{Scalar field theory in the AdS / CFT correspondence revisited}",
    eprint = "hep-th/9907079",
    archivePrefix = "arXiv",
    doi = "10.1016/S0550-3213(99)00833-0",
    journal = "Nucl. Phys. B",
    volume = "572",
    pages = "651--669",
    year = "2000"
}

@article{Cavaglia:2016oda,
    author = "Cavagli{\`a}, Andrea and Negro, Stefano and Sz{\'e}cs{\'e}nyi, Istv{\'a}n M. and Tateo, Roberto",
    title = "{$T \bar{T}$-deformed 2D Quantum Field Theories}",
    eprint = "1608.05534",
    archivePrefix = "arXiv",
    primaryClass = "hep-th",
    doi = "10.1007/JHEP10(2016)112",
    journal = "JHEP",
    volume = "10",
    pages = "112",
    year = "2016"
}

@article{Guica:2025jkq,
    author = "Guica, Monica",
    title = "{From black holes to solvable irrelevant deformations and back}",
    eprint = "2512.23620",
    archivePrefix = "arXiv",
    primaryClass = "hep-th",
    month = "12",
    year = "2025"
}

@article{Smirnov:2016lqw,
    author = "Smirnov, F. A. and Zamolodchikov, A. B.",
    title = "{On space of integrable quantum field theories}",
    eprint = "1608.05499",
    archivePrefix = "arXiv",
    primaryClass = "hep-th",
    doi = "10.1016/j.nuclphysb.2016.12.014",
    journal = "Nucl. Phys. B",
    volume = "915",
    pages = "363--383",
    year = "2017"
}

@article{Luo:2023ive,
    author = "Luo, Ran and Wang, Qing-Rui and Wang, Yi-Nan",
    title = "{Lecture notes on generalized symmetries and applications}",
    eprint = "2307.09215",
    archivePrefix = "arXiv",
    primaryClass = "hep-th",
    doi = "10.1016/j.physrep.2024.02.002",
    journal = "Phys. Rept.",
    volume = "1065",
    pages = "1--43",
    year = "2024"
}

@article{Gaiotto:2014kfa,
    author = "Gaiotto, Davide and Kapustin, Anton and Seiberg, Nathan and Willett, Brian",
    title = "{Generalized Global Symmetries}",
    eprint = "1412.5148",
    archivePrefix = "arXiv",
    primaryClass = "hep-th",
    doi = "10.1007/JHEP02(2015)172",
    journal = "JHEP",
    volume = "02",
    pages = "172",
    year = "2015"
}

@article{Lake:2018dqm,
    author = "Lake, Ethan",
    title = "{Higher-form symmetries and spontaneous symmetry breaking}",
    eprint = "1802.07747",
    archivePrefix = "arXiv",
    primaryClass = "hep-th",
    month = "2",
    year = "2018"
}

@article{Esmaeili:2021szb,
    author = "Esmaeili, Erfan and Hosseinzadeh, Vahid",
    title = "{p-form surface charges on AdS: renormalization and conservation}",
    eprint = "2107.10282",
    archivePrefix = "arXiv",
    primaryClass = "hep-th",
    doi = "10.1007/JHEP11(2021)062",
    journal = "JHEP",
    volume = "11",
    pages = "062",
    year = "2021"
}

@article{Hofman:2017vwr,
    author = "Hofman, Diego M. and Iqbal, Nabil",
    title = "{Generalized global symmetries and holography}",
    eprint = "1707.08577",
    archivePrefix = "arXiv",
    primaryClass = "hep-th",
    doi = "10.21468/SciPostPhys.4.1.005",
    journal = "SciPost Phys.",
    volume = "4",
    number = "1",
    pages = "005",
    year = "2018"
}

@article{Kruthoff:2020hsi,
    author = "Kruthoff, Jorrit and Parrikar, Onkar",
    title = "{On the flow of states under $T\overline{T}$}",
    eprint = "2006.03054",
    archivePrefix = "arXiv",
    primaryClass = "hep-th",
    month = "6",
    year = "2020"
}

@article{Guica:2022gts,
    author = "Guica, Monica and Monten, Ruben and Tsiares, Ioannis",
    title = "{Classical and quantum symmetries of $T\bar T$-deformed CFTs}",
    eprint = "2212.14014",
    archivePrefix = "arXiv",
    primaryClass = "hep-th",
    month = "12",
    year = "2022"
}

@article{Du:2024bqk,
    author = "Du, Zhengyuan and Lai, Wen-Xin and Liu, Kangning and Song, Wei",
    title = "{Asymptotic symmetries in the $TsT/T\bar{T}$ correspondence}",
    eprint = "2407.19495",
    archivePrefix = "arXiv",
    primaryClass = "hep-th",
    doi = "10.21468/SciPostPhys.18.2.049",
    journal = "SciPost Phys.",
    volume = "18",
    number = "2",
    pages = "049",
    year = "2025"
}

@article{Chen:2025jzb,
    author = "Chen, Liangyu and Du, Zhengyuan and Liu, Kangning and Song, Wei",
    title = "{Symmetries and operators in $ T\overline{T} $ deformed CFTs}",
    eprint = "2507.08588",
    archivePrefix = "arXiv",
    primaryClass = "hep-th",
    doi = "10.1007/JHEP10(2026)238",
    journal = "JHEP",
    volume = "10",
    pages = "238",
    year = "2026"
}

@article{He:2019glx,
    author = "He, Miao and Gao, Yi-hong",
    title = "{On the symmetry of $T\bar T$ deformed CFT}",
    eprint = "1910.09390",
    archivePrefix = "arXiv",
    primaryClass = "hep-th",
    doi = "10.1016/j.nuclphysb.2020.115205",
    journal = "Nucl. Phys. B",
    volume = "960",
    pages = "115205",
    year = "2020"
}

@article{Ebert:2022cle,
    author = "Ebert, Stephen and Hijano, Eliot and Kraus, Per and Monten, Ruben and Myers, Richard M.",
    title = "{Field Theory of Interacting Boundary Gravitons}",
    eprint = "2201.01780",
    archivePrefix = "arXiv",
    primaryClass = "hep-th",
    doi = "10.21468/SciPostPhys.13.2.038",
    journal = "SciPost Phys.",
    volume = "13",
    number = "2",
    pages = "038",
    year = "2022"
}

@article{Kraus:2022mnu,
    author = "Kraus, Per and Monten, Ruben and Roumpedakis, Konstantinos",
    title = "{Refining the cutoff 3d gravity/$ T\overline{T} $ correspondence}",
    eprint = "2206.00674",
    archivePrefix = "arXiv",
    primaryClass = "hep-th",
    doi = "10.1007/JHEP10(2022)094",
    journal = "JHEP",
    volume = "10",
    pages = "094",
    year = "2022"
}

@article{Zamolodchikov:2004ce,
    author = "Zamolodchikov, Alexander B.",
    title = "{Expectation value of composite field T anti-T in two-dimensional quantum field theory}",
    eprint = "hep-th/0401146",
    archivePrefix = "arXiv",
    reportNumber = "BONN-TH-2004-02",
    month = "1",
    year = "2004"
}

@article{Caputa:2020lpa,
    author = "Caputa, Pawel and Caputa, Pawel and Datta, Shouvik and Datta, Shouvik and Jiang, Yunfeng and Jiang, Yunfeng and Kraus, Per and Kraus, Per",
    title = "{Geometrizing $ T\overline{T} $}",
    eprint = "2011.04664",
    archivePrefix = "arXiv",
    primaryClass = "hep-th",
    reportNumber = "CERN-TH-2020-188",
    doi = "10.1007/JHEP03(2021)140",
    journal = "JHEP",
    volume = "03",
    pages = "140",
    year = "2021",
    note = "[Erratum: JHEP 09, 110 (2022)]"
}

@article{Compere:2018aar,
    author = "Comp{\`e}re, Geoffrey and Fiorucci, Adrien",
    title = "{Advanced Lectures on General Relativity}",
    eprint = "1801.07064",
    archivePrefix = "arXiv",
    primaryClass = "hep-th",
    month = "1",
    year = "2018"
}

@article{Guica:2020uhm,
    author = "Guica, Monica and Monten, Ruben",
    title = "{Infinite pseudo-conformal symmetries of classical $T \bar T$, $J \bar T $ and $J T_a$ - deformed CFTs}",
    eprint = "2011.05445",
    archivePrefix = "arXiv",
    primaryClass = "hep-th",
    doi = "10.21468/SciPostPhys.11.4.078",
    journal = "SciPost Phys.",
    volume = "11",
    number = "4",
    pages = "078",
    year = "2021"
}

@article{Baggioli:2021xuv,
    author = "Baggioli, Matteo and Kim, Keun-Young and Li, Li and Li, Wei-Jia",
    title = "{Holographic Axion Model: a simple gravitational tool for quantum matter}",
    eprint = "2101.01892",
    archivePrefix = "arXiv",
    primaryClass = "hep-th",
    doi = "10.1007/s11433-021-1681-8",
    journal = "Sci. China Phys. Mech. Astron.",
    volume = "64",
    number = "7",
    pages = "270001",
    year = "2021"
}

@article{Dubovsky:2018bmo,
    author = "Dubovsky, Sergei and Gorbenko, Victor and Hern{\'a}ndez-Chifflet, Guzm{\'a}n",
    title = "{$ T\overline{T} $ partition function from topological gravity}",
    eprint = "1805.07386",
    archivePrefix = "arXiv",
    primaryClass = "hep-th",
    doi = "10.1007/JHEP09(2018)158",
    journal = "JHEP",
    volume = "09",
    pages = "158",
    year = "2018"
}

@article{Cardy:2018sdv,
    author = "Cardy, John",
    title = "{The $ T\overline{T} $ deformation of quantum field theory as random geometry}",
    eprint = "1801.06895",
    archivePrefix = "arXiv",
    primaryClass = "hep-th",
    doi = "10.1007/JHEP10(2018)186",
    journal = "JHEP",
    volume = "10",
    pages = "186",
    year = "2018"
}

@article{Petkou:1999fv,
    author = "Petkou, Anastasios and Skenderis, Kostas",
    title = "{A Nonrenormalization theorem for conformal anomalies}",
    eprint = "hep-th/9906030",
    archivePrefix = "arXiv",
    reportNumber = "SPIN-1999-11, THES-TP-99-04",
    doi = "10.1016/S0550-3213(99)00514-3",
    journal = "Nucl. Phys. B",
    volume = "561",
    pages = "100--116",
    year = "1999"
}
\end{document}